\documentclass[12pt]{article}
\usepackage{amsmath, amssymb, amsthm}
\usepackage{bm}
\usepackage{graphicx}
\usepackage{hyperref}

\def\FDR{\operatorname{FDR}}

\def\FDP{\operatorname{FDP}}

\usepackage{amsmath,amsfonts,bm}

\def\1{\bm{1}}

\DeclareMathAlphabet{\mathsfit}{\encodingdefault}{\sfdefault}{m}{sl}
\SetMathAlphabet{\mathsfit}{bold}{\encodingdefault}{\sfdefault}{bx}{n}

\usepackage{graphicx}       
\graphicspath{ {./} }       
\usepackage{amsmath}        
\usepackage{amssymb}        
\usepackage[utf8]{inputenc} 
\usepackage[T1]{fontenc}    
\usepackage{url}            
\usepackage{booktabs}       
\usepackage{amsfonts}       
\usepackage{nicefrac}       
\usepackage{microtype}      
\usepackage{todonotes}      
\usepackage{hyperref}       
\usepackage{enumitem}       
\usepackage{mathtools}      
\usepackage{natbib}         
\usepackage{multirow}
\setcitestyle{authoryear}
\usepackage{dsfont}
\usepackage{caption}
\usepackage{subfigure}
\usepackage{parskip}
\usepackage{geometry}
\usepackage{subcaption}

\usepackage{algorithm}
\usepackage{algorithmic}

\usepackage{amsthm}
\newtheorem{theorem}{Theorem}
\newtheorem{lemma}{Lemma}

\newtheorem{assumption}{Assumption}
\newtheorem{proposition}{Proposition}[section]
\newtheorem{remark}{Remark}[section]

\def\FDR{\operatorname{FDR}}

\def\FDP{\operatorname{FDP}}

\title{\textbf{Moving-Window FDP-Guided Adaptive Online Multiple Testing}}

\date{\today}

\begin{document}

\author{Lin Lu$^{*1}$,\ Yuyang Huo$^{*2}$,\ Haojie Ren$^{\text{†}3}$, Zhaojun Wang$^{1}$,\  and Changliang Zou$^{\text{†}1}$              \\
{$^1${\small\it School of Statistics and Data Sciences,}} 
{{\small \it Nankai University, Tianjin, China}} \\
{$^2${\small\it{School of Management, University of Science and Technology of China,
       Hefei, China}}}\\
{$^3${\small\it{School of Mathematical Sciences, Shanghai Jiao Tong University, Shanghai, China}}}\\
}

\date{}

\maketitle 
\enlargethispage{2\baselineskip}

\def\thefootnote{*}\footnotetext{The first two authors equally contributed to this work.}\def\thefootnote{\arabic{footnote}}
\def\thefootnote{†}\footnotetext{Correspondence to: Haojie Ren <haojieren@sjtu.edu.cn>, Changliang Zou<nk.chlzou@gmail.com> }\def\thefootnote{\arabic{footnote}}

\begin{abstract}
We study adaptive online multiple testing with feedback, where the true hypothesis
state is revealed after each testing decision.
In evolving data streams, cumulative error measures
may fail to reflect the reliability of recent discoveries,
and testing thresholds may become inactive and
prevent further discoveries. 
Our goal is to control false discoveries over a user-specified window of $w$ recent tests while ensuring that testing can resume after threshold inactivity. To this end, we adopt the moving-window false discovery
proportion ($\FDP_w$) as a localized error measure
and propose \textsf{M}oving-window FDP-guided \textsf{A}daptive \textsf{R}ejection \textsf{T}hresholding (\textsf{MART}), which adjusts testing
thresholds adaptively based on recent $\FDP_w$ feedback. 
To improve discovery efficiency, we further develop \textsf{S}tate-augmented \textsf{MART} (\textsf{SMART}), which separates error accumulation from threshold adjustment to enable more aggressive recovery from threshold inactivity, together with adaptive parameter selection. Both methods provide deterministic guarantees for long-run control
of the time-averaged $\FDP_w$ and finite-time threshold recovery
under arbitrary data streams. Under additional stochastic and stability conditions, asymptotic
pointwise control of expected $\FDP_w$ 
is also established. 
Simulations and real-data experiments demonstrate
the effectiveness of the proposed methods under
stationary and changing distributions.
\end{abstract}

\noindent%
{\it Keywords:} Online conformal inference, distribution shifts, conformal testing, moving-window FDP, alpha-death, time series



\section{Introduction}

Many real-time decision-making applications, such as online candidate
screening \citep{singh2010prospect} and real-time alignment of
large language models \citep{huang2025survey}, require a decision on whether to
select each candidate upon arrival.
Such applications often need to limit the proportion of erroneous
selections. 
This motivates an online multiple testing formulation, where rejecting a null hypothesis corresponds to selecting a candidate. 

Consider a potentially infinite sequence of hypotheses arriving
one at a time. 
At each time~$t$, an irrevocable decision $\delta_t\in\{0,1\}$
must be made using only the information available at that time,
where $\delta_t=1$ denotes rejection. The data underlying these decisions may be dependent and
nonstationary. 
Let $\theta_t\in\{0,1\}$ denote the true state of the $t$-th
hypothesis, with $\theta_t=0$ indicating a true null
and $\theta_t=1$ otherwise. 
The testing problem at time~$t$ is
\[
\mathbb{H}_{0t}: \theta_t = 0
\quad \text{vs.} \quad
\mathbb{H}_{1t}: \theta_t = 1.
\]
The decision is based on a testing score $s_t$, with smaller
values indicating stronger evidence against the null. Without loss of generality, we assume $s_t\in[0,1]$.
Examples include $p$-values \citep{javanmard2018online}
and estimated local false discovery rates
\citep{gang2023structure,huo2024realtime}.
 Given an adaptive testing threshold $\beta_t$, the decision rule is
$\delta_t=\mathbf{1}\{s_t\leq\beta_t\}$\footnote{We adopt the convention
$\delta_t=0$ when $s_t=\beta_t=0$. In this case, the rejection
indicator is equivalently
$\delta_t=\mathbf{1}\{\beta_t>0,\ s_t\le\beta_t\}$.
We suppress this boundary convention in the notation for simplicity.}. 
 After each decision, the true state $\theta_t$ is revealed
before the next test, providing feedback for future
threshold updates. 
Such post-decision feedback arises naturally in online conformal selection, where the response is observed after each testing decision
\citep{humbert2025onlineselectiveconformalinference,lu2026feedback}. 
For instance, in sequential hiring, $\theta_t$ indicates whether
the $t$-th applicant meets the job requirements.
A subsequent assessment reveals this state, providing feedback
for future hiring decisions.


A standard error criterion in online multiple testing is the
false discovery proportion (FDP) and its expectation, the false
discovery rate (FDR) \citep{Benjamini1995ControllingTF}, defined as
\begin{equation}
\FDP(t)
=
\frac{V(t)}{1\vee R(t)}
=
\frac{\sum_{j=1}^{t}\delta_j(1-\theta_j)}
     {1\vee\sum_{j=1}^{t}\delta_j},
\qquad
\FDR(t)=\mathbb{E}[\FDP(t)],
\end{equation}
where $V(t)$ and $R(t)$ denote the cumulative numbers of false
and total rejections, respectively.
Classical online multiple testing procedures aim to control
$\FDR(t)\leq\alpha$ for all $t\in\mathbb{N}$
\citep{javanmard2018online,ramdas2017online}.

\subsection{Moving-Window FDP: A Localized Error Criterion}
In applications involving rapid decisions over a long
horizon, users often need to assess the quality
of recent discoveries, not just cumulative performance \citep{gama2013evaluating}. This is particularly important when data distribution shifts 
over time, rendering historical observations less
representative of current conditions
\citep{gibbs2024conformal}. These challenges highlight the need for reliable error assessment
in evolving data streams. In online multiple testing, however, 
the cumulative FDP does not directly address this need,
because earlier true discoveries can dilute the contribution
of recent false discoveries. 
For example, if the first 900 tests yield true discoveries
and the next 100 yield false discoveries, then
$\FDP(1000)=0.1$, although the FDP over the most recent
100 time steps equals $1$.
Thus, reliable cumulative performance does not necessarily
imply reliable recent discoveries, motivating the use
of temporally localized error criteria.

To make the evaluation horizon explicit, let
$w\in\mathbb{N}$ denote the user-specified number
of recent testing steps over which discovery quality
is assessed. 
We consider the following moving-window FDP, 
\begin{equation}
\FDP_w(t)
=
\frac{
\sum_{j=\max(1,t-w+1)}^{t}\delta_j(1-\theta_j)
}{
1\vee\sum_{j=\max(1,t-w+1)}^{t}\delta_j
},
\label{eq:mw_fdp}
\end{equation}
which measures the proportion of false discoveries among
rejections made within the most recent $w$ time steps. For example, with daily testing,
$w=30$ or $365$ captures testing performance over approximately
the past month or year, respectively \citep{dal2017credit}. When $w=t$, it coincides with the cumulative FDP.
For fixed finite $w$, decisions outside the window
no longer contribute to the criterion, allowing it
to reflect recent testing performance without the
influence of distant past discoveries. A related notion is the decaying-memory FDR
of \citet{ramdas2017online}, which exponentially down-weights
past discoveries and errors. The moving-window FDP shares
this motivation while providing an explicit, user-specified
memory horizon rather than an implicit one determined by
a decay parameter.

Beyond assessing recent discovery quality, moving-window FDP feedback
also facilitates recovery from \emph{alpha-death}, a state in which
testing thresholds become so low that rejections cease. Such inactivity
can arise after prolonged periods with few signals and persist even
when signals become more abundant \citep{ramdas2017online}. 
Preventing such freezing requires threshold adaptation to
continue even in the absence of new rejections.
With post-decision feedback, the realized moving-window FDP
provides a natural signal for this adaptation. After $w$ consecutive steps without rejections, all previous
rejections have left the window, so $\FDP_w(t)=0$.
Our update exploits this finite-memory property by increasing
the testing threshold whenever $\FDP_w(t)<\alpha$,
thereby enabling \emph{threshold recovery}, whereby a
nonpositive threshold becomes positive again.

 \subsection{Our Approach and Contributions} \label{sec:contributions}
 
We develop an online multiple testing procedure termed
MART (Moving-window FDP-guided Adaptive Rejection
Thresholding), along with its state-augmented extension,
SMART. The central idea is to adapt the testing threshold
according to the discrepancy between the target
level $\alpha$ and the realized moving-window FDP.
When recent false discoveries are excessive, the
threshold is decreased; when the recent window
contains few false discoveries, it is increased
to encourage further discoveries.

We first introduce \text{MART}, which uses an upper-truncated
threshold update.
We then develop a state-augmented extension,
\text{SMART}, which separates an untruncated
latent state that accumulates error feedback from
the operational testing threshold.
This separation enables more flexible threshold
adjustment and recovery while preserving the
error-accounting structure needed for theoretical
guarantees.

Our main contributions are summarized as follows.

\begin{enumerate}

\item[(i)]
\emph{Distribution-free moving-window FDP control
and finite-time recovery.}
We establish deterministic control of the
long-run time-averaged moving-window FDP under
arbitrary data streams.
In particular, both MART and SMART satisfy
\[
\limsup_{T\to\infty}
\frac{1}{T}\sum_{t=1}^{T}\FDP_w(t)
\leq\alpha.
\]
These guarantees remain valid under arbitrary
distribution shifts and temporal dependence.
We also establish explicit finite-time recovery
bounds, ensuring that inactive testing thresholds
return to the active region within a bounded
number of steps.

\item[(ii)]
\emph{State-augmented adaptive testing.} 
We develop SMART to enhance testing power during
recovery through a state-augmented update that retains
past error feedback.
Tailored to moving-window FDP feedback, this mechanism
allows testing to resume even when past feedback would
otherwise keep the threshold inactive.
We further develop adaptive parameter-selection rules
to balance additional discoveries against false-discovery
risk.

\item[(iii)]
\emph{Asymptotic pointwise moving-window FDR control.}
Beyond the distribution-free time-averaged
guarantee, we establish asymptotic control of
$\mathbb{E}[\FDP_w(t)]$ under additional stochastic
and stability conditions, covering i.i.d.\ models
and specified stable AR(1) environments.
These results complement the long-run average
guarantees by providing asymptotic error control
for individual moving windows.

\end{enumerate}

\subsection{Related Work}
\label{sec:related-work}

Our methodology is closely connected to two lines of research:
online multiple testing and online conformal inference.
Here, we briefly review relevant developments in both areas
and highlight the distinctions between our framework and
existing approaches.

\paragraph{Online multiple testing.}
Online multiple testing originated with the $p$-value-based
alpha-investing framework \citep{foster2008alpha}, in which
rejection decisions take the form
$\delta_t=\mathbb{I}\{p_t\leq\beta_t\}$,
with adaptively chosen testing thresholds $\beta_t$.
This framework was subsequently extended through
generalized alpha-investing (GAI) and procedures such as
LORD++, SAFFRON, and ADDIS
\citep{aharoni2014generalized,javanmard2018online,ramdas2017online,
ramdas2018saffron,tian2019addis}.
These procedures can suffer from alpha-death,
where testing thresholds become too small to yield further
rejections.
Decaying-memory FDR \citep{ramdas2017online} also emphasizes recent
discoveries, but its associated procedures still rely on the GAI
framework and its underlying assumptions.
Further developments have addressed asynchronous
testing \citep{Zrnic2021asynchronous,yao2026safe}
and alternative forms of testing evidence, including
local false discovery rates \citep{gang2023structure}
and $e$-values
\citep{xu2024online,zhang2025egai,kuang2026score}.  More recently, feedback-enhanced GAI
\citep{lu2026feedback} and OnlineSCI
\citep{humbert2025onlineselectiveconformalinference}
have incorporated revealed feedback into
threshold adaptation, while retaining cumulative
error criteria.
Our framework instead uses moving-window FDP feedback
to assess recent discovery quality, achieving deterministic
long-run average error control and finite-time threshold
recovery from alpha-death under arbitrary data streams.

\paragraph{Online conformal inference.}
Conformal inference constructs prediction intervals with
a target coverage level \citep{vovk2005algorithmic}.
Our adaptive updates are motivated by its online extensions,
which aim to maintain this coverage as data arrive
in evolving environments. 
Adaptive Conformal Inference (ACI)
\citep{gibbs2021adaptive} introduced an online feedback
update with distribution-free long-run coverage
guarantees under arbitrary data streams.
Subsequent work has developed expert aggregation
\citep{zaffran2022adaptive}, adaptive step-size
selection \citep{gibbs2024conformal}, control-theoretic
updates \citep{angelopoulos2023conformal}, strongly
adaptive regret guarantees \citep{bhatnagar2023improved},
and decaying-step-size methods
\citep{angelopoulos2024online}.
More recent approaches incorporate error quantification
and predictable structure into online conformal updates
\citep{wu2025error,hu2026distribution}.
Conservative updates in online conformal inference can yield
uninformative or even infinite prediction intervals, whereas
in online multiple testing they can halt discoveries through 
alpha-death.
Our moving-window feedback enables finite-time threshold recovery.
SMART also shares the spirit of Conformal PID \citep{angelopoulos2023conformal} by retaining
accumulated feedback through a latent state.

\subsection{Organization of the paper}

The remainder of the paper is organized as follows. Section~\ref{sec:aomt} introduces the MART procedure and its
theoretical guarantees, and Section~\ref{sec:state-augmented} develops
SMART and presents the corresponding adaptive parameter
selection rules, while Section~\ref{sec:aomt-up-stationary} studies
pointwise moving-window FDR behavior under stationarity.
Sections~\ref{sec:simu-experiments} and~\ref{sec:real-app} report the
simulation and real-data studies, respectively.
Finally, Section~\ref{sec:conclu} concludes the paper.

\section{MART: Moving-Window FDP-Guided Adaptive Testing}
\label{sec:aomt}

\subsection{The MART Procedure}
\label{subsec:AOMT}

We first introduce \textsf{MART}, a basic adaptive online testing
procedure that adjusts testing thresholds based on
moving-window FDP feedback.
At each time $t$, after observing the testing score $s_t$
and making the rejection decision
$\delta_t$,
the true hypothesis state $\theta_t$ is revealed.
The threshold is then updated according to
\begin{equation}
    \beta_{t+1}
    =
    \min\left\{
    1,\,
    \beta_t+\gamma\bigl(\alpha-\FDP_w(t)\bigr)
    \right\},
    \label{eq:ogd}
\end{equation}
where $\gamma>0$ is a fixed step size. At each time $t$, the testing decision is made according to
$\delta_t=\mathbb{I}\{s_t\leq\beta_t\}$. We adopt the convention $\delta_t=0$ when $\beta_t\leq0$.
The complete MART procedure is summarized in
Algorithm~\ref{alg:aomt}.

The intuition behind \eqref{eq:ogd} is straightforward:
the update decreases the threshold when
$\FDP_w(t)>\alpha$ and increases it when
$\FDP_w(t)<\alpha$.
This feedback-based adaptation follows a similar principle as ACI \citep{gibbs2021adaptive},
which adjusts the nominal miscoverage level according to
previously observed coverage errors.
Here, we apply this principle to online multiple testing,
using the moving-window FDP as the feedback signal.
The upper truncation ensures $\beta_t\leq1$
while allowing negative thresholds, thereby preserving
the effect of previous downward adjustments.
Importantly, the update satisfies $ \gamma\bigl(\FDP_w(t)-\alpha\bigr)
    \leq \beta_t-\beta_{t+1},$
which, upon summation and together with a uniform lower
bound on $\beta_t$, establishes long-run control
of the time-averaged $\FDP_w$.
Moreover, the finite-memory structure of $\FDP_w(t)$
enables the threshold to recover from nonpositive values
after rejections cease.
These properties are formalized in
Section~\ref{subsec:theory-base}.

\begin{algorithm}[!htbp]
\caption{MART: Moving-window FDP-guided Adaptive Rejection Thresholding}
\label{alg:aomt}
\begin{algorithmic}[1]
\REQUIRE Target level $\alpha\in(0,1)$,
         fixed window size $w\in\mathbb N$,
         step size $\gamma>0$.
\STATE Initialize $\beta_1=\alpha$.
\FOR{$t=1,2,\dots$}
    \STATE Observe $s_t$; set
    $\delta_t=\mathbf{1}\{s_t\leq\beta_t\}$.
    \STATE Observe feedback $\theta_t$ and compute $\FDP_w(t)$.
    \STATE Update
    $\beta_{t+1}=
    \min\{1,\beta_t+\gamma(\alpha-\FDP_w(t))\}$.
\ENDFOR
\STATE \textbf{Output:} Rejection set $\mathcal{R}=\{t:\delta_t=1\}$.
\end{algorithmic}
\end{algorithm}

\subsection{Theoretical Guarantees of MART}
\label{subsec:theory-base}

We establish two distribution-free guarantees for MART:
deterministic long-run control of the time-averaged
moving-window FDP and finite-time recovery from
threshold inactivity.

\begin{theorem}[Average $\FDP_w$ control for MART]
\label{thm:upper-trunc}
Consider Algorithm~\ref{alg:aomt} with
$\alpha\in(0,1)$, $w\in\mathbb N$, and $\gamma>0$.
For any data stream with $s_t\in[0,1]$ and
$\theta_t\in\{0,1\}$,
\[
    \beta_t>-w\gamma(1-\alpha),
    \qquad t\geq1.
\]
Moreover, for every $T\geq1$,
\begin{equation}
    \frac{1}{T}\sum_{t=1}^{T}\FDP_w(t)
\leq
\alpha+\frac{\alpha}{T\gamma}
+\frac{w(1-\alpha)}{T}.
    \label{eq:upper-trunc-bound}
\end{equation}
Consequently,
\[
    \limsup_{T\to\infty}
    \frac1T\sum_{t=1}^T\FDP_w(t)
    \leq\alpha.
\]
\end{theorem}

Theorem~\ref{thm:upper-trunc} provides a deterministic guarantee
without independence, stationarity, or exchangeability assumptions.
For fixed $\gamma$, the finite-sample excess over $\alpha$
is $O(T^{-1})$. More specifically, the bound is a uniform
worst-case upper bound over all data streams. The two remainder terms reflect the effects of initialization
and finite-window feedback, respectively. In particular, a false
rejection can contribute to up to $w$ consecutive moving-window
assessments, allowing its negative feedback to persist over this
period. The guarantee concerns the time-averaged performance of successive
local assessments. Let $U_T$ be uniformly distributed on $\{1,\ldots,T\}$,
independently of the realized testing trajectory
$\mathcal D_T=\{(s_t,\theta_t,\delta_t)\}_{t=1}^T$. Then
\[
\mathbb E[\FDP_w(U_T)\mid\mathcal D_T]
=
\frac{1}{T}\sum_{t=1}^{T}\FDP_w(t).
\]
Thus, the time-averaged FDP can be interpreted as the expected
moving-window FDP at a uniformly sampled audit time, conditional
on the realized data stream. This parallels the distribution-free time-averaged coverage
guarantees of adaptive conformal inference
\citep{gibbs2021adaptive}.


Moving-window feedback provides exact forgetting,
which enables a finite-time recovery mechanism consisting
of two stages:

\begin{itemize}
    \item \emph{Flush-out phase.}
    Suppose the threshold becomes non-positive at time
    $\tau$. As long as it remains non-positive, no new
    rejections enter the window.
    If recovery has not occurred earlier, all previous
    rejections have exited the window by time
    $\tau+w-1$, so that
    $\FDP_w(\tau+w-1)=0$.

    \item \emph{Restart phase.}
    Once the window is clear, $\FDP_w(t)=0$ throughout
    the remaining inactive period, and the threshold
    update becomes
    \[
        \beta_{t+1}
        =
        \min\{1,\beta_t+\gamma\alpha\}.
    \]
    
Since $\beta_t\geq-w\gamma(1-\alpha)$ by
Theorem~\ref{thm:upper-trunc}, the testing threshold
can fall below zero by at most $w\gamma(1-\alpha)$. The positive increments therefore drive the
    threshold above zero within a finite number of steps.
\end{itemize}

The following theorem establishes a uniform
upper bound on the recovery time.

\begin{theorem}[Finite-time recovery from alpha-death for MART]
\label{thm:alpha-death}
Consider Algorithm~\ref{alg:aomt} under the conditions
of Theorem~\ref{thm:upper-trunc}.
For any time $\tau$ such that $\beta_\tau\leq0$,
define the recovery time
\[
    \tau_{\mathrm{rec}}
    =
    \inf\{t>\tau:\beta_t>0\}.
\]
Then
\begin{equation}
    \tau_{\mathrm{rec}}-\tau
    \leq
    w-1+
    \left\lceil\frac{w(1-\alpha)}{\alpha}\right\rceil
    =
    \left\lceil\frac{w}{\alpha}\right\rceil-1.
    \label{eq:base-recovery-bound}
\end{equation}
\end{theorem}

\begin{remark}[Comparison with OnlineSCI]
  OnlineSCI \citep{humbert2025onlineselectiveconformalinference}
also considers online multiple testing with revealed outcomes,
using feedback to control cumulative FDP.
In our notation, its basic threshold update takes the form
\[
\beta_{t+1}
=
\beta_t
+
\gamma_t\{\alpha-(1-\theta_t)\}\delta_t.
\]
The threshold is adjusted according to the correctness
of each rejection, while no update occurs in the absence
of rejections.
Consequently, once the threshold becomes non-positive,
no further rejections occur and the update freezes,
leading to alpha-death. 
This illustrates that feedback alone does not ensure
recovery. 
Further details are provided in
Appendix~\ref{sec:aomt-onlinesci}.
\end{remark}

Despite these guarantees, MART has two limitations.
First, the threshold $\beta_t$ both accumulates FDP feedback
and determines rejections. Once it becomes negative, subsequent increases must first
offset its negative value before new rejections can occur.
During this recovery period, even strong signals may be missed. Simply truncating the threshold to $[0,1]$ can remove
this negative value, but would also disrupt the error-control
argument. Second, the long-run guarantee requires a fixed step
size $\gamma$, as time-varying step sizes do not generally
preserve control of the time-averaged $\FDP_w$.
These limitations motivate the state-augmented
formulation introduced next.

\section{SMART: A State-Augmented Extension of MART}
\label{sec:state-augmented}

To enable more flexible threshold adjustment in MART,
we decouple the threshold $\beta_t$ used for testing
from the task of recording the error history by introducing
an unconstrained latent state. 
This separation allows the actual rejection threshold to remain
nonnegative and to be boosted when the recent window contains
no false discoveries, while preserving the time-averaged
moving-window FDP guarantee.

\subsection{SMART: State-augmented MART}\label{subsec:AOMT-SA}

We introduce an untruncated latent state $z_t\in\mathbb R$
to accumulate moving-window FDP feedback and an operational
testing threshold $\beta_t\in[0,1]$.
Letting $e_t=\alpha-\FDP_w(t)$, the
\textsf{State-augmented MART} (\textsf{SMART}) updates are
\begin{align}
z_{t+1}
&=z_t+\eta e_t,
\label{eq:z-update}\\
\beta_{t+1}
&=
\begin{cases}
\Pi_{[0,h_{t+1}]}
\bigl(z_{t+1}+\gamma e_t+M\bigr),
& \text{if } \FDP_w(t)=0,\ z_t\le0,\\[4pt]
\Pi_{[0,1]}
\bigl(z_{t+1}+\gamma e_t\bigr),
& \text{otherwise},
\end{cases}
\label{eq:beta-sa}
\end{align}
with initialization $z_1=\beta_1=\alpha$.
Here, $\eta>0$ governs feedback accumulation,
$\gamma\ge0$ provides a proportional correction
to the testing threshold and is referred to as
the proportional gain, and $M\ge0$ controls the magnitude of the restart boost.
The operator
$\Pi_{[a,b]}(x)=\min\{b,\max\{a,x\}\}$
denotes truncation to $[a,b]$, and
$h_{t+1}\in(0,1]$ is an adaptively selected restart cap.
By truncating only the operational threshold,
SMART enables flexible threshold adjustment while
preserving cumulative FDP feedback in the latent state.

We further exploit this flexibility during restart,
which is activated when $\FDP_w(t)=0$ and $z_t\le0$. 
The current window contains no false discoveries, but
the cumulative effect of earlier feedback has left the latent
state nonpositive. In this regime, SMART allows
the $\beta_t$ to be boosted before the $z_t$ returns to a nonnegative value, thereby reducing
the loss of potential discoveries during restart. 
The cap $h_{t+1}\in(0,1]$ controls the restart threshold:
a larger cap may allow more true discoveries, but also increases the risk of false rejections that contaminate the moving window.

To prevent excessive false discoveries during restart,
we use $\Pi_{[0,h_{t+1}]}(z_{t+1}+\gamma e_t+M)$
rather than setting $\beta_{t+1}=h_{t+1}$ directly.
The parameter $M$ facilitates recovery by offsetting
the negative latent state, while retaining $z_{t+1}$
preserves accumulated FDP debt, allowing past errors
to constrain the restart boost.
In our experiments, we set $M=1$, matching the scale
of the operational threshold $\beta_t\in[0,1]$.
This choice allows the threshold to reach the restart
cap when the latent state is sufficiently large, while
remaining responsive to past FDP feedback. The sensitivity analysis in Appendix~\ref{app:window-sensitivity}
provides further empirical support for this choice.

After $w$ consecutive steps without rejections,
$\FDP_w(t)=0$ and $e_t=\alpha$, so the latent state
increases until the threshold becomes active again.
This self-regulating mechanism underlies the deterministic
lower bound on the latent state and the resulting
time-averaged moving-window FDP guarantee.

The complete SMART procedure is summarized in
Algorithm~\ref{alg:aomt-sa}. As with the step size $\gamma$ in MART, the latent-state
step size $\eta$ is kept fixed to retain the telescoping
structure. Because the latent-state update~\eqref{eq:z-update}
is untruncated, the telescoping identity
\begin{equation}
    \frac1T\sum_{t=1}^{T}e_t
    =
    \frac{z_{T+1}-z_1}{T\eta}
    \label{eq:z-telescope}
\end{equation}
holds deterministically for every realization,
regardless of how often the operational threshold
reaches its boundaries. This identity provides
the basis for the deterministic moving-window FDP
guarantee established in Theorem~\ref{thm:sa-longrun}. 

\begin{algorithm}[!htbp]
\caption{SMART: State-augmented MART}
\label{alg:aomt-sa}
\begin{algorithmic}[1]
\REQUIRE $\alpha\in(0,1)$, $w\in\mathbb{N}$, $\eta > 0$, $\gamma \ge 0$,
         $M \geq 0$, adaptive upper bound sequence $\{h_t\}$.
\STATE Initialize $\beta_1 = z_1 = \alpha$.
\FOR{$t = 1, 2, \dots$}
    \STATE Observe $s_t$; set $\delta_t = \mathbf{1}\{s_t \le \beta_t\}$.
    \STATE Observe feedback $\theta_t$; compute
           $e_t = \alpha - \FDP_w(t)$.
    \STATE Update latent state: $z_{t+1} = z_t + \eta\, e_t$.
    \IF{$\FDP_w(t) = 0$ and $z_t \le 0$}
        \STATE \textbf{(Restart phase)} $\beta_{t+1} = \Pi_{[0,\,h_{t+1}]}\!\bigl(z_{t+1} + \gamma e_t + M\bigr)$.
    \ELSE
        \STATE \textbf{(Normal phase)}\phantom{xx} $\beta_{t+1} = \Pi_{[0,1]}\!\bigl(z_{t+1} + \gamma e_t\bigr)$.
    \ENDIF
\ENDFOR
\STATE \textbf{Output:} Rejection set $\mathcal{R}=\{t:\delta_t=1\}$.
\end{algorithmic}
\end{algorithm}

\begin{remark}[Connection to Conformal PI Control]
\label{rem:conformal-pid}
The SMART update admits a control-theoretic
interpretation closely related to conformal PID
control \citep{angelopoulos2023conformal}.
The latent state $z_t$ accumulates past FDP deviations,
acting as an integral (I) component, while $\gamma e_t$
provides a proportional (P) correction. Online multiple testing introduces an additional concern: signals
arriving while the testing threshold remains inactive are missed.
SMART therefore goes beyond a direct application of conformal PI
control by incorporating a restart boost that can reactivate testing
before the latent state has fully recovered, while preserving the
accumulated FDP feedback. 

\end{remark}

\begin{remark}[Bandit feedback]
We primarily consider \emph{full feedback}, where the true state
$\theta_t$ is revealed after each testing decision. Under the weaker
\emph{bandit feedback} setting \citep{neu2010online}, $\theta_t$ is
revealed only for rejected hypotheses ($\delta_t=1$).
Since these revealed states suffice to compute $\FDP_w(t)$,
SMART's guarantees of time-averaged moving-window FDP control
and finite-time threshold recovery remain valid under bandit feedback.
Full feedback may improve the estimation of the
restart cap $h_t$, but is not required for these
guarantees. This contrasts with standard online
conformal inference, which typically assumes
feedback for all instances.
\end{remark}

We first state the deterministic control guarantee for fixed $\gamma$ and an arbitrary restart cap sequence $h_t\in(0,1]$.

\begin{theorem}[Average $\FDP_w$ control for SMART under fixed $\gamma$]
\label{thm:sa-longrun}
Consider SMART~\eqref{eq:z-update}--\eqref{eq:beta-sa} with
$\eta>0$, $\gamma\ge0$, $M\ge0$, $z_1=\beta_1=\alpha$,
and an arbitrary cap sequence $h_t\in(0,1]$.
For every stream with $s_t\in[0,1]$,
\begin{equation}
 z_t>L_M:=-M-\gamma\alpha-\eta w(1-\alpha),
 \qquad t\ge1.
 \nonumber
\end{equation}
Consequently, for every $T\ge1$,
\begin{equation}
 \frac1T\sum_{t=1}^T\FDP_w(t)
 \le\alpha+
 \frac{\alpha(1+\gamma)+M+\eta w(1-\alpha)}{T\eta},
 \label{eq:sa-bound}
\end{equation}
and the corresponding time-average limsup is at most $\alpha$. 
\end{theorem}

Theorem~\ref{thm:sa-longrun} shows that restart
boosting preserves pathwise time-averaged
moving-window FDP control for arbitrary data
streams and restart cap sequences.

We next establish finite-time recovery of the
operational testing threshold.
The recovery bound follows from the finite-memory
structure of $\FDP_w(t)$ and the latent-state dynamics.
Although the lower bound on $z_t$ depends on $M$,
the resulting uniform recovery-time bound is independent of $M$.

\begin{theorem}[Finite-time recovery from alpha-death for SMART]
\label{thm:sa-recovery}
Consider SMART~\eqref{eq:z-update}--\eqref{eq:beta-sa} with
$\alpha\in(0,1)$, $w\in\mathbb{N}$, $\eta>0$, $\gamma\ge0$,
$M\ge0$, $z_1=\beta_1=\alpha$, and $h_t\in(0,1]$ for every $t$.
Assume $s_t\in[0,1]$ and use the convention that a zero testing
threshold produces no rejection. Define zero-threshold onset
and recovery times as in Theorem~\ref{thm:alpha-death}.
For any finite onset $\tau$,
\begin{equation}
    \tau_{\mathrm{rec}}-\tau
    \le \left\lceil\frac{w}{\alpha}\right\rceil-1.
    \label{eq:sa-recovery}
\end{equation}
\end{theorem}

Theorem~\ref{thm:sa-recovery}
concerns the first reactivation of the
operational threshold, not the recovery
of the latent state to a nonnegative value.
Testing may resume while $z_t<0$, and
subsequent false discoveries can trigger
further inactive periods and delay
latent-state recovery. This motivates
the restart-efficiency analysis in
Section~\ref{sec:restart-threshold}, which
balances true discoveries during restart
against the contamination cost of false
discoveries.


\subsection{Adaptive Parameter Selection in SMART}
\label{sec:para-sel-AOMT-SA}

We adapt the proportional gain $\gamma$ and the restart
cap $h_t$ to improve detection efficiency. These parameters serve distinct purposes: $\gamma$ controls how strongly
the testing threshold responds to recent FDP feedback,
whereas $h_t$ determines the extent of threshold
boosting during restart.
We therefore develop separate parameter-selection
rules, adapting $\gamma$ during non-restart periods
and selecting $h_t$ for restart episodes.

\subsubsection{Adaptive Selection of the Proportional Gain}
\label{sec:param-selection}

Let $\Gamma=\{\gamma^{(k)}\}_{k=1}^{K}$ be a finite candidate grid.
For each candidate $\gamma^{(k)}$, we run an unboosted
probe recursion in parallel to evaluate its recent
testing performance. Since the feedback $\theta_t$
is fully observed, we measure the performance of
each probe using its moving-window empirical power
\begin{equation}
    S_t^{(k)}
    :=
    \frac{
        \sum_{i=\max\{1,t-w+1\}}^{t}
        \delta_i^{(k)}\theta_i
    }{
        1\vee
        \sum_{i=\max\{1,t-w+1\}}^{t}
        \theta_i
    }
    \in[0,1],
    \label{eq:probe-score}
\end{equation}
where $\delta_i^{(k)}$ is the rejection indicator
generated by the probe with proportional gain
$\gamma^{(k)}$. The score is set to zero when
the window contains no alternatives.

To favor candidates with higher recent power,
we adopt an exponential-weighting rule inspired
by classical Hedge algorithm \citep{freund1997decision}.
Unlike standard Hedge, which accumulates historical
performance, our weights depend only on the most
recent window.
During normal testing, the weights are given by 
\begin{equation}
    \omega_t^{(k)}
    =
    \frac{
        \exp\{\xi S_{t-1}^{(k)}\}
    }{
        \sum_{j=1}^{K}
        \exp\{\xi S_{t-1}^{(j)}\}
    },
    \qquad k=1,\ldots,K,
    \label{eq:hedge-weights-local}
\end{equation}
where $\xi>0$ controls their concentration.
The adaptive proportional gain is then $ \gamma_t
    =
    \sum_{k=1}^{K}
    \omega_t^{(k)}\gamma^{(k)}.$
During restart, the probes may yield few
or no true discoveries, making their empirical
power scores nearly indistinguishable.
We therefore freeze the weights until normal testing
resumes, avoiding uninformative updates.

Since $\gamma_t$ is a convex combination of the candidate
gains, it satisfies
\[
    0\le\gamma_{\min}\le\gamma_t\le\gamma_{\max},
    \qquad
    \gamma_{\min}:=\min_{1\le k\le K}\gamma^{(k)},
    \quad
    \gamma_{\max}:=\max_{1\le k\le K}\gamma^{(k)}.
\]
With $\eta$ fixed, the latent-state telescoping
identity~\eqref{eq:z-telescope} remains unchanged.
The arguments in Theorems~\ref{thm:sa-longrun}
and~\ref{thm:sa-recovery} extend to uniformly bounded
nonnegative gain sequences, yielding the following
guarantees.

\begin{proposition}[Average $\FDP_w$ control for SMART under adaptive $\gamma$]
\label{prop:adaptive-sa-longrun}
Let $\eta>0$ and $M\ge0$ be fixed.
Replace $\gamma$ in~\eqref{eq:beta-sa} by any sequence
$\gamma_t\in[\gamma_{\min},\gamma_{\max}]$, where
$0\le\gamma_{\min}\le\gamma_{\max}<\infty$,
and let $h_t\in(0,1]$.
With $z_1=\beta_1=\alpha$ and the convention that a
zero testing threshold produces no rejection, every
stream with $s_t\in[0,1]$ satisfies
\[
    z_t>L_M^{\gamma_{\max}}
    :=
    -M-\gamma_{\max}\alpha-\eta w(1-\alpha),
    \qquad t\ge1,
\]
and, for every $T\ge1$,
\[
    \frac1T\sum_{t=1}^{T}\FDP_w(t)
    \le
    \alpha+
    \frac{
        \alpha(1+\gamma_{\max})
        +M+\eta w(1-\alpha)
    }{T\eta}.
\]
In particular,
\[
    \limsup_{T\to\infty}
    \frac1T\sum_{t=1}^{T}\FDP_w(t)
    \le\alpha.
\]
\end{proposition}

\begin{proposition}[Finite-time recovery for SMART under adaptive $\gamma$]
\label{prop:adaptive-sa-recovery}

Under the conditions of Proposition~\ref{prop:adaptive-sa-longrun},
define zero-threshold onset and recovery times as in
Theorem~\ref{thm:sa-recovery}. For any finite onset $\tau$,
\begin{equation}
    \tau_{\mathrm{rec}}-\tau
    \le
    \left\lceil
        \frac{w}{\alpha}
        +\frac{\gamma_{\max}-\gamma_{\min}}{\eta}
    \right\rceil-1.
    \label{eq:adaptive-sa-recovery}
\end{equation}
\end{proposition}

Propositions~\ref{prop:adaptive-sa-longrun}
and~\ref{prop:adaptive-sa-recovery} establish that
gain adaptation preserves both pathwise long-run average
$\FDP_w$ control and finite-time recovery, regardless of
the predictive accuracy of the expert weights.
The additional recovery-time penalty depends only on the
gain range $\gamma_{\max}-\gamma_{\min}$ relative to $\eta$,
and vanishes when $\gamma_{\min}=\gamma_{\max}=\gamma$,
recovering the bound in Theorem~\ref{thm:sa-recovery}.
The recovery-time bound remains independent of $M$
and the positive restart cap sequence $\{h_t\}$.

\subsubsection{Adaptive Selection of the Restart Cap via Efficiency Maximization}
\label{sec:restart-threshold}

The restart cap $h_t$ controls the extent of threshold
boosting during restart.
A larger cap may yield more true discoveries, but also
increases the risk of false rejections, which contaminate
the moving window and can delay latent-state recovery. To characterize this trade-off and guide the selection
of $h_t$, we consider an idealized oracle policy with
a fixed restart threshold $h\in(0,1]$ and evaluate its
efficiency over a single restart episode as the expected
number of true discoveries per unit of expected
latent-state recovery time.

\paragraph{An idealized oracle restart policy.}
Under this policy, testing proceeds at threshold $h$
until a false rejection occurs at time $t$.
Testing is then suspended for the next $w-1$ steps,
during which the false rejection remains in the feedback
window. At time $t+w$, the false rejection leaves the
window, and testing resumes at threshold $h$ if the
latent state has not yet recovered.
This idealized restart-cycle model yields a tractable
efficiency criterion for selecting the restart cap.
Numerical results in Section~\ref{sec:design-validation}
suggest that the cap selected using this surrogate
model achieves near-optimal performance under the
actual SMART dynamics.

Throughout this subsection, we re-index time so that
$t=0$ denotes the beginning of a restart episode.
The analytical model starts with an empty
window and latent state
$z_0=-\eta x<0$, where $x>0$ represents
the scaled latent debt. All pre-episode
decisions are set to zero when constructing
the initial windows. The latent state evolves
according to
\[
    z_t
    =
    z_{t-1}
    +\eta\{\alpha-\FDP_w(t)\},
    \qquad t\ge1.
\]
Define $\tau_x(h)$ as the latent-state recovery time
and $N_x^+(h)$ as the number of true discoveries
collected before recovery:
\begin{equation}
    \tau_x(h)
    :=
    \inf\{t\ge1:z_t\ge0\},
    \qquad
    N_x^+(h)
    :=
    \sum_{t=1}^{\tau_x(h)}
    \delta_t\theta_t.
    \label{eq:true_discover}
\end{equation}
We measure restart performance through
the \emph{restart efficiency}
\[
    \frac{
        \mathbb E[N_x^+(h)]
    }{
        \mathbb E[\tau_x(h)]
    },
\]
which rewards true discoveries while
penalizing the time required to recover
the latent state.

\paragraph{Restart-Efficiency Approximation}
\label{restart-iid}

To derive an explicit oracle rule, we consider
a local i.i.d.\ two-group model during restart.
Suppose that $(s_t,\theta_t)$ are independent
and identically distributed, with
\begin{equation}
    s_t\mid\theta_t=0\sim G^{(0)},
    \qquad
    s_t\mid\theta_t=1\sim G^{(1)}.
    \label{eq:two-group-p}
\end{equation}
Here $G^{(0)}$ and $G^{(1)}$ denote the
null and non-null cumulative distribution functions
of the testing score, respectively, and
$\pi=\Pr(\theta_t=0)$ is the local null proportion.
Define
\[
    a(h)=\pi G^{(0)}(h),
    \qquad
    b(h)=(1-\pi)G^{(1)}(h),
\]
as the false- and true-rejection probabilities
at threshold $h$.

The oracle policy admits a renewal-reward
representation \citep{gallager1996discrete}.
For the analysis, we extend the policy beyond
the first recovery time and partition the
trajectory into cycles. Each cycle consists
of testing at threshold $h$ until the first
false rejection, followed by $w-1$ inactive
steps. Under the i.i.d.\ model, successive
cycles are independent and identically distributed.

Let $ \sigma_\tau(h)
    :=
    \inf\{t\ge\tau:s_t\le h,\ \theta_t=0\}$ denote the time of the first false rejection
in a cycle beginning at time $\tau$.
For $0<a(h)<1$, the expected cycle duration
and number of true discoveries are $\mathbb E[\sigma_1(h)]+w-1
    =
    1/{a(h)}+w-1,$
and $ \mathbb E\left[
        \sum_{t=1}^{\sigma_1(h)}
        \mathbf{1}\{s_t\le h,\theta_t=1\}
    \right]
    =
    {b(h)}/{a(h)},$
respectively. Let $\Delta(h)$ denote the expected latent-state
increment per cycle, scaled by $\eta$:
\[
    \Delta(h)
    :=
    \mathbb E\left[
        \sum_{j=1}^{\sigma_1(h)+w-1}
        \bigl\{\alpha-\FDP_w(j)\bigr\}
    \right],
\]
where the FDP sequence is evaluated within
a complete oracle cycle starting from an
empty window. The feasibility condition
$\Delta(h)>0$ ensures positive expected progress
toward latent-state recovery.

The following theorem characterizes the
limiting restart efficiency.

\begin{theorem}[Oracle restart efficiency]
\label{thm:oracle-restart}
Assume the local i.i.d.\ two-group model
\eqref{eq:two-group-p} and the idealized
oracle restart policy with empty initial
history described above.
For any $h\in(0,1]$ satisfying
$0<a(h)<1$ and $\Delta(h)>0$,
the expected recovery time is finite
for every $x>0$, and
\begin{equation}
    \lim_{x\to\infty}
    \frac{
        \mathbb E[N_x^+(h)]
    }{
        \mathbb E[\tau_x(h)]
    }
    =
    \frac{
        (1-\pi)G^{(1)}(h)
    }{
        1+\pi G^{(0)}(h)(w-1)
    }=\frac{b(h)}{1+a(h)(w-1)}.
    \label{eq:eff-limit-full}
\end{equation}
If $a(h)=0$, the restart efficiency
equals $b(h)$ for every $x>0$.
\end{theorem}

The result follows from a renewal-reward
argument. Under positive expected latent-state
drift, the number of cycles before recovery
grows with the initial debt. The expected
cycle duration and true-discovery reward
are $1/a(h)+w-1$ and $b(h)/a(h)$,
respectively. As established in
Appendix~\ref{proof:thm:oracle-restart},
the terminal-cycle corrections are
asymptotically negligible.

Theorem~\ref{thm:oracle-restart} suggests selecting the
restart cap by maximizing the limiting oracle efficiency,
subject to positive expected latent-state drift:
\begin{equation}
    h^\star
    \in
    \underset{
        h\in(0,1]:
        \,0<a(h)<1,\,
        \Delta(h)>0
    }{\arg\max}
    \;
    \frac{b(h)}{1+a(h)(w-1)}.
    \label{eq:hstar}
\end{equation}
We assume that the feasible set is nonempty and
a maximizer exists. This criterion balances the potential for true discoveries
against the window-clearing cost of false rejections.
Its practical effectiveness for finite initial debts under
the actual SMART recursion is examined numerically
in Section~\ref{sec:design-validation}.

\begin{remark}[Small-debt correction]
\label{rem:small-debt}
For a given scaled debt $x>0$, define
\[
    h_x^\star
    \in
    \underset{
        h\in(0,1]:
        \,0<a(h)<1,\,
        \Delta(h)>0
    }{\arg\max}
    \;
    \frac{
        (1-\pi)G^{(1)}(h)
    }{
        1+\pi G^{(0)}(h)(w-1)
        \left\{
            1-
            \bigl(1-\pi G^{(0)}(h)\bigr)^{x/\alpha}
        \right\}
    }.
\]
The same convention regarding the existence of a
maximizer applies. For each fixed feasible $h$, this
objective converges to the oracle criterion
\eqref{eq:hstar} as $x\to\infty$.
For small $x$, it reduces the effective contamination
penalty, providing a heuristic adjustment near
latent-state recovery.
\end{remark}

The oracle criterion~\eqref{eq:hstar} is derived under a
local i.i.d.\ model. We next examine its stability when
the data distribution varies gradually during a restart
cycle, by comparing the resulting one-cycle efficiency
with its frozen-distribution counterpart.
Consider an oracle restart cycle beginning at time $0$,
with an empty feedback window and a fixed testing
threshold $h\in(0,1]$.
Suppose that the pairs $(s_t,\theta_t)$, $t\ge0$,
are independent but not necessarily identically
distributed. Define
\[
    a_t(h)
    :=
    \Pr(s_t\le h,\theta_t=0),
    \qquad
    b_t(h)
    :=
    \Pr(s_t\le h,\theta_t=1).
\]
The threshold remains fixed throughout the active
phase of the cycle.

\begin{proposition}[Stability of the one-cycle efficiency under slow drift]
\label{prop:efficiency_slow_shift}
Consider an oracle restart cycle beginning at time $0$
with threshold $h\in(0,1]$.
Suppose that the pairs $(s_t,\theta_t)$,
$t\ge0$, are independent.
Assume further that, for some constants
$\underline a\in(0,1)$ and $\nu\ge0$,
\[
    a_t(h)\ge\underline a,
    \qquad
    |a_t(h)-a_0(h)|
    +
    |b_t(h)-b_0(h)|
    \le\nu t,
    \quad t\ge0.
\]

Let $\sigma(h)$ denote the first false-rejection
time in the cycle. Define the one-cycle efficiency as
\[
    \mathcal E^{\mathrm{cycle}}(h)
    :=
    \frac{
        \displaystyle
        \mathbb E\left[
            \sum_{t=0}^{\sigma(h)}
            \mathbf{1}\{s_t\le h,\theta_t=1\}
        \right]
    }{
        \mathbb E[\sigma(h)+1]+w-1
    }.
\]
Then
\begin{equation}
    \left|
        \mathcal E^{\mathrm{cycle}}(h)
        -
        \frac{b_0(h)}
             {1+(w-1)a_0(h)}
    \right|
    \le
    \frac{\nu}{w}
    \left\{
        \frac{1-\underline a}{\underline a^2}
        +
        \frac{2(1-\underline a)}{\underline a^3}
    \right\}.
    \label{eq:one-cycle-slow-drift}
\end{equation}
\end{proposition}

The lower bound on false-rejection probabilities
controls the duration of the active phase,
allowing the cumulative effect of distributional
drift to be bounded.
Proposition~\ref{prop:efficiency_slow_shift}
shows that the frozen-distribution criterion
approximates the one-cycle efficiency with
an error of order $\nu$ under gradual local
change. This provides theoretical support for
using recent observations to estimate the
local model when selecting restart thresholds.




In practice, the local null proportion $\pi$
and distributions $G^{(0)}$ and $G^{(1)}$
can be estimated from recent labeled observations
using standard empirical estimators
\citep{Sun2007,gang2023structure}.
At the beginning of each restart episode,
we substitute these estimates into the small-debt
correction criterion in Remark~\ref{rem:small-debt}
to obtain a data-adaptive restart cap
$\widehat h_{t+1}$, allowing it to respond to
changes in the local testing environment
while accounting for the remaining latent debt.
The selected cap is retained until the next restart entry.
Further implementation details are provided in
Appendix~\ref{app:restart-cap-implementation}.

In summary, Algorithm~\ref{alg:aomt-sa-adapt} integrates
state-augmented threshold updates, adaptive proportional-gain
selection, and data-driven restart-cap tuning into a unified procedure.

\begin{algorithm}[ht]
\caption{SMART with Adaptive Parameter Selection}
\label{alg:aomt-sa-adapt}
\begin{algorithmic}[1]
\REQUIRE $\alpha\in(0,1)$, $w\in\mathbb{N}$, fixed step size $\eta>0$,
         candidate grid
         $\Gamma=\{\gamma^{(k)}\}_{k=1}^{K}\subset[0,\infty)$,
         learning rate $\xi>0$, restart constant $M\geq0$.
\STATE Initialize
$\beta_1=z_1=\beta_1^{(k)}=z_1^{(k)}=\alpha$,
$\hat h_1=\alpha$, and $\omega_1^{(k)}=1/K$.
\FOR{$t=1,2,\dots$}
    \STATE Set
    $\gamma_t=\sum_{k=1}^{K}\omega_t^{(k)}\gamma^{(k)}$.
    \STATE Observe $s_t$ and set
    $\displaystyle
    \delta_t=\mathbf{1}\{s_t\le\beta_t\}$ and
    $\displaystyle
    \delta_t^{(k)}
    =\mathbf{1}\{s_t\le\beta_t^{(k)}\}$
    for $k=1,\ldots,K$.
    \STATE Observe $\theta_t$ and compute
    $\displaystyle
    e_t=\alpha-\FDP_w(t)$
    and the moving-window scores $S_t^{(k)}$.
    \STATE Update the latent states:
    $z_{t+1}=z_t+\eta e_t,
        \quad
        z_{t+1}^{(k)}
        =z_t^{(k)}
        +\eta\bigl(\alpha-\FDP_w^{(k)}(t)\bigr).$
    \IF{a new restart begins at $t+1$}
        \STATE Re-estimate $\hat h_{t+1}$ from the recent window
        (as in Section~\ref{sec:restart-threshold}).
    \ELSE
        \STATE $\hat h_{t+1}=\hat h_t$.
    \ENDIF
    \IF{$\FDP_w(t)=0$ and $z_t\le0$}
        \STATE \textbf{(Restart)}
        $\beta_{t+1}
        =
        \Pi_{[0,\hat h_{t+1}]}
        \bigl(z_{t+1}+\gamma_t e_t+M\bigr)$.
        \STATE Freeze the expert weights:
        $\omega_{t+1}^{(k)}=\omega_t^{(k)}$,
        $k=1,\ldots,K$.
    \ELSE
        \STATE \textbf{(Normal)}
        $\displaystyle
        \beta_{t+1}
        =
        \Pi_{[0,1]}
        \bigl(z_{t+1}+\gamma_t e_t\bigr)$.
        \STATE Update the expert weights:
        $
            \omega_{t+1}^{(k)}
            =
            \frac{
                \exp\{\xi S_t^{(k)}\}
            }{
                \sum_{j=1}^{K}\exp\{\xi S_t^{(j)}\}
            },
            \qquad k=1,\ldots,K.
        $
    \ENDIF
    \STATE Update the probe thresholds:
    $
        \beta_{t+1}^{(k)}
        =
        \Pi_{[0,1]}
        \left(
            z_{t+1}^{(k)}
            +\gamma^{(k)}
            \bigl(\alpha-\FDP_w^{(k)}(t)\bigr)
        \right), k=1,\ldots,K.
    $
\ENDFOR
\STATE \textbf{Output:}
$\mathcal R=\{t:\delta_t=1\}$.
\end{algorithmic}
\end{algorithm}

\section{Asymptotic Pointwise Moving-Window FDR Control}
\label{sec:aomt-up-stationary}

The pathwise guarantees in Theorems~\ref{thm:upper-trunc}
and~\ref{thm:sa-longrun} establish long-run
time-averaged moving-window FDP control under
arbitrary data streams.
A complementary question is whether the expected
FDP in an individual moving window also stabilizes
at a controlled level as testing proceeds.
Under additional stochastic and stability conditions,
we establish that $\mathbb E[\FDP_w(t)]$ converges
to a limit no greater than $\alpha$ by analyzing
the stability of the testing process.
This provides a time-specific characterization of
recent discovery quality, complementing the
long-run average guarantees.

We consider i.i.d.\ observations and a stable AR(1)
environment. For MART, the finite-memory structure
and upper truncation enable a regenerative argument.
For SMART, the untruncated latent state requires
a Foster--Lyapunov analysis together with accessibility
and aperiodicity conditions. The resulting guarantees
establish asymptotic pointwise FDR control for MART
and exact asymptotic control for SMART under
their respective assumptions.

Throughout this section, all algorithmic parameters
are fixed. MART uses $\gamma>0$, while SMART
uses $\eta>0$, $\gamma\ge0$, $M>0$, and
$h_t\equiv h\in(0,1]$.

\paragraph{Data models.}
We consider either i.i.d.\ pairs $(s_t,\theta_t)$ under
\eqref{eq:two-group-p}, or observations driven by the exogenous
Gaussian AR(1) environment
\begin{equation}
 Z_{t+1}=\rho Z_t+\varepsilon_{t+1},\qquad
 |\rho|<1,\qquad
 \varepsilon_t\overset{\mathrm{i.i.d.}}{\sim}N(0,\sigma^2),
 \quad \sigma^2>0.
 \label{eq:sa-ar-environment}
\end{equation}
In the latter case, conditional on the environmental path, the
observations are independent with
\begin{equation}
 (s_t,\theta_t)\mid (Z_s)_{s\ge1}\sim K(Z_t,\cdot),
 \qquad
 q(y):=K(y,[0,1]\times\{1\}).
 \label{eq:sa-ar-emission}
\end{equation}
Here $K$ is a time-homogeneous emission kernel on
$[0,1]\times\{0,1\}$. This state-space formulation accommodates temporal dependence
while allowing the testing dynamics to be represented as
a Markov process by incorporating the environmental state
and relevant testing history.

\subsection{MART: Regeneration and Pointwise Control}
\label{sec:aomt-up-ar}

For the upper-truncated MART procedure, a sufficiently long sequence of non-null hypotheses clears past false discoveries from the moving window, after which the testing threshold increases until reaching its upper bound of one. This yields a common reset state, independent of the preceding testing history. The resulting regenerative structure facilitates the analysis of pointwise moving-window FDR under both i.i.d. observations and AR dependence.

\begin{theorem}[Pointwise moving-window FDR control for MART]
\label{thm:aomt-up-stationary}
\label{thm:aomt-up-ar}
Suppose either the i.i.d.\ model holds with $\pi<1$,
or the AR model holds with continuous $q(y)\in(0,1)$.
Then the MART process admits a unique invariant
probability distribution and converges to it in
total variation. Moreover,
\[
    \lim_{t\to\infty}
    \mathbb E[\FDP_w(t)]
    \le\alpha.
\]
These conclusions hold for every initial distribution
on the admissible state space defined in
Appendix~\ref{app:stationarity-proofs}.
\end{theorem}

\paragraph{Proof sketch.}
Under i.i.d.\ observations, the common reset yields
a regenerative structure and ensures ergodicity.
Under AR dependence, environmental stability and
compact-set minorization establish the corresponding
result for the augmented Markov process.
The upper-truncated update satisfies
\[
    \beta_{t+1}
    \le
    \beta_t+\gamma\{\alpha-\FDP_w(t)\}.
\]
Taking expectations under the invariant distribution
gives the stationary moving-window FDR bound.
Total-variation convergence then yields the
asymptotic pointwise result.
The complete proof is provided in
Appendix~\ref{app:up-pointwise}.

\subsection{SMART: Stability and Exact Control}
\label{sec:aomt-sa-ar}

For SMART, the untruncated latent state requires
a different stability argument. In particular,
the overlapping-window feedback makes its one-step
drift depend on past rejections. To isolate the
contribution of the current observation, define
\begin{equation}
    F_t:=\delta_t(1-\theta_t),
    \qquad
    \widetilde z_t
    :=
    z_t-\frac{\eta}{w}
    \sum_{j=1}^{w-1}(w-j)F_{t-j},
    \label{eq:sa-compensated-state}
\end{equation}
where $F_t=0$ for $t\le0$, and the sum is
understood to be zero when $w=1$.
Since
\[
    \FDP_w(t)
    \ge
    \frac1w\sum_{j=0}^{w-1}F_{t-j},
\]
the compensated state satisfies
\[
    \widetilde z_{t+1}-\widetilde z_t
    \le
    \eta(\alpha-F_t).
\]
This inequality provides a tractable drift bound
in terms of the current false-rejection indicator,
despite the dependence induced by overlapping windows.

\begin{assumption}[Restoring feedback]
\label{assump:sa-feedback-dominance}
There exist $b_\star\in(0,1)$ and $\epsilon>0$
such that
\begin{equation}
    \begin{cases}
    \pi G^{(0)}(b_\star)
    \ge\alpha+\epsilon,
    &\text{under i.i.d.\ data},\\[4pt]
    \displaystyle
    \inf_{y\in\mathbb R}
    K(y,[0,b_\star]\times\{0\})
    \ge\alpha+\epsilon,
    &\text{under AR dependence}.
    \end{cases}
    \label{eq:sa-feedback-dominance}
\end{equation}
\end{assumption}

Assumption~\ref{assump:sa-feedback-dominance}
ensures negative drift of the compensated state
when the testing threshold is sufficiently large.
Under i.i.d.\ data, it holds whenever
$\pi>\alpha$ and $G^{(0)}(1-)=1$.
The AR condition is stronger, requiring
uniform restoring feedback across environmental
states.

We additionally impose emission-support and
finite-communication conditions, stated in
Appendix~\ref{app:stationarity-assumptions}.
The former ensures that admissible transitions
have positive probability, uniformly over
compact environmental sets. The latter provides
access to a common state from a finite core,
together with two coprime return lengths,
ensuring accessibility and aperiodicity
\citep{meyn2009markov,hairer2011harris}.
The communication condition imposes arithmetic
restrictions on the tuning parameters. For a given parameter configuration, it can be verified by constructing a finite collection of admissible paths; its scope and a
constructive example are given in Appendix~\ref{app:stationarity-proofs}.

\begin{theorem}[Pointwise moving-window FDR control for SMART]
\label{thm:aomt-sa-stationary-fixed}
\label{thm:aomt-sa-ar}
Under either data model, suppose
Assumptions~\ref{assump:sa-feedback-dominance},
\ref{assump:sa-support}, and
\ref{assump:sa-communication} hold.
Then the SMART process admits a unique
invariant probability distribution with
a finite first moment of the latent state
and converges to it in total variation.
Moreover,
\[
    \lim_{t\to\infty}
    \mathbb E[\FDP_w(t)]
    =\alpha.
\]
These conclusions hold for every initial
distribution on the admissible state space,
without an initial moment condition.
\end{theorem}

\paragraph{Proof sketch.}
The compensated-state inequality, together with
Assumption~\ref{assump:sa-feedback-dominance},
provides negative drift outside a finite
algorithmic core. Under i.i.d.\ data, the
emission-support and communication conditions
then establish recurrence and aperiodicity.
Under AR dependence, a joint Lyapunov function
and compact-set minorization yield the
corresponding ergodicity result.
A quadratic drift argument further establishes
integrability of the latent state under the
invariant distribution $\varpi$.

Since the latent-state update is untruncated,
stationary balance gives
\[
    0
    =
    \mathbb E_\varpi[z_{t+1}-z_t]
    =
    \eta\bigl(
        \alpha-\mathbb E_\varpi[\FDP_w]
    \bigr).
\]
Hence $\mathbb E_\varpi[\FDP_w]=\alpha$,
and total-variation convergence yields
asymptotic pointwise exact control.
The complete proof is given in
Appendix~\ref{app:sa-pointwise}.

The two procedures thus have different
stationary calibration properties:
upper truncation yields an asymptotic moving-window 
FDR upper bound for MART, whereas
the untruncated latent-state update
yields exact calibration for SMART
under the stated stability conditions.
These results complement the
distribution-free time-averaged guarantees
established earlier.

\section{Numerical Experiments}
\label{sec:simu-experiments}

We first conduct illustrative experiments in
Section~\ref{sec:design-validation} to validate the key
design principles of MART and SMART.
We then systematically evaluate their robustness to
distribution shifts and temporal dependence in
Section~\ref{sec:sim_nonconformal}. We assess local error control and detection power using
$\FDP_w(t)$ in \eqref{eq:mw_fdp} and  
\begin{equation}
\mathrm{Power}_w(t)
    =
    \frac{
        \sum_{j=\max(1,t-w+1)}^{t}\delta_j\theta_j
    }{
        1\vee\sum_{j=\max(1,t-w+1)}^{t}\theta_j
    }.
    \label{eq:local-metrics}
\end{equation}
We also report the time-averaged moving-window FDP
\begin{equation}
    \mathrm{AveFDP}_w(t)
    :=
    \frac{1}{t}\sum_{j=1}^{t}\FDP_w(j),
    \label{eq:aveFDP_w}
\end{equation}
and the threshold trajectories $\{\beta_t\}$.
Unless otherwise specified, we set $\alpha=0.1$
and $w=20$. Results are averaged over
$500$ independent Monte Carlo replications, with shaded
bands indicating $\pm 1$ Monte Carlo standard error.

We compare the proposed \textsf{MART} and \textsf{SMART}
with three representative baselines:
a classical online FDR procedure \textsf{SAFFRON} \citep{ramdas2018saffron},
its feedback-based variant \textsf{SF} \citep{lu2026feedback}, 
and the online testing procedure \textsf{OnlineSCI} proposed within
their online selective conformal inference framework
\citep{humbert2025onlineselectiveconformalinference}. 
For MART, we use a fixed step size $\gamma=0.01$.
For SMART, we set $\eta=0.05$ and $M=1$,
adapt $\gamma_t$ through expert aggregation over
$\Gamma=\{0.01,0.05,0.10\}$ with $\xi=0.1$, and estimate the restart
cap $h_t$ using up to the most recent $L=500$
observations.
For SF, the initial wealth is set to $\alpha/2$. For OnlineSCI, we use $\gamma=0.05$ and retain its
original threshold-update recursion without introducing
an additional restart mechanism. Additional comparisons with other baselines and
sensitivity analyses are provided in
Appendix~\ref{app:additional-results}.

\subsection{Illustrative Experiments}
\label{sec:design-validation}

 The $\alpha$-death phenomenon is particularly likely to occur
in sparse-signal environments, where prolonged runs of null
hypotheses may deplete the testing wealth of generalized
alpha-investing procedures.
To illustrate this phenomenon and the recovery mechanism
of MART and SMART, we follow \citet{ramdas2017online}
and consider a stationary \textsf{sparse-signal} setting
with $T=3{,}000$ independent observations: $\theta_t\sim\mathrm{Bernoulli}(0.01), 
    Z_t\mid\theta_t\sim\mathcal N(2.5\theta_t,1), 
    p_t=\Phi(-Z_t).$ For visualization, we report centered $200$-point moving averages:
\begin{equation}
    \overline{\mathrm{FDP}}_w(t)=\frac{1}{|\mathcal B_t|}\sum_{r\in\mathcal B_t}\FDP_w(r),
    \quad
    \overline{\mathrm{Power}}_w(t)=\frac{1}{|\mathcal B_t|}\sum_{r\in\mathcal B_t}\mathrm{Power}_w(r),
\end{equation}
where $\mathcal B_t=\{\max(1,t-99),\ldots,\min(T,t+100)\}$.

\begin{figure}[ht]
    \centering
    \includegraphics[width=\textwidth]
        {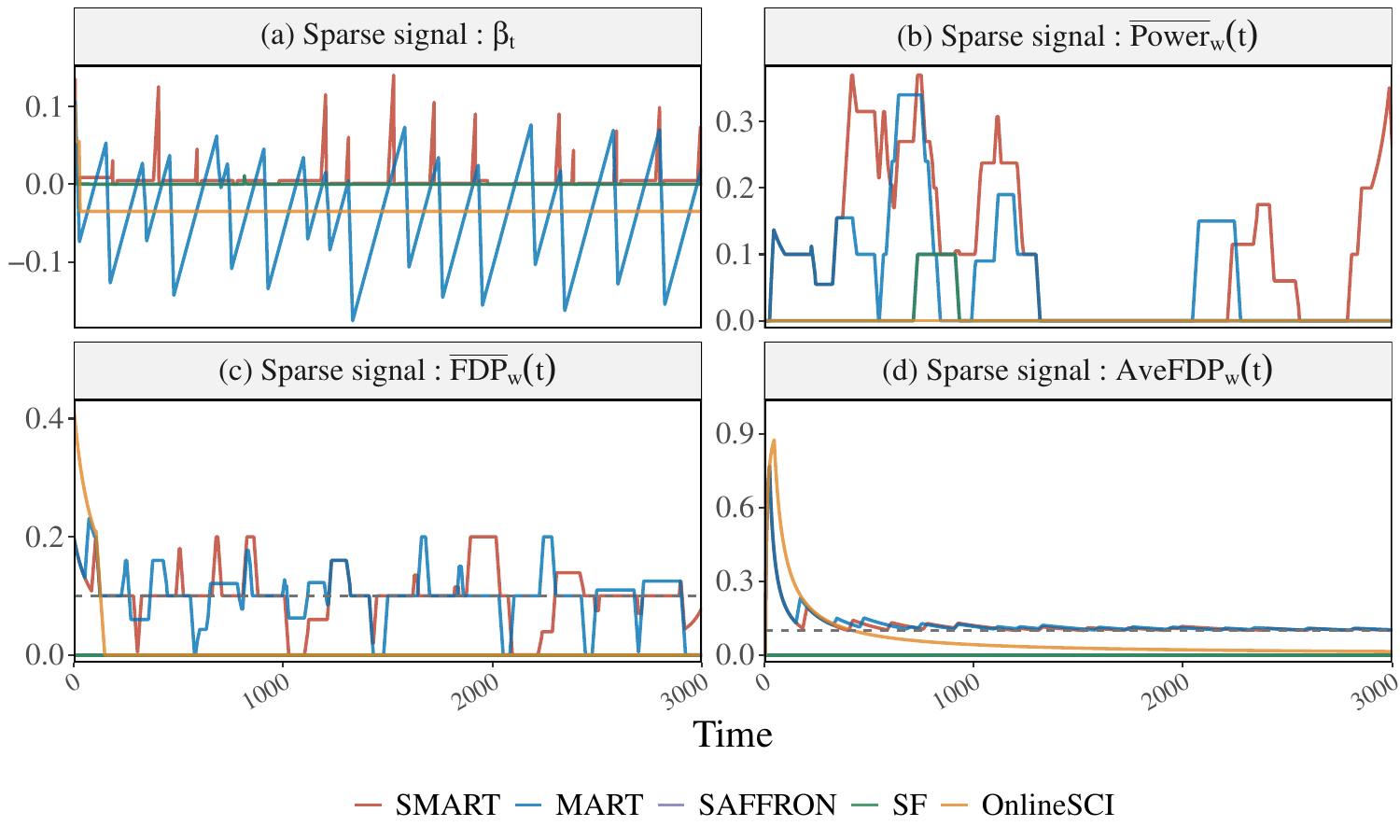}
    \caption{
    A single realization under the sparse-signal setting
    ($w=20$ and $\alpha=0.1$).
    Panels show (a)  $\beta_t$,
    (b) $\overline{\mathrm{Power}}_w(t)$,
    (c)  $\overline{\mathrm{FDP}}_w(t)$,
    and (d) $\mathrm{AveFDP}_w(t)$.
    Smoothing is performed using a centered $200$-point moving average.
    Dashed horizontal lines indicate the target level $\alpha$.
}
    \label{fig:single_realization}
\end{figure}

As shown in Figure~\ref{fig:single_realization}(a), the competing methods exhibit pronounced $\alpha$-death
behavior. The testing threshold of OnlineSCI becomes frozen at a
negative value, whereas those of SAFFRON and SF decay toward zero. All three methods eventually stop making
discoveries, and their $\overline{\mathrm{Power}}_w(t)$
remains at zero for the rest of the experiment. Both MART and SMART recover from low-threshold
episodes as past errors gradually leave the moving window,
allowing $\overline{\mathrm{Power}}_w(t)$ to return to
positive levels, as shown in
Figure~\ref{fig:single_realization}(b).
During recovery, MART may admit negative thresholds,
whereas SMART maintains non-negative thresholds.
Through its state-augmented update and adaptive restart
mechanism, SMART exhibits less conservative threshold
dynamics and generally achieves higher
$\overline{\mathrm{Power}}_w(t)$ than MART.
Moreover, Figure~\ref{fig:single_realization}(c)--(d) shows that,
although $\overline{\mathrm{FDP}}_w(t)$ fluctuates around
$\alpha$ in this single realization, both MART and SMART
maintain $\mathrm{AveFDP}_w(t)$ close to the target level
after an initial transient period.
This empirical behavior is consistent with their
pathwise guarantees on time-averaged moving-window
FDP control. Additional quantitative results on threshold dynamics,
including the last rejection times and recovery times
of MART and SMART, are provided in
Appendix~\ref{app:sparse-signal-results}.



We next assess the oracle restart-efficiency approximation in Theorem~\ref{thm:oracle-restart}. 
Observations are generated independently from a two-group
Gaussian mixture with null proportion $\pi_0=0.30$
and signal strength $\mu_1=2$.
Null $p$-values follow $\mathrm{Unif}(0,1)$, while non-null distribution function is $G^{(1)}(h)
    = \Phi\!\left(\Phi^{-1}(h)+\mu_1\right).$ We set $w=10$, $\alpha=0.30$, and $\eta=0.10$, and consider four initial scaled debt levels
$x\in\{0.1,1,3,5\}$. The common restart cap grid is $\mathcal H_{\mathrm{grid}}
    = \{0.001,0.01,0.02,\ldots,1\}
      \cap\{h:\Delta(h)>0\},$
where $\Delta(h)>0$ ensures positive expected latent-state
drift under the oracle cycle model.
Under these settings, the retained grid is
$\{0.001,0.01,\ldots,0.44\}$.

Each recovery episode starts with an empty feedback window
and latent state $z_0=-\eta x$, with $z_j$ denoting the latent
state after the $j$th feedback update.
For each configuration $(x,h)$ and each procedure,
we simulate $R=1{,}000$ independent recovery episodes
and estimate the restart efficiency as
\[
    \widehat{\mathrm{Eff}}(x,h)
    =
    \frac{\sum_{r=1}^{R}N_x^{+,(r)}(h)}
         {\sum_{r=1}^{R}\tau_x^{(r)}(h)},
\]
where $\tau_x(h)$ and $N_x^+(h)$ are defined
in~\eqref{eq:true_discover}. The oracle follows the policy described in
Section~\ref{sec:restart-threshold}. 
For SMART, we follow Algorithm~\ref{alg:aomt-sa-adapt}
with the default parameter settings specified above,
except that the latent state is initialized at $z_0=-\eta x$
and the restart cap $h$ is held fixed throughout each episode.
For all considered configurations, the SMART restart
update yields $\beta_1=h$.
For both procedures, each episode ends as soon as
the latent state becomes nonnegative.

\begin{figure}[!htbp]
    \centering
    \includegraphics[width=\linewidth]
        {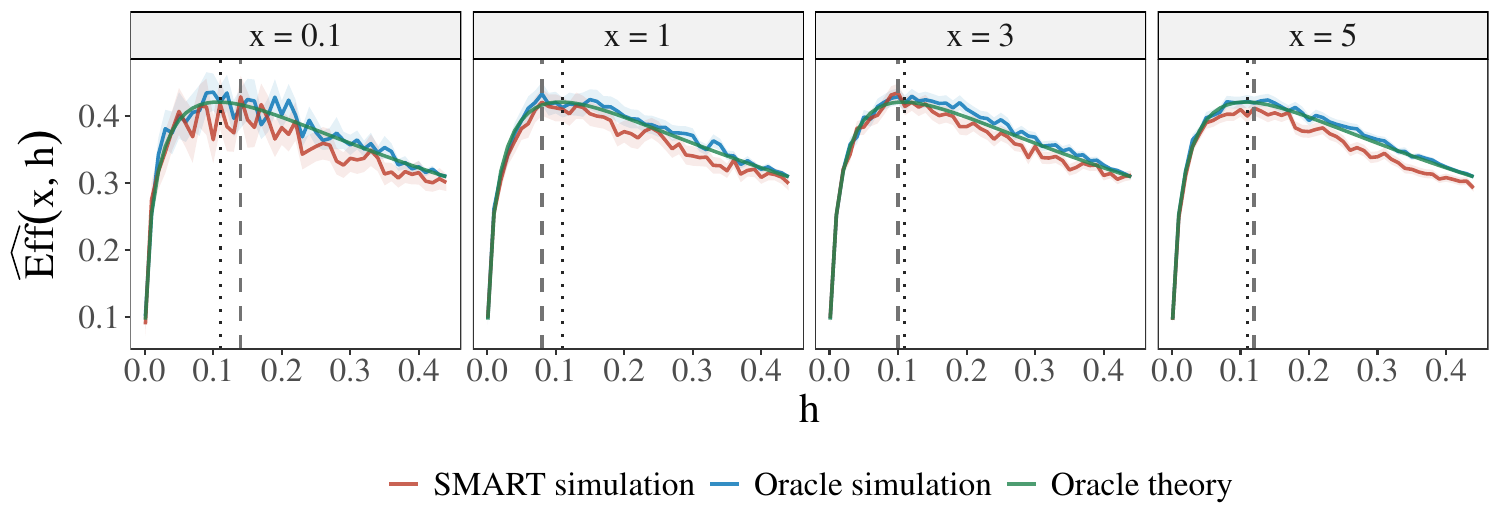}
    \caption{
        Restart efficiency under the Gaussian mixture model.
        Blue and red curves show $\widehat{\mathrm{Eff}}(x,h)$
        for the oracle policy and SMART, respectively, with
        $x\in\{0.1,1,3,5\}$. The green curve represents the
        theoretical oracle limit in \eqref{eq:eff-limit-full}.
        Shaded bands indicate approximate pointwise 95\%
        Monte Carlo confidence intervals. The black dotted line
        marks the theoretical choice $h^\star=0.11$, and the
        gray dashed line marks the cap selected by maximizing
        the simulated SMART efficiency over the grid.
    }
    \label{fig:restart_efficiency}
\end{figure}

Figure~\ref{fig:restart_efficiency} displays close agreement between the oracle simulations and
the limit in \eqref{eq:eff-limit-full}.
The empirical efficiency curves under SMART exhibit
similar shapes to the theoretical oracle curve.
In particular, the theoretical choice $h^\star=0.11$
is close to the empirical maximizer of SMART across all
considered debt levels and achieves near-optimal empirical
restart efficiency.
These results support the use of the oracle limit as a
practical approximation to restart efficiency and provide
empirical justification for the proposed restart cap
selection criterion in SMART.

\subsection{Robustness to Distribution Shifts and Temporal Dependence}
\label{sec:sim_nonconformal}

To evaluate the robustness of the proposed methods, we
consider four environments under a two-group Gaussian model
\[
    \theta_t\sim\mathrm{Bernoulli}(\pi_{1,t}),
    \qquad
    Z_t=(1-\theta_t)\mu_{0,t}
        +\theta_t\mu_{1,t}+\varepsilon_t,
    \qquad
    p_t=\Phi(-Z_t),
\]
where $\{\theta_t\}$ are independently generated conditional
on the parameter trajectories and are independent of the
noise process $\{\varepsilon_t\}$.
Unless otherwise specified,
$\varepsilon_t\overset{\mathrm{i.i.d.}}{\sim}\mathcal N(0,1)$.
The four settings are specified as follows.

\begin{itemize}
    \item \textsf{Setting 1: Stationary.}
    All parameters remain constant:
    \[
        \pi_{1,t}\equiv0.10,
        \qquad
        \mu_{1,t}\equiv3.0,
        \qquad
        \mu_{0,t}\equiv0.
    \]

\item \textsf{Setting 2: Smooth Shift.}
The signal proportion and null mean vary periodically:
\[
    \pi_{1,t}=0.10+0.08\sin\left(\frac{2\pi t}{2000}\right),
    \qquad
    \mu_{0,t}=0.25+0.45\cos\left(\frac{2\pi t}{800}\right).
\]
The alternative mean follows a stochastic trajectory:
\[
    \mu_{1,t+1}
    =\mu_{1,t}+\frac12(\mu_{1,t}-\mu_{1,t-1})
    +\zeta_t,
    \qquad t\ge2,
\]
where
$\zeta_t\overset{\mathrm{i.i.d.}}{\sim}\mathcal N(0,0.006)$,
independently of the hypothesis-generation and observation
noise processes, and $\mu_{1,1}=\mu_{1,2}=3.0$.
The small innovation variance ensures relatively smooth
local variations, while the accumulation of temporally
correlated increments allows for substantial long-term
distribution shifts.

    \item \textsf{Setting 3: Jump Shift.}
    The parameters switch between three phases:
    \[
        (\pi_{1,t},\mu_{1,t},\mu_{0,t})
        =
        \begin{cases}
        (0.05,\;3.5,\;-0.2), &1\le t\le2000,\\
        (0.30,\;1.5,\;0.4),  &2001\le t\le4000,\\
        (0.05,\;3.5,\;-0.2), &4001\le t\le6000.
        \end{cases}
    \]
    The middle phase combines more frequent but weaker
    signals with a positive null shift, increasing
    detection difficulty and false-discovery pressure.

    \item \textsf{Setting 4: AR(1) Dependence.}
    We retain the parameters of Setting 1 but generate
    the noise from a stationary Gaussian AR(1) process:
    \[
        \varepsilon_1\sim\mathcal N(0,1),
        \qquad
        \varepsilon_t=\rho\varepsilon_{t-1}
        +\sqrt{1-\rho^2}\,u_t,
        \qquad t\ge2,
    \]
    where $\rho=0.90$,
    $u_t\overset{\mathrm{i.i.d.}}{\sim}\mathcal N(0,1)$,
    and $\varepsilon_1$ is independent of $\{u_t\}_{t\ge2}$.
    The resulting noise process satisfies
    $\operatorname{Corr}(\varepsilon_t,\varepsilon_{t+k})=\rho^k$.
\end{itemize}

Setting 1 provides a benchmark under standard assumptions
of independence and valid null $p$-values.
Settings 2 and 3 assess robustness to gradual and abrupt
distribution shifts in signal prevalence, alternative
strength, and null calibration, whereas Setting 4 isolates
the effect of temporal dependence while preserving the
marginal distributions of Setting 1. For all settings, we use $T=6{,}000$, $\alpha=0.1$,
and $w=20$.
We retain the default parameter settings described above,
except that we set $\gamma=0.02$ for MART and
$\eta=0.01$ for SMART, with the proportional gain
$\gamma_t$ adapted through expert aggregation over
$\Gamma=\{0.005,0.01,0.05,0.10\}$. Additional sensitivity analyses in Appendix~\ref{app:window-sensitivity}
confirm effective error control across a range of
parameter configurations.

\begin{figure}[!htbp]
    \centering
    \includegraphics[width=\textwidth]
        {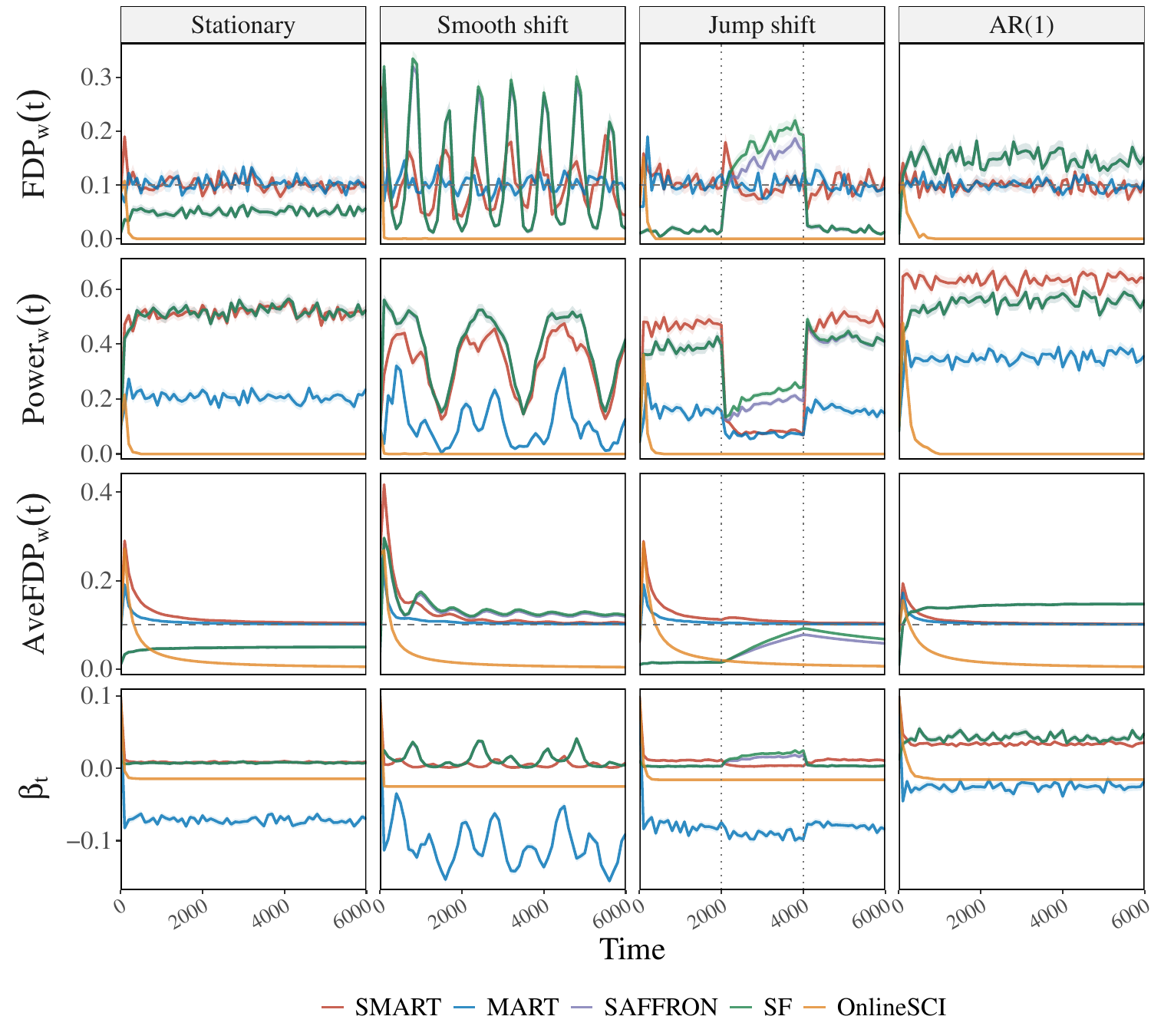}
    \caption{
        Local performance under four environments:
        Stationary, Smooth Shift, Jump Shift, and AR(1)
        Dependence (columns).
        Rows show empirical $\FDP_w(t)$, $\text{Power}_w(t)$,
        $\text{AveFDP}_w(t)$, and  $\beta_t$ respectively.
        Curves represent means over $500$ independent
        replications, with shaded bands indicating
        $\pm 1$ Monte Carlo standard error.
        Horizontal dashed lines indicate the target level
        $\alpha=0.1$, and vertical dotted lines mark the
        transitions in the Jump Shift setting.
    }
    \label{fig:aomt_setting1-4}
\end{figure}

Figure~\ref{fig:aomt_setting1-4} compares the local error
control and detection power of the competing methods across
the four settings.
Under stationarity, all methods maintain empirical $\FDP_w(t)$ and $\text{AveFDP}_w(t)$ below or close to the target level. 
Under distribution shifts and temporal dependence, however,
both SF and SAFFRON exhibit substantial inflation in
$\FDP_w(t)$, with persistent inflation in
$\mathrm{AveFDP}_w(t)$ under AR(1) dependence.
In contrast, MART and SMART maintain empirical $\FDP_w(t)$ and 
$\mathrm{AveFDP}_w(t)$ close to the target level $\alpha$
across all four settings.

SMART consistently achieves higher empirical $\mathrm{Power}_w(t)$
than MART. Its power is comparable to that of SF under stationarity and outperforms that of both SF and SAFFRON under the Jump Shift and AR(1) settings.
In contrast, OnlineSCI suffers from the $\alpha$-death
phenomenon in all four settings, eventually losing its
detection power.
The threshold trajectories in the last row of Figure~\ref{fig:aomt_setting1-4}
further illustrate the effectiveness of SMART in reducing
periods of testing inactivity, as well as the threshold
freezing phenomenon in OnlineSCI. Additional comparisons with LORD++, LF, and mem-LORD++
are presented in Appendix~\ref{app:distribution-shift-results},
where similar conclusions regarding the robustness and
detection power of the proposed methods are observed.

\section{Real-Data Applications}
\label{sec:real-app}

We evaluate the proposed methods on daily stock-price
series for Tesla, NVIDIA, and Google.
Anticipating high-volatility events is important for
financial risk management and portfolio allocation
\citep{poon2003forecasting,andersen2003modeling}.
However, volatility point forecasts alone do not quantify
predictive uncertainty, leaving the reliability of the
resulting alerts without statistical guarantees,
particularly under changing market conditions.
This motivates an online multiple testing framework
for identifying high-volatility events while targeting
localized error control in evolving financial markets.

For each stock, we compute daily simple returns
$R_t=(P_t-P_{t-1})/P_{t-1}$ on its original trading calendar
and align the three series by their common trading dates,
yielding $2{,}774$ observations from January 3, 2013,
to January 10, 2024.
The first $n_0=1{,}000$ observations are used as historical
data, with 500 used for initial model training and 500 for out-of-sample
calibration.
The remaining $T=1{,}774$ observations are used for online testing.
Using $\widetilde V_t=R_t^2$ as a proxy for realized daily
volatility, we define high-volatility events by
$\theta_t=\mathbf 1\{\widetilde V_t\ge c\}$,
where $c$ is the stock-specific empirical $0.8$ quantile
of historical squared returns.
At each time $t$, we test
$\mathbb H_{0t}:\theta_t=0$ against
$\mathbb H_{1t}:\theta_t=1$ before observing $R_t$,
after which $\theta_t$ is revealed for subsequent
threshold updates. By construction, approximately $20\%$ of the
historical observations are high-volatility events.
The corresponding online proportions are $28.6\%$,
$45.4\%$, and $30.2\%$ for Tesla, NVIDIA, and Google,
respectively.

We construct predictive scores using a zero-mean Gaussian
GARCH$(1,1)$ working model, $R_t=\sigma_t\varepsilon_t$,
where $\varepsilon_t\overset{\mathrm{i.i.d.}}{\sim}\mathcal N(0,1)$
and $\sigma_t^2=\omega+aR_{t-1}^2+b\sigma_{t-1}^2$,
with $\omega>0$, $a,b\ge0$, and $a+b<1$.
The model is refitted at each time using up to the $1{,}000$
most recent returns. Given the one-step-ahead variance
forecast $\widehat\sigma_t^2$, we define the predictive
score as the estimated probability of a high-volatility
event under the working model,
$A_t=2[1-\Phi(\sqrt c/\widehat\sigma_t)]$. Let $\mathcal C_{t-1}$ contain all indices with
$\theta_j=0$ from the historical calibration period
and the previously observed online data.
The conformal $p$-value is constructed as
\begin{equation}
    p_t=\frac{1+\sum_{j\in\mathcal C_{t-1}}
        \mathbf 1\{A_j\ge A_t\}}{1+|\mathcal C_{t-1}|}.
        \nonumber 
    \label{eq:real-conformal-pvalue}
\end{equation}
Under temporal dependence and distribution shifts, these
conformal $p$-values need not be super-uniform.
The deterministic guarantees of MART and SMART remain
valid without this requirement.

We set $\alpha=0.3$ and $w=30$, so that the moving window
covers the most recent $30$ trading days. We use the same baselines as in Section~\ref{sec:simu-experiments} and retain 
all other
default parameter settings except using $\gamma=0.02$ for MART. 
Each series is processed once in
chronological order, without subsampling or
Monte Carlo replication. All reported results
therefore describe realized trajectories. Additional implementation details and results are provided
in Appendix~\ref{app:real-data-implementation}.

\begin{figure}[!htbp]
    \centering
    \includegraphics[width=\textwidth]
        {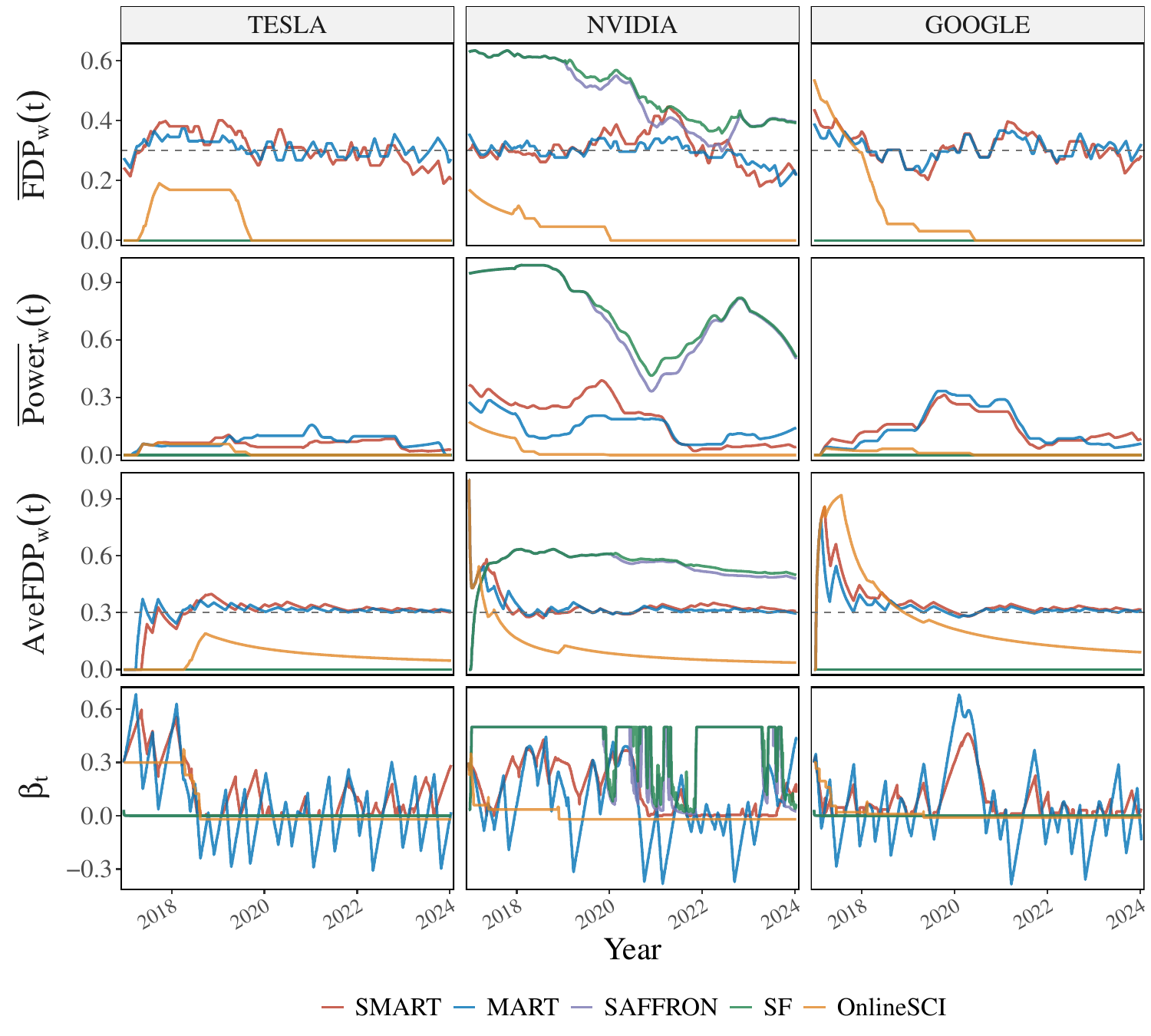}
    \caption{
        Local performance in the stock market volatility
        screening task for Tesla, NVIDIA, and Google.
        Rows show $\overline{\mathrm{FDP}}_{w}(t)$,
        $\overline{\mathrm{Power}}_{w}(t)$, 
        $\mathrm{AveFDP}_w(t)$ and $\beta_t$ respectively. Overbars denote centered 500-point moving averages. Horizontal dashed lines indicate the target level
        $\alpha=0.3$.
    }
    \label{fig:realdata_result2}
\end{figure}

Figure~\ref{fig:realdata_result2} reports
moving-window performance.
For visualization, moving-window FDP and power
are smoothed using centered $500$-point averages,
with all available observations used near the
boundaries. Across all three stocks, MART and SMART maintain more
persistent testing activity than the baselines while
keeping empirical $\overline{\FDP}_w(t)$ and $\mathrm{AveFDP}_w(t)$ close to the target level
$\alpha$.
For Tesla and Google, SAFFRON, SF and OnlineSCI eventually
exhibit $\alpha$-death or near-$\alpha$-death, with
diminishing thresholds and few subsequent discoveries.
In contrast, MART and SMART recover from low-threshold
episodes and maintain higher $\overline{\mathrm{Power}}_w(t)$.
For NVIDIA, 
OnlineSCI again exhibits $\alpha$-death, while SF
and SAFFRON show substantial inflation in empirical 
$\overline{\mathrm{FDP}}_w(t)$ and $\mathrm{AveFDP}_w(t)$.
Overall, MART and SMART achieve a more favorable empirical
balance between $\mathrm{AveFDP}_w(t)$ and
$\overline{\mathrm{Power}}_w(t)$ across the three stock series.

\section{Conclusions}
\label{sec:conclu}

This work demonstrates the potential of moving-window FDP
feedback for adaptive online multiple testing under
arbitrary data streams. The proposed MART and SMART procedures
combine finite-memory error accounting with recoverable
threshold dynamics, enabling continued threshold adaptation
while maintaining deterministic long-run average error control.
Under additional stochastic conditions, these guarantees
extend to asymptotic pointwise moving-window FDR control.
Together, these results highlight the benefits of temporally
localized error control for adaptive online multiple testing
in evolving environments.

Several directions remain open. First, developing principled strategies for adaptive
selection of the step size $\gamma$ in MART and the step size $\eta$ in SMART, while preserving
deterministic error control and finite-time recovery guarantees,
is an important direction for improving the balance between
error correction and detection power. Second, adaptive construction
and optimization of testing scores using historical feedback
may further enhance detection power. Finally, extending pointwise moving-window FDR guarantees
to more general dependence structures, including stationary
and mixing processes, remains an important theoretical
challenge.
We leave these directions for future work.

\bibliography{main}

\newpage

\appendix
\newpage
\begin{center}
    \Large{\bf Supplementary Material for ``Moving-Window FDP-Guided Adaptive Online Multiple Testing''}
\end{center}

This supplementary material includes:
\begin{itemize}
    \item Detailed Comparison of MART with Existing Work (Appendix \ref{sec:aomt-onlinesci})
    \item Proofs for Sections~\ref{sec:aomt}-\ref{sec:state-augmented} (Appendix \ref{app:proof})
    \item Assumptions and Proofs for Section~\ref{sec:aomt-up-stationary} (Appendix \ref{app:stationarity-proofs})
      \item Additional Experimental Results (Appendix \ref{app:additional-results})
\end{itemize}

\section{Detailed Comparison of MART with Existing Work}
\label{sec:aomt-onlinesci}

\paragraph{Comparison with OnlineSCI \citep{humbert2025onlineselectiveconformalinference}.} MART is closely related to OnlineSCI
\citep{humbert2025onlineselectiveconformalinference}. Both operate in a
post-decision feedback setting: a testing decision is made first, after
which the true hypothesis state is revealed and used to update future
thresholds. The main difference lies in how this feedback is
incorporated. OnlineSCI calibrates over the selected subsequence,
whereas MART uses the moving-window FDP as a calendar-time feedback
signal.

This distinction is important for recovery from alpha-death. In
OnlineSCI, the threshold is updated only upon rejection. If the
threshold becomes inactive and rejections cease, the recursion freezes
and cannot recover through its own dynamics; recovery therefore
requires an external restart mechanism. In contrast, MART updates at
every time point because the hypothesis state is observed regardless of
the testing decision. Once no new rejections enter the window, previous
discoveries are flushed out after at most $w$ steps, producing a
favorable error signal that drives the threshold upward. This yields an
endogenous finite-time recovery mechanism.

The two methods also provide different forms of theoretical validity.
OnlineSCI establishes a pathwise bound on the cumulative FDP under
arbitrary data streams, with a finite-sample remainder that decreases
with the cumulative number of rejections. Under alpha-death, however,
the rejection count stagnates, so this remainder need not vanish and
persistent FDP inflation is not excluded. Its stronger guarantees,
including history-conditional instantaneous error control and
convergence toward an oracle testing rule, require additional
stochastic and regularity conditions and do not imply finite-time
recovery under arbitrary streams.

MART instead targets temporally localized error control and establishes
the deterministic guarantee
\[
    \limsup_{T\to\infty}
    \frac{1}{T}\sum_{t=1}^{T}\FDP_w(t)
    \leq \alpha
\]
for arbitrary data streams, together with an explicit finite-time
recovery guarantee from alpha-death. Because the feedback is indexed by
calendar time and has finite memory, stale errors disappear completely
after leaving the window. Under an i.i.d.\ stationary model, this
time-averaged guarantee can further be strengthened to pointwise convergence
of the expected moving-window FDP. Thus, the central distinction lies in temporal organization: OnlineSCI uses cumulative
selection-time calibration, whereas MART uses finite-memory
calendar-time error accounting to obtain localized control and
endogenous recovery.

\paragraph{Comparison with SAST \citep{gang2023structure}.}
SAST (Structure-Adaptive Sequential Testing) addresses alpha-death
through a self-financing mechanism based on local false discovery rates
(lfdr). Specifically, its alpha-investing rule assigns each rejection
a gain or loss of $\alpha-\mathrm{lfdr}_t$, with the decision rule
\[
\delta_t
=
\mathbb{I}\left\{
\widehat{\mathrm{lfdr}}_t < \widehat{\gamma}_t,\quad
\widehat{\mathrm{lfdr}}_t
\leq
\alpha
-
\sum_{j=1}^{t-1}
\delta_j(\widehat{\mathrm{lfdr}}_j-\alpha)
\right\},
\]
where $\widehat{\gamma}_t$ is an additional rejection barrier.
Consequently, hypotheses with sufficiently small lfdr can generate
positive testing wealth even when the existing wealth is exhausted.
This self-financing property is designed to prevent alpha-death by
preserving opportunities for future discoveries. However, its
effectiveness depends on accurate lfdr estimation and the occurrence
of sufficiently low-lfdr hypotheses.


In contrast, MART explicitly allows temporary threshold inactivity
but guarantees finite-time recovery through realized feedback and
finite-memory error accounting. When rejections cease, past false
discoveries eventually leave the moving window, enabling the testing
threshold to recover within an explicit time bound. Unlike SAST's
preventive mechanism, which relies on estimated structural information,
MART's recovery guarantee holds pathwise under arbitrary data streams,
without distributional assumptions or lfdr estimation. The two
approaches also target different error criteria: SAST controls
conventional cumulative FDR under suitable model assumptions,
whereas MART guarantees time-averaged moving-window FDP control
using post-decision feedback.

\section{Proofs for Sections~\ref{sec:aomt}-\ref{sec:state-augmented}} \label{app:proof}

\subsection{Proof of Theorem~\ref{thm:upper-trunc}}

\begin{proof}
Write $e_t=\alpha-\FDP_w(t)$ and $c=\gamma(1-\alpha)$.
The upper-truncated update satisfies
\begin{equation}
    \beta_{t+1}-\beta_t\le\gamma e_t,
    \qquad
    \beta_{t+1}\ge\beta_t-c.
    \label{eq:upper-trunc-ineq}
\end{equation}
The second inequality follows from $e_t\ge-(1-\alpha)$
and $\beta_t\le1$.

We first establish a uniform lower bound on $\beta_t$.
If $e_t\ge0$, the update cannot decrease the threshold.
If $e_t<0$, the current window contains at least one
false rejection at some
$j\in\{\max(1,t-w+1),\ldots,t\}$.
By the rejection rule, $\beta_j>0$.
Since there are at most $w$ updates from $\beta_j$
to $\beta_{t+1}$, each decreasing the threshold
by at most $c$, we have
\[
    \beta_{t+1}
    \ge\beta_j-(t-j+1)c
    >-wc.
\]
Starting from $\beta_1=\alpha>0$, induction yields
$\beta_t>-wc$ for all $t\ge1$.

Rearranging the first inequality in
\eqref{eq:upper-trunc-ineq} and summing over
$t=1,\ldots,T$ gives
\begin{equation}
    \sum_{t=1}^T\{\FDP_w(t)-\alpha\}
    \le\frac{\beta_1-\beta_{T+1}}{\gamma}
    \le\frac{\alpha+w\gamma(1-\alpha)}{\gamma}.
    \label{eq:telescope}
\end{equation}
Dividing by $T$ establishes the finite-time bound.
The asymptotic statement follows by letting $T\to\infty$
with a fixed user-specified window size $w$ and step size
$\gamma$.
\end{proof}

\subsection{Proof of Theorem~\ref{thm:alpha-death}}

\begin{proof}
Fix any time $\tau$ such that $\beta_\tau\leq0$,
and let
\[
    \tau_{\mathrm{rec}}
    =\inf\{t>\tau:\beta_t>0\}.
\]
Set $t_0=\tau+w-1$.
Before recovery, $\beta_t\leq0$, so the tie-breaking
convention gives $\delta_t=0$.

If $\tau_{\mathrm{rec}}\leq t_0$, the claimed bound
follows immediately. Otherwise, no rejections occur
during $\tau,\ldots,t_0$, and all earlier rejections
have exited the moving window. Hence, $\FDP_w(t)=0$ for $t_0\leq t<\tau_{\mathrm{rec}}$. 
Throughout this period, the threshold update becomes
\[
    \beta_{t+1}
    =\min\{1,\beta_t+\gamma\alpha\}.
\]

By the strict lower bound established in
Theorem~\ref{thm:upper-trunc}, 
   $ \beta_{t_0}>-w\gamma(1-\alpha).$ 
Let
\[
    m=\left\lceil\frac{w(1-\alpha)}{\alpha}\right\rceil.
\]
Suppose, for contradiction, that
$\tau_{\mathrm{rec}}>t_0+m$.
Then all thresholds from $t_0$ through $t_0+m$
remain nonpositive, so upper truncation is inactive
during these updates. Consequently,
\[
\begin{aligned}
    \beta_{t_0+m}
    &=\beta_{t_0}+m\gamma\alpha\\
    &>-w\gamma(1-\alpha)+m\gamma\alpha\\
    &\geq0,
\end{aligned}
\]
contradicting $\beta_{t_0+m}\leq0$.
Therefore,
\[
\begin{aligned}
    \tau_{\mathrm{rec}}-\tau
    &\leq w-1+m\\
    &=w-1+
      \left\lceil\frac{w(1-\alpha)}{\alpha}\right\rceil\\
    &=\left\lceil\frac{w}{\alpha}\right\rceil-1.
\end{aligned}
\]
The strict lower bound ensures that the result also
holds when $w(1-\alpha)/\alpha$ is an integer.
\end{proof}

\subsection{Proof of Theorem~\ref{thm:sa-longrun}}

\begin{proof}
We first show that a positive testing threshold implies
a lower bound on the latent state:
\begin{equation}
    \beta_j>0
    \quad\Longrightarrow\quad
    z_j>-M-\gamma\alpha.
    \label{eq:positive-beta-anchor}
\end{equation}
For $j=1$, this follows from $z_1=\beta_1=\alpha$.
For $j\ge2$, the truncation rule in
\eqref{eq:beta-sa} implies that $\beta_j>0$
only if the corresponding argument is positive.
In the restart branch, where $e_{j-1}=\alpha$,
we have
\[
    z_j+\gamma\alpha+M>0,
\]
which gives \eqref{eq:positive-beta-anchor}.
In the normal branch, $\beta_j>0$ implies
\[
    z_j+\gamma e_{j-1}>0.
\]
Since $e_{j-1}\le\alpha$ and $\gamma\ge0$,
we obtain
$z_j>-\gamma\alpha\ge-M-\gamma\alpha$.
Thus, \eqref{eq:positive-beta-anchor} holds
regardless of the restart cap.

We next establish the uniform lower bound
\begin{equation}
    z_t>L_M:=-M-\gamma\alpha-\eta w(1-\alpha),
    \qquad t\ge1.
    \label{eq:sa-lower-bound-proof}
\end{equation}
We proceed by induction. The bound holds at $t=1$
because $z_1=\alpha>L_M$.
Suppose it holds at time $t$.

If $e_t\ge0$, then
$z_{t+1}=z_t+\eta e_t\ge z_t>L_M$.

If $e_t<0$, then $\FDP_w(t)>\alpha>0$.
Hence, at least one false rejection must have occurred
within the current moving window.
Let $j\in\{\max(1,t-w+1),\ldots,t\}$
be the time of such a rejection.
By the rejection rule, $\beta_j>0$, so
\eqref{eq:positive-beta-anchor} gives
$z_j>-M-\gamma\alpha$.
Moreover, since
$e_u=\alpha-\FDP_w(u)\ge-(1-\alpha)$
for every $u$, the latent-state recursion yields
\[
\begin{aligned}
    z_{t+1}
    &=z_j+\eta\sum_{u=j}^{t}e_u\\
    &\ge z_j-\eta(t-j+1)(1-\alpha)\\
    &>-M-\gamma\alpha-\eta w(1-\alpha)
    =L_M,
\end{aligned}
\]
where the last inequality uses $t-j+1\le w$.
This completes the induction.

Finally, summing the untruncated latent-state
updates in \eqref{eq:z-update} gives
\[
    z_{T+1}-z_1
    =\eta\sum_{t=1}^{T}
       \bigl(\alpha-\FDP_w(t)\bigr).
\]
Rearranging and applying
\eqref{eq:sa-lower-bound-proof}, we obtain
\[
\begin{aligned}
    \frac1T\sum_{t=1}^{T}\FDP_w(t)
    &=\alpha+\frac{z_1-z_{T+1}}{\eta T}\\
    &\le
    \alpha+
    \frac{\alpha+M+\gamma\alpha
          +\eta w(1-\alpha)}{\eta T}.
\end{aligned}
\]
This proves \eqref{eq:sa-bound}.
As the remainder vanishes when $T\to\infty$,
\[
    \limsup_{T\to\infty}
    \frac1T\sum_{t=1}^{T}\FDP_w(t)
    \le\alpha,
\]
as claimed.
\end{proof}

\subsection{Proof of Theorem~\ref{thm:sa-recovery}}
\begin{proof}
First consider any update with $\FDP_w(t)=0$, so that
$e_t=\alpha$. We claim that
\begin{equation}
 \beta_{t+1}>0
 \quad\Longleftrightarrow\quad
 z_{t+1}+\gamma\alpha+M>0.
 \label{eq:sa-clean-positivity}
\end{equation}
In the restart branch, this follows from $h_{t+1}>0$ and the
truncation argument $z_{t+1}+\gamma\alpha+M$.
If the normal branch is used on a clean-window update, the
restart condition implies $z_{t+1}>0$. Hence both the normal
truncation argument $z_{t+1}+\gamma\alpha$ and
$z_{t+1}+\gamma\alpha+M$ are strictly positive.
This proves~\eqref{eq:sa-clean-positivity}.

Fix a finite onset $\tau$, 
$\tau_{\mathrm{rec}}$, and set
$t_0=\tau+w-1$. Define
\[
 m_M=
 \max\left\{1,\,
 1+\left\lfloor
 \frac{-z_{t_0}-\gamma\alpha-M}{\eta\alpha}
 \right\rfloor\right\}.
\]
This is the smallest positive integer satisfying
\begin{equation}
 z_{t_0}+m_M\eta\alpha+\gamma\alpha+M>0.
 \label{eq:sa-recovery-crossing}
\end{equation}

If $\tau_{\mathrm{rec}}\le t_0$, then
$\tau_{\mathrm{rec}}-\tau\le w-1\le w-1+m_M$.
Otherwise, no rejection occurs from $\tau$ through $t_0$,
so the window is empty at $t_0$. As long as recovery has not
occurred, no new rejection enters the window, and therefore
\[
 e_t=\alpha,\qquad t_0\le t<\tau_{\mathrm{rec}}.
\]
Suppose, for a contradiction, that
$\tau_{\mathrm{rec}}>t_0+m_M$. The latent recursion then gives
\[
 z_{t_0+m_M}=z_{t_0}+m_M\eta\alpha.
\]
Applying~\eqref{eq:sa-clean-positivity} to the update at
$t_0+m_M-1$ and using~\eqref{eq:sa-recovery-crossing} yields
$\beta_{t_0+m_M}>0$, a contradiction. Hence
\[
 \tau_{\mathrm{rec}}-\tau\le w-1+m_M.
\]

Finally, Theorem~\ref{thm:sa-longrun} gives
\[
 z_{t_0}>-M-\gamma\alpha-\eta w(1-\alpha).
\]
Consequently,
\[
 \frac{-z_{t_0}-\gamma\alpha-M}{\eta\alpha}
 <\frac{w(1-\alpha)}{\alpha}.
\]
Since $w(1-\alpha)/\alpha>0$, it follows that
\[
 m_M\le
 \left\lceil\frac{w(1-\alpha)}{\alpha}\right\rceil.
\]
Using $w\in\mathbb{N}$, we obtain
\[
 \tau_{\mathrm{rec}}-\tau
 \le w-1+
 \left\lceil\frac{w(1-\alpha)}{\alpha}\right\rceil
 =\left\lceil\frac w\alpha\right\rceil-1.
\]
This proves both inequalities in~\eqref{eq:sa-recovery}.
\end{proof}

\subsection{Proof of Proposition~\ref{prop:adaptive-sa-longrun}}

\begin{proof}
Since $0\le\gamma_t\le\gamma_{\max}$, the argument
in the proof of Theorem~\ref{thm:sa-longrun}
extends directly to adaptive gains.
Specifically, for every $j\ge2$, a positive testing
threshold in the normal branch implies
\[
    z_j>-\gamma_{j-1}e_{j-1}
    \ge-\gamma_{\max}\alpha,
\]
while in the restart branch it implies
\[
    z_j>-M-\gamma_{j-1}\alpha
    \ge-M-\gamma_{\max}\alpha.
\]
Since the same bound holds at initialization, we obtain
\[
    \beta_j>0
    \quad\Longrightarrow\quad
    z_j>-M-\gamma_{\max}\alpha.
\]

If $e_t<0$, the current moving window contains a false
rejection at some
$j\in\{\max(1,t-w+1),\ldots,t\}$.
By the rejection rule, $\beta_j>0$.
Using the above bound and $e_u\ge-(1-\alpha)$,
we have
\[
\begin{aligned}
    z_{t+1}
    &=z_j+\eta\sum_{u=j}^{t}e_u\\
    &>-M-\gamma_{\max}\alpha
       -\eta w(1-\alpha).
\end{aligned}
\]
Since updates with $e_t\ge0$ cannot decrease the latent
state, induction yields
\[
    z_t>L_M^{\gamma_{\max}}
    =
    -M-\gamma_{\max}\alpha-\eta w(1-\alpha),
    \qquad t\ge1.
\]

As $\eta$ remains fixed, the telescoping identity
\eqref{eq:z-telescope} gives
\[
\begin{aligned}
    \frac1T\sum_{t=1}^{T}\FDP_w(t)
    &=\alpha+\frac{z_1-z_{T+1}}{\eta T}\\
    &\le\alpha+
    \frac{\alpha(1+\gamma_{\max})
          +M+\eta w(1-\alpha)}{\eta T}.
\end{aligned}
\]
The asymptotic statement follows by letting $T\to\infty$.
\end{proof}

\subsection{Proof of Proposition~\ref{prop:adaptive-sa-recovery}}

\begin{proof}
Whenever $\FDP_w(t)=0$, we have $e_t=\alpha$.
Since $h_{t+1}>0$, the threshold update satisfies
\begin{equation}
    \beta_{t+1}>0
    \quad\Longleftrightarrow\quad
    z_{t+1}+\gamma_t\alpha+M>0.
    \label{eq:adaptive-clean-recovery}
\end{equation}
In the restart branch, this follows directly from
\eqref{eq:beta-sa}.
In the normal branch, $\FDP_w(t)=0$ implies $z_t>0$,
and hence $z_{t+1}=z_t+\eta\alpha>0$,
so both sides of \eqref{eq:adaptive-clean-recovery}
hold.

Fix a finite onset $\tau$ and define
\[
    t_0:=\tau+w-1,
    \qquad
    m:=
    \left\lceil
        \frac{w(1-\alpha)}{\alpha}
        +\frac{\gamma_{\max}-\gamma_{\min}}{\eta}
    \right\rceil.
\]
Suppose, for contradiction, that
$\tau_{\mathrm{rec}}>t_0+m$.
Since a zero testing threshold produces no rejection,
the moving window contains no rejections from $t_0$
until recovery. Consequently,
\[
    e_t=\alpha,
    \qquad t_0\le t<\tau_{\mathrm{rec}}.
\]
By Proposition~\ref{prop:adaptive-sa-longrun},
\[
    z_{t_0}>
    -M-\gamma_{\max}\alpha-\eta w(1-\alpha).
\]
The latent-state recursion therefore yields
\[
\begin{aligned}
    z_{t_0+m}
    &=z_{t_0}+m\eta\alpha\\
    &>-M-\gamma_{\max}\alpha
        -\eta w(1-\alpha)+m\eta\alpha\\
    &\ge -M-\gamma_{\min}\alpha,
\end{aligned}
\]
where the last inequality follows from the definition
of $m$.
Since $\gamma_{t_0+m-1}\ge\gamma_{\min}$,
\[
    z_{t_0+m}+\gamma_{t_0+m-1}\alpha+M>0.
\]
By \eqref{eq:adaptive-clean-recovery},
$\beta_{t_0+m}>0$, contradicting
$\tau_{\mathrm{rec}}>t_0+m$.

Therefore,
\[
\begin{aligned}
    \tau_{\mathrm{rec}}-\tau
    &\le w-1+m\\
    &=
    \left\lceil
        \frac{w}{\alpha}
        +\frac{\gamma_{\max}-\gamma_{\min}}{\eta}
    \right\rceil-1,
\end{aligned}
\]
where the last equality follows from $w\in\mathbb N$.
This proves \eqref{eq:adaptive-sa-recovery}.
\end{proof}

\subsection{Proof of Theorem~\ref{thm:oracle-restart}}
\label{proof:thm:oracle-restart}

\begin{proof}
Fix a restart threshold $h\in(0,1]$.
Under the local i.i.d.\ two-group model, define
\[
    a(h):=\Pr(s_t\le h,\theta_t=0)
    =\pi G^{(0)}(h),
    \qquad
    b(h):=\Pr(s_t\le h,\theta_t=1)
    =(1-\pi)G^{(1)}(h).
\]
These are the false- and true-rejection probabilities
at an active testing step.

If $a(h)=0$, no false rejection occurs, and the
initially empty window remains free of false discoveries.
Consequently,
\[
    z_t=-\eta x+\eta\alpha t,
    \qquad
    \tau_x(h)=\left\lceil\frac{x}{\alpha}\right\rceil.
\]
Since every step is active,
\[
    \mathbb E[N_x^+(h)]
    =
    b(h)\tau_x(h).
\]
Thus, the restart efficiency equals $b(h)$
for every $x>0$.

For the remainder of the proof, suppose $0<a(h)<1$.

\paragraph{Complete restart cycles.}

Extend the idealized oracle policy indefinitely,
including beyond its first recovery time.
This extension leaves the process unchanged
up to $\tau_x(h)$.

Each cycle begins with an empty feedback window.
Testing proceeds at threshold $h$ until the first
false rejection, followed by $w-1$ inactive steps.
Testing then resumes when the false rejection
has left the moving window.
Under the i.i.d.\ model, successive complete
cycle paths are independent and identically distributed.

Recall that
\[
    \sigma_\tau(h)
    :=
    \inf\{t\ge\tau:s_t\le h,\theta_t=0\}
\]
denotes the first false-rejection time
in a cycle beginning at $\tau$.
The cycle duration is therefore
$\sigma_\tau(h)-\tau+w$.

Since
\[
    \Pr(\sigma_\tau(h)-\tau=n)
    =
    (1-a(h))^n a(h),
    \qquad n=0,1,\ldots,
\]
we have
\[
    \mathbb E[\sigma_\tau(h)-\tau+w]
    =
    \frac{1}{a(h)}+w-1.
\]

Conditional on an active step not producing
a false rejection, the probability of a
true rejection is
\[
    q_h:=\frac{b(h)}{1-a(h)}.
\]
Given $\sigma_\tau(h)-\tau=n$, the expected
number of true discoveries before the first
false rejection is $nq_h$.
Hence
\[
    \mathbb E\left[
        \sum_{t=\tau}^{\sigma_\tau(h)}
        \mathbf 1\{s_t\le h,\theta_t=1\}
    \right]=
    \frac{1-a(h)}{a(h)}q_h
    =
    \frac{b(h)}{a(h)}.
\]

\paragraph{The polluted-window cost.}

Consider a complete cycle starting at time $1$.
Index the $w$ feedback updates following its
first false rejection by $j=0,\ldots,w-1$,
where $j=0$ corresponds to time $\sigma_1(h)$.

At update $j$, the false rejection remains
in the window, together with at most
$w-1-j$ preceding active steps.
Conditional on $\sigma_1(h)-1=n$,
each preceding step is independently
a true rejection with probability $q_h$.

Thus, the number of surviving true rejections
has distribution
\[
    \operatorname{Binomial}
    \bigl(\min\{n,w-1-j\},q_h\bigr),
\]
and the corresponding FDP equals
\[
    \frac{1}{
        1+\operatorname{Binomial}
        (\min\{n,w-1-j\},q_h)
    }.
\]

Define
\[
    \phi_m(q)
    :=
    \mathbb E\left[
        \frac{1}{1+\operatorname{Binomial}(m,q)}
    \right]
    =
    \frac{1-(1-q)^{m+1}}{(m+1)q},
    \qquad q>0,
\]
with $\phi_m(0):=1$.

For $m=w-1-j$, averaging over
$\sigma_1(h)-1$ gives
\[
    \mathbb E\left[
        \phi_{\min\{\sigma_1(h)-1,m\}}(q_h)
    \right]=
    \sum_{n=0}^{m-1}
    a(h)(1-a(h))^n\phi_n(q_h)+
    (1-a(h))^m\phi_m(q_h).
\]

Therefore, the expected cumulative FDP
over a complete cycle is
\[
\begin{aligned}
    B_w(h)
    &:=
    \mathbb E\left[
        \sum_{t=1}^{\sigma_1(h)+w-1}
        \FDP_w(t)
    \right]\\
    &=
    \sum_{m=0}^{w-1}
    \left[
        \sum_{n=0}^{m-1}
        a(h)(1-a(h))^n\phi_n(q_h)
        +(1-a(h))^m\phi_m(q_h)
    \right],
\end{aligned}
\]
where an empty sum equals zero.

\paragraph{Cycle drift.}

Recall that the expected latent-state increment
per complete cycle, scaled by $\eta$, is
\[
    \Delta(h)
    :=
    \mathbb E\left[
        \sum_{t=1}^{\sigma_1(h)+w-1}
        \{\alpha-\FDP_w(t)\}
    \right].
\]
Since the FDP is zero at all active steps
before the first false rejection,
\[
    \Delta(h)
    =
    \alpha\left(
        \frac{1}{a(h)}+w-1
    \right)-B_w(h).
\]

By assumption, $\Delta(h)>0$.
Moreover, each complete cycle has a scaled
latent-state increment bounded below by $-w$,
because all feedback values belong to
$[\alpha-1,\alpha]$, and the FDP is zero
before the first false rejection.

\paragraph{Recovery and stopped cycle totals.}

Let $t_1=1$ and recursively define the
starting times of successive cycles by
\[
    t_{i+1}
    :=
    \sigma_{t_i}(h)+w,
    \qquad i\ge1.
\]
Thus, cycle $i$ occupies the interval
$[t_i,t_{i+1}-1]$.

Write
\[
    T_k:=t_{k+1}-1,
    \qquad T_0:=0,
\]
for the endpoint of the $k$-th complete cycle.
Define its scaled latent-state increment as
\[
    \Delta_i
    :=
    \sum_{t=t_i}^{T_i}
    \{\alpha-\FDP_w(t)\}.
\]
The variables $\{\Delta_i\}_{i\ge1}$ are i.i.d.,
with $\mathbb E[\Delta_i]=\Delta(h)>0$ and $\Delta_i\ge-w.$ 

Define the first cycle endpoint at which
the initial scaled debt is repaid:
\[
    J_x
    :=
    \inf\left\{
        k\ge1:
        \sum_{i=1}^k\Delta_i\ge x
    \right\}.
\]

Since $\Delta_i\ge-w$ and
$\mathbb E[\Delta_i]>0$, there exists
$\lambda>0$ such that
\[
    r:=
    \mathbb E[e^{-\lambda\Delta_i}]<1.
\]
Consequently, for every integer $n\ge0$,
\[
\begin{aligned}
    \Pr(J_x>n)
    \le
    \Pr\left(
        \sum_{i=1}^n\Delta_i<x
    \right)\le e^{\lambda x}r^n.
\end{aligned}
\]
Summing these tail bounds yields
    $\mathbb E[J_x]=O(x+1).$ 
In particular, $J_x$ is almost surely finite,
and the actual first recovery occurs no later
than $T_{J_x}$.

Let
\[
    K_x
    :=
    \min\{k\ge1:\tau_x(h)\le T_k\}
\]
denote the index of the cycle containing
the actual first recovery.
Then
\[
    K_x\le J_x,
    \qquad
    \mathbb E[K_x]=O(x+1)<\infty.
\]

Let $\mathcal G_i$ be the sigma-field generated
by the first $i$ complete cycle paths.
The event $\{K_x\ge i\}$ is determined by
the first $i-1$ cycles and is independent
of the $i$-th cycle.

By the stopping-time property and independence
of successive cycles, Wald's identity gives
\[
\begin{aligned}
    \mathbb E[T_{K_x}]
    &=
    \sum_{i\ge1}
    \mathbb E\left[
        (T_i-T_{i-1})
        \mathbf 1\{K_x\ge i\}
    \right]\\
    &=
    \mathbb E[K_x]
    \left(
        \frac{1}{a(h)}+w-1
    \right).
\end{aligned}
\]
Similarly,
\[
\begin{aligned}
    \mathbb E\left[
        \sum_{i=1}^{K_x}
        \sum_{t=t_i}^{\sigma_{t_i}(h)}
        \mathbf 1\{s_t\le h,\theta_t=1\}
    \right]=
    \mathbb E[K_x]\frac{b(h)}{a(h)}.
\end{aligned}
\]

Since $\tau_x(h)\le T_{K_x}$,
\[
    \mathbb E[\tau_x(h)]
    \le
    \mathbb E[K_x]
    \left(
        \frac{1}{a(h)}+w-1
    \right)
    <\infty.
\]

\paragraph{The terminal-cycle correction.}

The complete-cycle totals include the unused
portion of the cycle containing recovery.
Consequently,
\[
    0\le
    T_{K_x}-\tau_x(h)
    \le
    \sigma_{t_{K_x}}(h)-t_{K_x}+w,
\]
and
\[
\begin{aligned}
    0
    &\le
    \sum_{i=1}^{K_x}
    \sum_{t=t_i}^{\sigma_{t_i}(h)}
    \mathbf 1\{s_t\le h,\theta_t=1\}
    -N_x^+(h)\\
    &\le
    \sigma_{t_{K_x}}(h)-t_{K_x}+w.
\end{aligned}
\]

For any $u\ge0$, independence of each cycle
from the preceding cycles gives
\[
\begin{aligned}
    &\Pr\left(
        \sigma_{t_{K_x}}(h)-t_{K_x}+w>u
    \right)\\
    &\quad\le
    \sum_{i\ge1}
    \Pr(K_x\ge i)
    \Pr(\sigma_1(h)+w-1>u)\\
    &\quad=
    \mathbb E[K_x]
    \Pr(\sigma_1(h)+w-1>u).
\end{aligned}
\]

Since $\sigma_1(h)$ has a geometric tail,
there exist constants $c_1,c_2>0$,
independent of $x$, such that
\[
\begin{aligned}
    \Pr\left(
        \sigma_{t_{K_x}}(h)-t_{K_x}+w>u
    \right)\le
    \min\left\{
        1,\,
        c_1\mathbb E[K_x]e^{-c_2u}
    \right\}.
\end{aligned}
\]
Integrating this bound and using
$\mathbb E[K_x]=O(x+1)$ yields
\[
    \mathbb E\left[
        \sigma_{t_{K_x}}(h)-t_{K_x}+w
    \right]
    =
    O(\log(2+x)).
\]

\paragraph{Comparison with the recovery scale.}

Since $\FDP_w(t)\ge0$, every scaled
latent-state increment satisfies
\[
    \frac{z_t-z_{t-1}}{\eta}
    =
    \alpha-\FDP_w(t)
    \le\alpha.
\]
Starting from $z_0=-\eta x$, recovery
requires a cumulative scaled increment
of at least $x$. Thus,
\[
\begin{aligned}
    0
    &\le
    \frac{z_{\tau_x(h)}}{\eta}\\
    &=
    -x+
    \sum_{t=1}^{\tau_x(h)}
    \{\alpha-\FDP_w(t)\}\\
    &\le
    -x+\alpha\tau_x(h).
\end{aligned}
\]
Therefore,
\[
    \tau_x(h)\ge\frac{x}{\alpha}.
\]

Together with $\tau_x(h)\le T_{K_x}$
and Wald's identity, this gives
\[
    \mathbb E[K_x]
    \left(
        \frac{1}{a(h)}+w-1
    \right)
    \ge
    \frac{x}{\alpha}.
\]
Hence
\[
    \mathbb E[K_x]
    \ge
    \frac{x}{
        \alpha\{1/a(h)+w-1\}
    }.
\]

The expected number of cycles therefore
grows at least linearly with the initial
debt, whereas the expected terminal-cycle
length grows only logarithmically.
In particular,
\[
    \frac{
        \mathbb E[
            \sigma_{t_{K_x}}(h)-t_{K_x}+w
        ]
    }{
        \mathbb E[K_x]
    }
    =
    O\left(
        \frac{\log(2+x)}{x}
    \right)
    \longrightarrow0.
\]

\paragraph{Passage to the efficiency limit.}

Taking expectations in the terminal-cycle
correction inequalities and applying
Wald's identity gives
\[
\begin{aligned}
    0
    \le
    \mathbb E[K_x]
    \left(
        \frac{1}{a(h)}+w-1
    \right)
    -
    \mathbb E[\tau_x(h)]\le
    \mathbb E[
        \sigma_{t_{K_x}}(h)-t_{K_x}+w
    ],
\end{aligned}
\]
and
\[
\begin{aligned}
    0
    \le
    \mathbb E[K_x]\frac{b(h)}{a(h)}
    -
    \mathbb E[N_x^+(h)]\le
    \mathbb E[
        \sigma_{t_{K_x}}(h)-t_{K_x}+w
    ].
\end{aligned}
\]

Dividing by $\mathbb E[K_x]$ and
letting $x\to\infty$ yields
\[
    \frac{
        \mathbb E[\tau_x(h)]
    }{
        \mathbb E[K_x]
    }
    \longrightarrow
    \frac{1}{a(h)}+w-1,
\]
and
\[
    \frac{
        \mathbb E[N_x^+(h)]
    }{
        \mathbb E[K_x]
    }
    \longrightarrow
    \frac{b(h)}{a(h)}.
\]

Consequently,
\[
\begin{aligned}
    \lim_{x\to\infty}
    \frac{
        \mathbb E[N_x^+(h)]
    }{
        \mathbb E[\tau_x(h)]
    }
    &=
    \frac{
        b(h)/a(h)
    }{
        1/a(h)+w-1
    }\\
    &=
    \frac{
        b(h)
    }{
        1+a(h)(w-1)
    }\\
    &=
    \frac{
        (1-\pi)G^{(1)}(h)
    }{
        1+\pi G^{(0)}(h)(w-1)
    }.
\end{aligned}
\]
This proves \eqref{eq:eff-limit-full}.
\end{proof}

\subsection{Proof of Proposition~\ref{prop:efficiency_slow_shift}}

\begin{proof}
Fix the threshold $h\in(0,1]$.
For notational simplicity, define
\[
    P_i
    :=
    \prod_{j=0}^{i-1}
    (1-a_j(h)),
    \qquad
    P_0=1,
    \qquad
    \chi:=1-\underline a\in(0,1).
\]
By independence across time, $P_i$ is the
probability that the first $i$ active steps
contain no false rejection. In particular,
$P_i\le\chi^i$.

Recall that $\sigma(h)$ denotes the
first false-rejection time in the cycle.
The expected number of true discoveries
during the active phase is
\[
    \mathbb E\left[
        \sum_{t=0}^{\sigma(h)}
        \mathbf 1\{s_t\le h,\theta_t=1\}
    \right]
    =
    \sum_{i=0}^{\infty}
    P_i b_i(h).
\]
Similarly, the expected cycle duration,
including the $w-1$ inactive steps
following the first false rejection, is
\[
    \mathbb E[\sigma(h)+w]
    =
    w-1+\sum_{i=0}^{\infty}P_i.
\]
Both expectations are finite because
$P_i\le\chi^i$.

Under the frozen-distribution model,
where the false- and true-rejection
probabilities remain fixed at
$a_0(h)$ and $b_0(h)$, respectively,
the corresponding expectations are
\[
    \frac{b_0(h)}{a_0(h)}
    \qquad\text{and}\qquad
    \frac{1}{a_0(h)}+w-1.
\]
Their ratio is
\[
    \frac{
        b_0(h)/a_0(h)
    }{
        1/a_0(h)+w-1
    }
    =
    \frac{
        b_0(h)
    }{
        1+(w-1)a_0(h)
    }.
\]

We now bound the deviations from these
frozen-distribution expectations.

A telescoping expansion of products gives,
for $i\ge1$,
\[
\begin{aligned}
    \left|
        P_i-(1-a_0(h))^i
    \right|
    &\le
    \chi^{i-1}
    \sum_{j=0}^{i-1}
    |a_j(h)-a_0(h)|\\
    &\le
    \nu\chi^{i-1}\binom{i}{2}.
\end{aligned}
\]

Therefore,
\[
\begin{aligned}
    &\left|
        \mathbb E\left[
            \sum_{t=0}^{\sigma(h)}
            \mathbf 1\{s_t\le h,\theta_t=1\}
        \right]
        -
        \frac{b_0(h)}{a_0(h)}
    \right|\\
    &\quad\le
    \sum_{i=0}^{\infty}
    P_i|b_i(h)-b_0(h)|
    +
    b_0(h)
    \sum_{i=1}^{\infty}
    \left|
        P_i-(1-a_0(h))^i
    \right|\\
    &\quad\le
    \nu\left\{
        \frac{\chi}{\underline a^2}
        +
        \frac{\chi}{\underline a^3}
    \right\},
\end{aligned}
\]
where we used $b_0(h)\le1$ and
\[
    \sum_{i\ge0}i\chi^i
    =
    \frac{\chi}{(1-\chi)^2},
    \qquad
    \sum_{i\ge1}\binom{i}{2}\chi^{i-1}
    =
    \frac{\chi}{(1-\chi)^3}.
\]

Likewise, the deviation in expected
cycle duration satisfies
\[
\begin{aligned}
    &\left|
        \mathbb E[\sigma(h)+w]
        -
        \left\{
            \frac{1}{a_0(h)}+w-1
        \right\}
    \right|\\
    &\quad\le
    \sum_{i=1}^{\infty}
    \left|
        P_i-(1-a_0(h))^i
    \right|\\
    &\quad\le
    \nu\frac{\chi}{\underline a^3}.
\end{aligned}
\]

Finally, note that
\[
    \mathbb E[\sigma(h)+w]\ge w,
    \qquad
    \frac{
        b_0(h)/a_0(h)
    }{
        1/a_0(h)+w-1
    }
    \le1.
\]
Using the preceding bounds and the
definition of $\mathcal E^{\mathrm{cycle}}(h)$,
we obtain
\[
\begin{aligned}
    &\left|
        \mathcal E^{\mathrm{cycle}}(h)
        -
        \frac{b_0(h)}
             {1+(w-1)a_0(h)}
    \right|\\
    &\quad\le
    \frac{
        \left|
            \mathbb E\left[
                \sum_{t=0}^{\sigma(h)}
                \mathbf 1\{s_t\le h,\theta_t=1\}
            \right]
            -
            b_0(h)/a_0(h)
        \right|
    }{
        \mathbb E[\sigma(h)+w]
    }\\
    &\qquad+
    \frac{
        b_0(h)/a_0(h)
    }{
        1/a_0(h)+w-1
    }
    \frac{
        \left|
            \mathbb E[\sigma(h)+w]
            -
            \{1/a_0(h)+w-1\}
        \right|
    }{
        \mathbb E[\sigma(h)+w]
    }\\
    &\quad\le
    \frac{\nu}{w}
    \left\{
        \frac{\chi}{\underline a^2}
        +
        \frac{2\chi}{\underline a^3}
    \right\}\\
    &\quad=
    \frac{\nu}{w}
    \left\{
        \frac{1-\underline a}{\underline a^2}
        +
        \frac{2(1-\underline a)}{\underline a^3}
    \right\}.
\end{aligned}
\]
This proves \eqref{eq:one-cycle-slow-drift}.
\end{proof}

\section{Assumptions and Proofs for Section~\ref{sec:aomt-up-stationary}}
\label{app:stationarity-proofs}

\subsection{Common state representation and assumptions}
\label{app:stationarity-assumptions}

Throughout the appendix, we use pre-decision states. Define the
length-$w$ decision--label history by
\[
 \mathcal H_{t-1}
 =\bigl((\delta_{t-w},\theta_{t-w}),\ldots,
        (\delta_{t-1},\theta_{t-1})\bigr),
\]
with $(\delta_t,\theta_t)=(0,0)$ for $t\le0$, and let
\[
 S_t=
 \begin{cases}
 (\beta_t,\mathcal H_{t-1}),&\text{for MART},\\
 (z_t,\beta_t,\mathcal H_{t-1}),&\text{for SMART}.
 \end{cases}
\]
For each procedure, let $\mathcal S$ consist of the algorithmic
states obtainable from the prescribed initialization by finite
structurally admissible decision--label words. A pair
$(d,u)\in\{0,1\}^2$ is admissible when $d=0$ at a nonpositive
threshold, $d=1$ at threshold one, and either decision is allowed at an
interior threshold; either label is allowed. This forward-invariant
state space may contain transient states. Under the SMART support
assumption below, every structurally admissible finite word has positive
probability and the space agrees with the probabilistically reachable
algorithmic states.

Write $X_t=S_t$ and $\mathcal X=\mathcal S$ in the i.i.d.\ case,
and $X_t=(S_t,Z_t)$ and $\mathcal X=\mathcal S\times\mathbb R$
in the AR case. Let $P$ denote the corresponding transition kernel.
For either process, define $f$ through its history coordinate
$\mathcal H=((d_i,u_i))_{i=1}^w$ by
\begin{equation}
 f(x)=\frac{\sum_{i=1}^w d_i(1-u_i)}{1\vee\sum_{i=1}^w d_i}.
 \label{eq:sa-state-fdp}
\end{equation}
Then $0\le f\le1$ and $f(X_{t+1})=\FDP_w(t)$. The environmental
coordinate, when present, is denoted by $y$; $z$ always denotes the
algorithmic latent coordinate.

\begin{assumption}[Emission support for SMART]
\label{assump:sa-support}
In the i.i.d.\ model, $\pi\in(0,1)$ and, for $j\in\{0,1\}$,
\[
 G^{(j)}(0)=0,\qquad 0<G^{(j)}(u)<1\quad(0<u<1).
\]
In the AR model, $K(y,\{0\}\times\{0,1\})=0$ for every $y$,
and, for every compact interval $C$, $u\in(0,1)$, and
$j\in\{0,1\}$,
\begin{equation}
 \inf_{y\in C}K(y,[0,u]\times\{j\})>0,
 \qquad
 \inf_{y\in C}K(y,(u,1]\times\{j\})>0.
 \label{eq:sa-ar-full-support}
\end{equation}
\end{assumption}

The support conditions give positive probability to every admissible
decision--label outcome. On a compact set of environmental states, the
AR conditions supply a uniform positive lower bound for any fixed
finite collection of admissible outcomes, as required in the
minorization arguments \citep{meyn2009markov,hairer2011harris}.
No emission density is required. In particular,
\eqref{eq:sa-ar-full-support} follows if each displayed kernel
probability is strictly positive and continuous in $y$.

\begin{assumption}[Finite communication certificate]
\label{assump:sa-communication}
Suppose $\alpha\in\mathbb Q$. For the $b_\star$ in
Assumption~\ref{assump:sa-feedback-dominance}, there exist
\[
 B\ge\max\{\eta\alpha,b_\star+\gamma(1-\alpha)\}
 \quad\text{and}\quad s_\star\in\mathcal S
\]
such that every state in
\[
 \mathcal C_B:=\{s\in\mathcal S:\widetilde z(s)\le B\}
\]
can reach $s_\star$ along a finite structurally admissible word.
There are also two admissible return words from $s_\star$ to itself
with coprime positive lengths. The paths may leave $\mathcal C_B$.
\end{assumption}

Lemma~\ref{lem:sa-compensated-drift} shows that $\mathcal C_B$ is
finite. The certificate is therefore verifiable by finitely many paths
for fixed parameters. Under the support assumption, the same
deterministic paths have positive probability in the i.i.d.\ and AR
models. The assumption does not require every pair of reachable states
to communicate, nor does it presuppose recurrence or stationarity.

\paragraph{Arithmetic restriction.}
Let $L_w=\operatorname{lcm}(1,\ldots,w)$. Each window FDP belongs
to $L_w^{-1}\mathbb Z$. An exact return of the algorithmic state
after $n$ steps therefore requires
\[
 n\alpha=\sum_{k=0}^{n-1}\FDP_w(t+k),\qquad
 nL_w\alpha\in\mathbb Z.
\]
If $L_w\alpha$ has denominator $b$ in lowest terms, every return
length is a multiple of $b$. Coprime returns consequently require
$L_w\alpha\in\mathbb Z$; in particular, the assumption cannot
hold when $w=1$. This necessary condition is not sufficient for
communication or aperiodicity. Thus full-sequence total-variation convergence is
conditional on the communication and aperiodicity certificate,
even when the restoring-drift condition holds.

The uniform AR feedback bound is also substantive: it requires
restoring feedback in every environmental state, rather than only
on average under the invariant environmental law. For example, it
holds if the conditional null proportion and the conditional null
probability of $p_t\le b_\star$ have uniform lower bounds whose
product exceeds $\alpha$. Replacing this requirement by an averaged
drift condition would need a different stability argument.

\subsection{Proof of Theorem~\ref{thm:aomt-up-stationary}}
\label{app:up-pointwise}

\begin{proof}
The state representation above defines a time-homogeneous Markov
chain. By the pathwise lower bound in
Theorem~\ref{thm:upper-trunc},
\[
 \underline\beta:=-w\gamma(1-\alpha)
 \le\beta_t\le1
\]
on the entire admissible state space.

\paragraph{A common reset.}
A consecutive block of non-null observations introduces no new
false rejections. After $w$ observations, all inherited false
rejections have left the window, so the moving-window FDP is zero.
As long as the block continues, the threshold update becomes
\[
 \beta_{t+1}=\min\{1,\beta_t+\gamma\alpha\}.
\]
Starting from $\beta_t\ge\underline\beta$, at most
\[
 N:=\left\lceil
       \frac{1-\underline\beta}{\gamma\alpha}
     \right\rceil
\]
such updates are needed to reach threshold one. At threshold one,
every observation is rejected. A further $w$ non-null observations
therefore fill the history with $(1,1)$.

Consequently, a block of
\[
 m:=2w+N+1
\]
non-null observations sends the algorithmic state, from every
$s\in\mathcal S$, to
\[
 s_\star=(1,((1,1),\ldots,(1,1))).
\]
The extra step makes $m$ a convenient uniform bound under the
pre-decision state convention.

\paragraph{The i.i.d.\ case.}
Write $q=1-\pi>0$. A block of $m$ non-null observations has
probability $q^m$, independently of the current state. Hence
\[
 P^m(s,\cdot)\ge q^m\delta_{s_\star}(\cdot),
 \qquad s\in\mathcal S.
\]

Reset the time origin to zero and define
\[
 \tau_\star:=\inf\{n\ge0:S_n=s_\star\},
 \qquad
 \tau_\star^+:=\inf\{n\ge1:S_n=s_\star\}.
\]
Applying the reset event to successive blocks of length $m$ gives,
for $k\ge1$,
\[
 \Pr_s(\tau_\star>km)\le(1-q^m)^k,
 \qquad
 \Pr_{s_\star}(\tau_\star^+>km)\le(1-q^m)^k.
\]
Summing these block-tail bounds yields
\[
 \sup_{s\in\mathcal S}\mathbb E_s\tau_\star
 \le\frac{m}{q^m}<\infty,
 \qquad
 \mathbb E_{s_\star}\tau_\star^+
 \le\frac{m}{q^m}<\infty.
\]
Thus $s_\star$ is an accessible positive recurrent atom, and every
initial state reaches it almost surely.

Moreover, one further non-null observation preserves both the
threshold and the history at $s_\star$, so
\[
 P(s_\star,\{s_\star\})\ge q>0.
\]
Thus the chain is $\delta_{s_\star}$-irreducible, positive Harris
recurrent, and aperiodic. It has a unique invariant probability
measure $\varpi$, and
\[
 \|P^n(s,\cdot)-\varpi\|_{\mathrm{TV}}\longrightarrow0,
 \qquad s\in\mathcal S,
\]
by the convergence theorem for aperiodic positive Harris recurrent
chains \citep{meyn2009markov}.

\paragraph{The AR case.}
Let $x=(s,y)$ and define 
$ V(s,y)=1+y^2.$ 
Because the environment is exogenous,
\[
 PV(s,y)-V(s,y)
 =\sigma^2-(1-\rho^2)y^2.
\]
Choose $\lambda\in(\rho^2,1)$. For sufficiently large $R>0$,
with $C=[-R,R]$ and $\mathcal D=\mathcal S\times C$, there is
$b<\infty$ such that
\[
 PV\le\lambda V+b\mathbf1_{\mathcal D}.
\]
Outside $\mathcal D$, this implies
\[
 PV-V\le-(1-\lambda)V\le-(1-\lambda).
\]
Stopping at
$\tau_{\mathcal D}:=\inf\{n\ge0:X_n\in\mathcal D\}$ gives
\[
 \mathbb E_x\tau_{\mathcal D}
 \le\frac{V(x)-1}{1-\lambda}<\infty,
 \qquad x\notin\mathcal D.
\]
Finite-time integrability follows from the Gaussian second
moments, and monotone convergence removes the stopping bound.
In particular, every initial state enters $\mathcal D$ almost
surely.

We next establish a small-set condition. Let $\varphi_\rho$ be
the Gaussian environmental transition density and put
\[
 c_Z:=\inf_{y,y'\in C}\varphi_\rho(y,y')>0,
 \qquad
 q_C:=\inf_{y\in C}q(y)>0.
\]
The first inequality follows from positivity and continuity of
the Gaussian density, and the second from continuity and
positivity of $q$ on the compact interval $C$.

Starting from $x\in\mathcal D$, restrict the next $m$
environmental transitions to $C$ and require all $m$ emissions
to be non-null. Each pre-decision transition emits the current
observation before advancing the environment. Thus the starting
environmental state of every required emission lies in $C$.
The common reset then gives, for every measurable $A$,
\[
 P^m(x,A)\ge c_0\psi(A),
 \qquad x\in\mathcal D,
\]
where
\[
 \psi:=\delta_{s_\star}\otimes\operatorname{Unif}(C),
 \qquad
 c_0:=\{c_Zq_C\operatorname{Leb}(C)\}^{m}>0.
\]
To see this, fix the $m$ emissions and restrict each of the $m$
environmental transitions to $C$. Every emission then has
conditional non-null probability at least $q_C$, and every
transition density is at least $c_Z$ on $C\times C$.
Integrating the first $m-1$ environmental coordinates over $C$
and comparing the last with the uniform law on $C$ gives exactly
the stated minorization.

Therefore $\mathcal D$ is small. Almost-sure access to
$\mathcal D$ and this minorization imply $\psi$-irreducibility:
every set of positive $\psi$-measure can be reached with positive
probability from every initial state. The drift and small-set
conditions consequently imply positive Harris recurrence and
a unique invariant probability measure $\varpi$
\citep{meyn2009markov}.

To verify aperiodicity, let $\mathcal E:=\{s_\star\}\times C.$ 
From any $x\in\mathcal E$, a non-null emission preserves
$s_\star$, while the environmental transition restricted to
$C$ gives
\[
 P(x,A)\ge c_1\psi(A),
 \qquad x\in\mathcal E,
 \qquad
 c_1:=c_Zq_C\operatorname{Leb}(C)>0.
\]
Since $\psi(\mathcal E)=1$, this one-step minorization establishes
strong aperiodicity. Hence
\[
 \|P^n(x,\cdot)-\varpi\|_{\mathrm{TV}}\longrightarrow0
\]
from every initial state \citep{meyn2009markov}.

\paragraph{Stationary feedback balance.}
Under either data model, the upper-truncated update implies
\[
 \beta_{t+1}
 \le\beta_t+\gamma\{\alpha-\FDP_w(t)\}.
\]
Using $f(X_{t+1})=\FDP_w(t)$, this becomes
\[
 f(X_{t+1})-\alpha
 \le\frac{\beta_t-\beta_{t+1}}{\gamma}.
\]
Under $\varpi$, the bounded threshold coordinates have the same
expectation. Taking expectations therefore yields 
$ \varpi f\le\alpha.$ 
Since $0\le f\le1$, total-variation convergence gives
\[
 \lim_{t\to\infty}\mathbb E_x[\FDP_w(t)]
 =\varpi f\le\alpha
\]
for every initial state $x$.

Finally, for any initial probability distribution $\mu$ on the
admissible state space,
\begin{equation}
 \|\mu P^n-\varpi\|_{\mathrm{TV}}
 \le
 \int\|P^n(x,\cdot)-\varpi\|_{\mathrm{TV}}\,\mu(dx)
 \longrightarrow0
 \label{eq:stationary-initial-mixtures}
\end{equation}
by dominated convergence. The same pointwise limit therefore
holds for every such initial distribution.
\end{proof}

\subsection{Structural bounds and compensated drift for SMART}

All arguments below use the original two-branch recursion
\eqref{eq:z-update}--\eqref{eq:beta-sa}: restart is triggered by
$\FDP_w(t)=0$ and $z_t\le0$, and there is no additional forced-zero
branch. Assumption~\ref{assump:sa-support} excludes zero $p$-values
almost surely, consistently with the boundary convention.

\begin{lemma}[Finite cores and compensated drift]
\label{lem:sa-compensated-drift}
Under Assumptions~\ref{assump:sa-feedback-dominance}-\ref{assump:sa-communication}, every bounded interval of latent
values contains only finitely many
states in $\mathcal S$, and $\mathcal C_B$ is finite. Define
\[
 g(s):=\widetilde z(s)-L_M+\frac{\eta(w-1)}2+1,
\]
where $L_M$ is the lower bound in Theorem~\ref{thm:sa-longrun}.
Then $g\ge1$, $|g(S_{t+1})-g(S_t)|\le2\eta$, and, under either
data model,
\begin{equation}
 \mathbb E[g(S_{t+1})-g(S_t)\mid X_t]
 \le-\eta\epsilon\quad\text{when }S_t\notin\mathcal C_B.
 \label{eq:sa-common-drift}
\end{equation}
The same conditional increment is at most $\eta\alpha$ everywhere.
\end{lemma}

\begin{proof}
Write $\alpha=a/b$ in lowest terms and let
$D=\operatorname{lcm}(b,1,\ldots,w)$. Since all window FDPs are
multiples of $1/D$,
\[
 z_t\in\alpha+\frac{\eta}{D}\mathbb Z.
\]
At a fixed latent value, only finitely many thresholds are possible:
the preceding FDP takes finitely many values, and the update has
only two truncation branches. The history is also finite valued.
Thus a bounded latent interval contains finitely many states.
The pathwise bound $z\ge L_M$ and
\[
 0\le z-\widetilde z\le\frac{\eta(w-1)}2
\]
show that $\mathcal C_B$ lies in such an interval and that $g\ge1$.
In particular, $\mathcal S$ is countable.

Directly differencing \eqref{eq:sa-compensated-state} gives
\begin{equation}
 \widetilde z_{t+1}-\widetilde z_t
 =\eta(\alpha-F_t)
 -\eta\left\{\FDP_w(t)-\frac1w\sum_{j=0}^{w-1}F_{t-j}\right\}.
 \label{eq:sa-compensated-identity}
\end{equation}
The term in braces is nonnegative because a window contains at most
$w$ rejections. The uncompensated increment has magnitude at most
$\eta$, and the change in the correction has magnitude at most
$\eta(w-1)/w$. This proves the bounded-jump assertion and the
global upper drift bound.

If $\widetilde z_t>B$, then $z_t>\eta\alpha$. For $t\ge2$,
$z_{t-1}\ge z_t-\eta\alpha>0$, so $\beta_t$ was generated by
the normal branch. Therefore
\[
 \beta_t\ge\Pi_{[0,1]}\bigl(z_t-\gamma(1-\alpha)\bigr)
 \ge b_\star.
\]
At the canonical initial state the same conclusion follows from
$\beta_1=\widetilde z_1=\alpha>B\ge b_\star$, whenever the
premise holds. Thus the conclusion holds on the entire reachable
state space. Under either data model,
Assumption~\ref{assump:sa-feedback-dominance} now gives
$\mathbb E[F_t\mid X_t]\ge\alpha+\epsilon$.
Taking expectations in \eqref{eq:sa-compensated-identity} proves
\eqref{eq:sa-common-drift}.
\end{proof}

\subsection{Proof of Theorem~\ref{thm:aomt-sa-stationary-fixed}}
\label{app:sa-pointwise}

\begin{proof}
The augmented process is Markov because its successor algorithmic
state is determined by the current state and the next
decision--label pair. In the AR model, the current emission depends
only on the current environmental state and is conditionally
independent of the next environmental innovation.

Throughout, let
\[
 g(s)=\widetilde z(s)-L_M+\frac{\eta(w-1)}2+1.
\]
Lemma~\ref{lem:sa-compensated-drift} gives
\[
 g\ge1,\qquad
 |g(S_{t+1})-g(S_t)|\le2\eta,
\]
and
\[
 \mathbb E[g(S_{t+1})-g(S_t)\mid X_t]
 \le-\eta\epsilon
 \quad\text{when }S_t\notin\mathcal C_B.
\]
The same conditional increment is at most $\eta\alpha$ everywhere.

\paragraph{Recurrence under i.i.d.\ data.}
Reset the time origin to zero and let
\[
 \tau_{\mathcal C_B}
 :=\inf\{n\ge0:S_n\in\mathcal C_B\}.
\]
For $s\notin\mathcal C_B$, summing the drift inequality up to
$\tau_{\mathcal C_B}\wedge n$ gives
\[
 1\le
 \mathbb E_s g(S_{\tau_{\mathcal C_B}\wedge n})
 \le g(s)-\eta\epsilon\,
             \mathbb E_s(\tau_{\mathcal C_B}\wedge n).
\]
Bounded increments justify the stopped expectations. Monotone
convergence therefore yields
\begin{equation}
 \mathbb E_s\tau_{\mathcal C_B}
 \le\frac{g(s)-1}{\eta\epsilon}<\infty.
 \label{eq:sa-core-hitting}
\end{equation}
For $s\in\mathcal C_B$, the hitting time is zero.

Let $\tau_\star:=\inf\{n\ge0:S_n=s_\star\}$.
The core is finite, and each prescribed path to $s_\star$ has
positive probability. Consequently, there exist $N<\infty$ and
$p>0$ such that
\[
 \inf_{s\in\mathcal C_B}
 \Pr_s(\tau_\star\le N)\ge p.
\]
Put $G=\max_{s\in\mathcal C_B}g(s)$. After an unsuccessful
$N$-step attempt,
\[
 g(S_N)\le G+2\eta N.
\]
By \eqref{eq:sa-core-hitting} and the strong Markov property,
one attempt followed, on failure, by a return to the core has
conditional expected duration at most
\[
 L:=N+\frac{G+2\eta N}{\eta\epsilon}.
\]
At each new attempt, the conditional success probability is at
least $p$. Thus the probability of reaching attempt $k$ is at most
$(1-p)^{k-1}$, and
\[
 \sup_{s\in\mathcal C_B}\mathbb E_s\tau_\star
 \le\sum_{k\ge1}L(1-p)^{k-1}
 =\frac Lp.
\]
It follows that, for every $s\in\mathcal S$,
\[
 \mathbb E_s\tau_\star
 \le\frac{g(s)-1}{\eta\epsilon}+\frac Lp<\infty.
\]
Starting from $s_\star$, taking one transition and using the
bounded-jump property also gives
\[
 \mathbb E_{s_\star}\tau_\star^+
 \le
 1+\frac{g(s_\star)+2\eta-1}{\eta\epsilon}
   +\frac Lp
 <\infty,
 \qquad
 \tau_\star^+:=\inf\{n\ge1:S_n=s_\star\}.
\]

The communicating class containing $s_\star$ is therefore closed
and positive recurrent: every state reachable from $s_\star$
can return to it. Every initial state enters this class almost
surely. The two coprime return words make the class aperiodic.
Standard countable-state Markov-chain theory consequently gives
a unique invariant probability measure $\varpi$ and total-variation
convergence from every state \citep{meyn2009markov}.

\paragraph{Recurrence under AR dependence.}
Combine the algorithmic drift with environmental stability using
\[
 \mathcal V(s,y)=g(s)+\kappa(1+y^2).
\]
Choose $\kappa>0$ and $R>0$ such that
\[
 \kappa\sigma^2\le\frac{\eta\epsilon}{2},
 \qquad
 \kappa\{(1-\rho^2)R^2-\sigma^2\}
 \ge\eta\alpha+\frac{\eta\epsilon}{2}.
\]
Since
\[
 \mathbb E[Z_{t+1}^2-Z_t^2\mid Z_t=y]
 =\sigma^2-(1-\rho^2)y^2,
\]
with $C=[-R,R]$ and
$\mathcal D=\mathcal C_B\times C$, we obtain
\begin{equation}
 P\mathcal V-\mathcal V
 \le-\frac{\eta\epsilon}{2}
       +c\mathbf1_{\mathcal D}
 \label{eq:sa-joint-drift}
\end{equation}
for some finite $c$. Outside the algorithmic core, its negative
drift dominates the environmental variance term; inside the core
but outside $C$, environmental contraction dominates the possible
positive algorithmic increment.

Stopping \eqref{eq:sa-joint-drift} at the first entrance time
$\tau_{\mathcal D}$ yields
\[
 \mathbb E_x\tau_{\mathcal D}
 \le\frac{2\mathcal V(x)}{\eta\epsilon}<\infty.
\]
Finite-time integrability follows from bounded increments of $g$
and finite Gaussian second moments; monotone convergence removes
the stopping bound.

We next establish a small-set minorization. Since
$\mathcal C_B$ is finite, fix one admissible path from each
$s\in\mathcal C_B$ to $s_\star$, of length $\ell_s$.
If the two admissible return words have coprime lengths $r_1,r_2$,
then every sufficiently large integer is of the form
$k_1r_1+k_2r_2$ for nonnegative integers $k_1,k_2$.
Choose a common $m$ large enough that
$m-\ell_s=k_1(s)r_1+k_2(s)r_2$ for every
$s\in\mathcal C_B$. Appending the corresponding return words
produces an admissible path of length $m$ from every core state
to $s_\star$.

Only finitely many thresholds and prescribed outcomes occur along
these extended paths. By Assumption~\ref{assump:sa-support}, their
conditional emission probabilities admit a common strictly positive
lower bound $c_K$ when the environmental coordinate lies in
$C=[-R,R]$, including outcomes at boundary thresholds.
The Gaussian transition density $\varphi_\rho$ satisfies
\[
 c_Z:=\inf_{y,y'\in C}\varphi_\rho(y,y')>0.
\]
For each $x=(s,y)\in\mathcal D$, follow the corresponding
length-$m$ decision--label path, restrict the intermediate
environmental states to $C$, and use the Gaussian transition
bound for the final environmental coordinate. This gives
\begin{equation}
 P^m(x,A)\ge c_0\psi(A),
 \qquad x\in\mathcal D,
 \qquad
 \psi:=\delta_{s_\star}\otimes\operatorname{Unif}(C),
 \label{eq:sa-core-minorization}
\end{equation}
where $ c_0=\{c_Zc_K\operatorname{Leb}(C)\}^{m}>0.$ 

Indeed, each prescribed emission contributes at least $c_K$,
each environmental transition has density at least $c_Z$
on $C\times C$, and integration over the intermediate
coordinates yields the uniform component of $\psi$.
Thus $\mathcal D$ is small. Almost-sure access to $\mathcal D$
and \eqref{eq:sa-core-minorization} imply $\psi$-irreducibility.
Together with \eqref{eq:sa-joint-drift}, the small-set
Foster--Lyapunov criterion gives positive Harris recurrence and
a unique invariant probability measure $\varpi$
\citep{meyn2009markov}.

For aperiodicity, set $\mathcal E=\{s_\star\}\times C$.
Because $r_1,r_2$ are coprime, concatenations of the two return
words yield admissible returns of every sufficiently large length.
Applying the same compact-environment construction gives, for
some integer $N$ and constants $c_N,c_{N+1}>0$,
\[
 P^N(x,A)\ge c_N\psi(A),
 \qquad
 P^{N+1}(x,A)\ge c_{N+1}\psi(A),
 \qquad x\in\mathcal E.
\]

Moreover, $\varpi(\mathcal D)>0$: otherwise, stationarity would imply
zero probability of ever visiting $\mathcal D$, contradicting
almost-sure access from every state. Hence invariance and
\eqref{eq:sa-core-minorization} give
\[
 \varpi(\mathcal E)\ge c_0\varpi(\mathcal D)>0.
\]
Suppose instead that the positive Harris recurrent chain has period
$d>1$. Since $\varpi(\mathcal E)>0$, choose a state in
$\mathcal E$ belonging to the recurrent class and to one of its
cyclic subclasses. From that state, the $N$-step and $(N+1)$-step
laws are supported on distinct cyclic subclasses. Both laws,
however, dominate a positive multiple of the same nonzero measure
$\psi$, an impossibility. Thus the chain is aperiodic, and
positive Harris recurrence yields total-variation convergence from
every state \citep{meyn2009markov}.

\paragraph{Integrability under the invariant law.}
This step applies to both data models. Set $W(x)=g(s)^2$.
Bounded increments and the negative drift outside $\mathcal C_B$
give
\[
 PW-W\le-2\eta\epsilon g+4\eta^2
 \quad\text{outside }\mathcal C_B.
\]
On the finite algorithmic core, $g$ is bounded, uniformly over
the environmental state. Consequently, for some $c_1<\infty$,
\begin{equation}
 PW-W\le-\eta\epsilon g+c_1
 \label{eq:sa-common-moment-drift}
\end{equation}
everywhere.

To integrate this inequality without presupposing a second moment,
let $W_L=W\wedge L$. On $\{W\le L\}$, we have
$PW_L-W_L\le PW-W$; on $\{W>L\}$,
$PW_L-W_L\le0$.
Since $W_L$ is bounded, invariance gives
\[
 0=\varpi(PW_L-W_L)
 \le
 \int_{\{W\le L\}}(-\eta\epsilon g+c_1)\,d\varpi.
\]
Thus
\[
 \eta\epsilon
 \int_{\{W\le L\}}g\,d\varpi\le c_1.
\]
Letting $L\to\infty$ proves $\varpi g<\infty$. Because $z-g$
is uniformly bounded, $\varpi|z|<\infty$ as well.

\paragraph{Stationary balance and pointwise convergence.}
The pre-decision state convention gives
\[
 f(X_{t+1})=\FDP_w(t),
 \qquad
 z_{t+1}-z_t=\eta\{\alpha-f(X_{t+1})\}.
\]
Under $\varpi$, integrability of $z$ justifies taking expectations:
\[
 0=\mathbb E_\varpi[z_{t+1}-z_t]
   =\eta(\alpha-\varpi f).
\]
Hence $\varpi f=\alpha$. Total-variation convergence and
$0\le f\le1$ imply
\[
 \lim_{t\to\infty}\mathbb E_x[\FDP_w(t)]
 =\varpi f=\alpha
\]
for every initial state $x$.

Finally, for any initial probability distribution $\mu$ on the
admissible state space,
\[
 \|\mu P^n-\varpi\|_{\mathrm{TV}}
 \le
 \int\|P^n(x,\cdot)-\varpi\|_{\mathrm{TV}}\,\mu(dx)
 \longrightarrow0
\]
by dominated convergence. The same pointwise limit therefore
holds without an initial moment assumption.
\end{proof}

\subsection{A Constructive Example Satisfying the Stationarity Assumptions}
\label{app:sa-practical-certificate}

We provide a concrete family of models and parameters
satisfying the assumptions of
Theorem~\ref{thm:aomt-sa-stationary-fixed}.
The support and restoring-feedback conditions follow
from the observation model, while finite communication
and aperiodicity are verified through admissible
sequences of testing outcomes.

\begin{proposition}[A fixed-parameter family satisfying the assumptions]
\label{prop:sa-explicit-certificate}
\label{prop:practical-communication}
Consider the SMART recursion
\eqref{eq:z-update}--\eqref{eq:beta-sa} with
\[
    \alpha=\frac{1}{10},\quad
    w=20,\quad
    0<\eta\le\frac{1}{10},\quad
    0\le\gamma\le\frac{1}{10},
    \quad M>0,\quad
    h_t\equiv h\in(0,1].
\]
Let the conditional $p$-value distributions be
\[
    G^{(0)}(u)=u,\qquad
    G^{(1)}(u)=\sqrt{u},
    \qquad u\in[0,1].
\]
Suppose either:
\begin{enumerate}
    \item $(p_t,\theta_t)$ are i.i.d.\ with
    $\Pr(\theta_t=0)=4/5$; or
    \item the environment follows
    \eqref{eq:sa-ar-environment}, with observations
    generated according to \eqref{eq:sa-ar-emission}
    and
    \[
        \Pr(\theta_t=0\mid Z_t=y)
        =\pi(y)
        =\frac45+\frac1{20}\tanh y,
    \]
    where the conditional distribution of $p_t$
    given $(\theta_t,Z_t)$ is $G^{(\theta_t)}$.
\end{enumerate}
Then the support, restoring-feedback, and
finite-communication assumptions hold with
\[
    b_\star=\frac15,\qquad
    \epsilon=\frac1{20},\qquad
    B=\frac3{10}.
\]
Consequently, Theorem~\ref{thm:aomt-sa-stationary-fixed}
applies under either model.
\end{proposition}

\begin{proof}
\textbf{Support and restoring feedback.}
Both conditional $p$-value distributions have no
atom at zero and assign positive probability to
$[0,u]$ and $(u,1]$ for every $u\in(0,1)$.
Moreover, in the AR model,
\[
    \frac34<\pi(y)<\frac{17}{20},
\]
so the probabilities of both hypothesis states
are uniformly bounded away from zero.

For the i.i.d.\ model,
\[
    \pi G^{(0)}(b_\star)
    =\frac4{25}
    \ge\alpha+\epsilon.
\]
Similarly, for the AR model,
\[
    \inf_{y\in\mathbb R}
    K(y,[0,b_\star]\times\{0\})
    =\frac34\,b_\star
    =\alpha+\epsilon.
\]
The parameter bounds also ensure
\[
    \max\{\eta\alpha,
          b_\star+\gamma(1-\alpha)\}<B.
\]
Thus the support and restoring-feedback
conditions are satisfied.

\medskip
\noindent
\textbf{Finite outcome sequences.}
Write
\[
    \mathsf t=(1,1),\qquad
    \mathsf f=(1,0),\qquad
    \mathsf n=(0,0),
\]
for a true discovery, a false discovery, and a
nonrejected null, respectively.
Concatenation denotes successive outcomes,
and superscripts denote repetition.

A sequence is called admissible if each prescribed
outcome has positive conditional probability along
the corresponding SMART trajectory.
By the support conditions, all three outcomes
are possible whenever the testing threshold lies
strictly between zero and one.
At the boundaries, only outcomes consistent with
the testing decision are prescribed.

Define
\[
    \mathcal H^\circ=\mathsf t^{20},
    \qquad
    c=\alpha+4\eta,
    \qquad
    \Delta=\eta\alpha,
\]
and
\[
    \mathsf s(x)
    =\bigl(
       x,\min\{1,x+\gamma\alpha\},
       \mathcal H^\circ
      \bigr),
    \qquad x\ge c.
\]
We show that every reachable algorithmic state
can reach the common state 
    $s_\star=\mathsf s(c).$ 
This state is reachable from the prescribed
initialization by the sequence $\mathsf t^{40}$,
which increases the latent state from $\alpha$
to $c$ while maintaining zero FDP.

Consider the following four sequences:
\[
\begin{aligned}
    \mathsf D
       &=\mathsf f^3\mathsf t^{26},\\
    \mathsf V
       &=\mathsf n^{11}\mathsf f\mathsf t^{20},\\
    \mathsf W_{30}
       &=\mathsf f^3\mathsf t^{27},\\
    \mathsf W_{31}
       &=\mathsf n\mathsf t^4\mathsf f
         \mathsf t^2\mathsf f^2\mathsf t^{21}.
\end{aligned}
\]
Each sequence ends with history $\mathcal H^\circ$
and zero moving-window FDP.

For a sequence of length $\ell$, let
\[
    A_j
    =\sum_{i=1}^{j}
       \{\alpha-\FDP_{20}(i)\},
    \qquad j=0,\ldots,\ell,
    \qquad A_0=0,
\]
where the FDP is computed along the sequence,
starting with history $\mathcal H^\circ$.
The latent-state increment after $j$ updates
is $\eta A_j$.

Direct calculation gives
\[
\begin{array}{c|c|c}
    \text{Sequence}
    &\text{Length}
    &A_\ell\\ \hline
    \mathsf D      &29&-1/10\\
    \mathsf V      &32&a_V\\
    \mathsf W_{30} &30&0\\
    \mathsf W_{31} &31&0
\end{array}
\]
where
\[
    a_V
    =\frac{32}{10}
      -\left(1+\sum_{k=10}^{20}\frac1k\right),
    \qquad
    \frac75<a_V<\frac32.
\]
The corresponding prefix sums satisfy
\[
\begin{aligned}
    -1&<A_j(\mathsf D)\le\frac1{10},\\
    0&\le A_j(\mathsf V)\le a_V,\\
    -1&<A_j(\mathsf W_{30}),
          A_j(\mathsf W_{31})<1.
\end{aligned}
\]
These bounds will ensure admissibility
of the constructed paths.

To verify the net increments, note that
$\mathsf D$ and $\mathsf W_{30}$ contain only
rejections. Each of their three false discoveries
contributes a total of one to the moving-window
FDP over the following twenty updates. Hence
\[
    A_{29}(\mathsf D)=29\alpha-3=-\alpha,
    \qquad
    A_{30}(\mathsf W_{30})=30\alpha-3=0.
\]
For $\mathsf V$, the single false discovery
contributes $1/9$ over nine updates, followed
by $1/10,\ldots,1/20$, giving the expression
for $a_V$ above.

For $\mathsf W_{31}$, the nonrejection at the
first position affects the denominators of
the three subsequent false discoveries.
Their total FDP contribution is
\[
    3+(15+12+11)
      \left(\frac1{19}-\frac1{20}\right)
    =31\alpha,
\]
so $A_{31}(\mathsf W_{31})=0$.

\medskip
\noindent
\textbf{Reaching the common state.}
Starting from any reachable state, prescribe
successive non-null labels, with rejection
whenever the threshold is positive.
After at most $w$ steps, all previous false
discoveries leave the feedback window,
and each subsequent latent increment equals
$\eta\alpha=\Delta>0$.
Eventually the latent state becomes positive
and twenty consecutive true discoveries
produce a state $\mathsf s(x)$ with $x\ge c$.

For $x\ge c+\Delta$, the sequence $\mathsf D$
maps $\mathsf s(x)$ to $\mathsf s(x-\Delta)$.
Indeed, its prefix bounds ensure that the
latent state remains above
\[
    x-\eta
    \ge c+\Delta-\eta
    >\gamma(1-\alpha).
\]
Thus all thresholds remain positive,
the normal update branch applies,
and the prescribed rejections are admissible.
Upper clipping does not affect these outcomes.

Repeating $\mathsf D$ reduces any such state to $\mathsf s(x)$ where $c\le x<c+\Delta$. 
To adjust the remaining displacement,
apply $\mathsf V$ followed by
\[
    b(x)
    =\left\lfloor
       \frac{x-c+\eta a_V}{\Delta}
      \right\rfloor
\]
copies of $\mathsf D$.
Denote this composite operation by $\mathcal R$.
Its endpoint again lies in $[c,c+\Delta)$.

Using the prefix bounds, every intermediate
latent state during $\mathcal R$ lies in  $(c-\eta,c+2\eta).$

For the specified parameter family,
\[
    c-\eta>\gamma(1-\alpha),
    \qquad
    c+2\eta<1-\gamma\alpha.
\]
Consequently, all thresholds remain strictly
between zero and one and the normal update
branch applies throughout.
The operation $\mathcal R$ is therefore
admissible independently of $M$ and $h$.

It remains to establish exact reachability.
Let
\[
    L=\operatorname{lcm}(1,\ldots,20),
    \qquad m=L/10.
\]
Since every moving-window FDP has a denominator
at most $20$, the latent-state recursion implies
\[
    z_t\in\alpha+\frac{\eta}{L}\mathbb Z.
\]
Hence the states in the remaining interval
belong to the finite lattice
\[
    \mathsf s_j
    =\mathsf s\left(c+\frac{j\eta}{L}\right),
    \qquad j=0,\ldots,m-1.
\]

By construction, $\mathcal R$ changes the
latent state by $\eta a_V$ modulo $\Delta$.
Therefore,
\[
    \mathcal R(\mathsf s_j)
    =\mathsf s_{(j+La_V)\bmod m}.
\]
The harmonic-sum expression for $a_V$ has
reduced denominator $L$.
Thus $La_V$ is an integer relatively prime
to $L$, and consequently
\[
    \gcd(La_V,m)=1.
\]
It follows that repeated application of
$\mathcal R$ visits every residue class
modulo $m$, including zero.
Every $\mathsf s_j$ can therefore reach
$\mathsf s_0=s_\star$ in finitely many steps.

Combining the preceding constructions,
every reachable algorithmic state admits
a finite path to $s_\star$, including
all states in $\mathcal C_B$.

\medskip
\noindent
\textbf{Coprime return lengths.}
Starting from $s_\star$, the sequences
$\mathsf W_{30}$ and $\mathsf W_{31}$
have zero net latent increments.
Their prefix bounds keep the latent state
in $(c-\eta,c+2\eta)$, ensuring
strictly interior thresholds and
admissibility throughout.

Both sequences end with history
$\mathcal H^\circ$ and a zero-FDP
normal-branch update.
Thus each returns exactly to $s_\star$.
Their lengths are coprime:
\[
    \gcd(30,31)=1.
\]

Under the i.i.d.\ model, every finite
admissible sequence has positive probability.
For the AR model, the same outcome sequences
have positive probability when the environment
is restricted to a compact interval, by the
emission-support condition.
The positivity of the AR transition density
allows the environmental coordinate to be
handled through the corresponding compact-set
minorization.

These constructions verify finite communication
and the coprime-return condition under both models.
Together with the support and restoring-feedback
bounds, the proof is complete.
\end{proof}

\paragraph{A concrete configuration.}
For example, take
\[
    \alpha=0.1,\qquad
    w=20,\qquad
    \eta=\gamma=h=0.05,\qquad M=1.
\]
For the AR model, one may additionally choose
$\rho=0.8$ and $\sigma^2=0.25$.
The common algorithmic state is
\[
    s_\star=(0.3,0.305,\mathsf t^{20}).
\]
Under either observation model,
Theorem~\ref{thm:aomt-sa-stationary-fixed} yields
\[
    \lim_{t\to\infty}
    \mathbb E[\FDP_{20}(t)]=0.1.
\]

The construction demonstrates that the
stationarity assumptions can be satisfied
by explicit i.i.d.\ and dependent models.

\section{Additional Experimental Results}
\label{app:additional-results}

\subsection{Implementation Details of Adaptive Restart Cap Selection}
\label{app:restart-cap-implementation}

We provide the implementation details of the adaptive restart
cap selection in Algorithm~\ref{alg:aomt-sa-adapt}.
In practice, we use the small-debt correction criterion
in Remark~\ref{rem:small-debt} to account for the remaining latent debt
at the beginning of each restart episode.

After observing the feedback $\theta_t$, let
$r_t=\mathbf{1}\{\FDP_w(t)=0,\ z_t\leq 0\}$, with $r_0=0$,
indicate whether the update at time $t$ follows the restart
branch. A new restart episode begins whenever
$r_t=1$ and $r_{t-1}=0$.
At such an entry, after updating the latent state,
we compute the remaining scaled debt
$x_{t+1}=\max\{0,-z_{t+1}/\eta\}$.

To estimate the local false- and true-rejection
probabilities, we use up to the $L$ most recent labeled
observations available at the end of time $t$, indexed by
$\mathcal I_t=\{\max(1,t-L+1),\ldots,t\}$.
For each candidate cap $h$, we compute
\[
    \widehat a_t(h)
    =
    \frac{1}{|\mathcal I_t|}
    \sum_{j\in\mathcal I_t}
    \mathbf{1}\{s_j\leq h,\ \theta_j=0\},
    \qquad
    \widehat b_t(h)
    =
    \frac{1}{|\mathcal I_t|}
    \sum_{j\in\mathcal I_t}
    \mathbf{1}\{s_j\leq h,\ \theta_j=1\}.
\]
These joint empirical probabilities avoid the need
to estimate the null proportion and the two conditional
score distributions separately.

For $0<\widehat a_t(h)<1$, the expected scaled
latent-state increment per oracle cycle is estimated
by substituting $\widehat a_t(h)$ and $\widehat b_t(h)$
into the cycle-drift expression derived in Appendix~B.7,
yielding $\widehat\Delta_t(h)$.
Given a finite candidate grid $\mathcal H_{\mathrm{grid}}$,
we define the empirical feasible set as
\[
    \widehat{\mathcal H}_t
    =
    \big\{
        h\in\mathcal H_{\mathrm{grid}}:
        \widehat a_t(h)=0
    \big\}
    \cup
    \big\{
        h\in\mathcal H_{\mathrm{grid}}:
        0<\widehat a_t(h)<1,\
        \widehat\Delta_t(h)>0
    \big\}.
\]
The first set includes candidates with zero empirical
false-rejection probability, while the second imposes positive
estimated latent-state drift under the oracle cycle model.

The restart cap for the next time step is then selected
by maximizing the empirical small-debt efficiency criterion:
\begin{equation}
    \widehat h_{t+1}
    \in
    \arg\max_{h\in\widehat{\mathcal H}_t}
    \frac{
        \widehat b_t(h)
    }{
        1+\widehat a_t(h)(w-1)
        \left[
            1-
            \{1-\widehat a_t(h)\}^{x_{t+1}/\alpha}
        \right]
    }.
    \label{eq:empirical-restart-cap}
\end{equation}
When $x_{t+1}=0$, the objective reduces to
$\widehat b_t(h)$. We initialize $\widehat h_1=\alpha$.
If the empirical feasible set is empty, we retain
the previous cap $\widehat h_t$.
Ties are broken in favor of the candidate closest to
$\widehat h_t$, with the smaller candidate selected
in the event of a further tie.
The selected cap is retained until the next restart
entry. In the simulation experiments, we set $L=500$ and use
the candidate grid
\[
    \mathcal H_{\mathrm{grid}}
    =
    \{\alpha\}
    \cup
    \operatorname{linspace}(0.001,0.30,80)
    \cup
    \operatorname{linspace}(0.32,1,30),
\]
where $\operatorname{linspace}(a,b,n)$ denotes $n$
equally spaced points between $a$ and $b$, inclusive.
Since the selected cap is always strictly positive,
the finite-time threshold recovery guarantee remains
applicable regardless of the accuracy of the empirical
estimates, provided the other conditions of the guarantee
are satisfied.

\subsection{Additional Results under the Sparse-Signal Setting}
\label{app:sparse-signal-results}

Table~\ref{tab:sparse-threshold-recovery} provides a
quantitative comparison of the threshold dynamics and
recovery behavior of the five methods under the sparse-signal setting in Section~\ref{sec:design-validation}.
All three competing methods exhibit $\alpha$-death,
although their threshold dynamics differ.
OnlineSCI exhibits explicit threshold freezing,
with its threshold remaining fixed at a negative value
after discoveries stop.
SAFFRON and SF exhibit gradual threshold decay toward
zero. Although their thresholds remain strictly positive,
they become sufficiently small to prevent further
discoveries, with both methods making no rejections
after $t=814$.

In contrast, MART and SMART exhibit finite-time
threshold recovery after entering an inactive regime.
SMART recovers more rapidly than MART, requiring
only $19$ steps compared with $82$ steps for MART.
Moreover, SMART's latent state becomes nonnegative
substantially later than its operational threshold
recovery. This illustrates how restart boosting enables
testing to resume before the accumulated latent error
debt is fully repaid. The last rejection times are also reported in
Table~\ref{tab:sparse-threshold-recovery}
to characterize the observed testing activity
over the finite experimental horizon. These results highlight the importance of recoverable
threshold dynamics in preventing $\alpha$-death
and maintaining detection power.

\begin{table}[htbp]
\centering
\small
\caption{Threshold dynamics and recovery times under the
sparse-signal setting.}
\label{tab:sparse-threshold-recovery}
\setlength{\tabcolsep}{5pt}
\renewcommand{\arraystretch}{1.2}
\begin{tabular}{lrrp{8.2cm}}
\toprule
Method & $\beta_T$ & $t_{\mathrm{last}}$ & Threshold dynamics \\
\midrule
\text{SMART}
& $0$
& 2993
& Recovers at $t=28$ after becoming inactive at $t=9$
(19 steps); latent state recovers at $t=181$. \\

\text{MART}
& $0.0223$
& 2803
& Recovers at $t=101$ after becoming inactive at $t=19$
(82 steps). \\

\text{SAFFRON}
& $2.42\times10^{-7}$
& 814
& Threshold decays toward zero; no further rejections
after $t=814$. \\

\text{SF}
& $2.42\times10^{-7}$
& 814
& Threshold decays toward zero; no further rejections
after $t=814$. \\

\text{OnlineSCI}
& $-0.035$
& 29
& Threshold freezes at $-0.035$ from $t=30$ onward. \\
\bottomrule
\end{tabular}

\vspace{2pt}
\begin{minipage}{0.98\textwidth}
\footnotesize
\emph{Notes.}
$\beta_T$ denotes the final testing threshold, and
$t_{\mathrm{last}}$ denotes the last rejection time.
For MART and SMART, recovery time is measured from the
first nonpositive threshold to the first subsequent
positive threshold, with the elapsed time reported
in parentheses.
For SMART, the latent-state recovery time is also reported.
All results correspond to a single realization.
\end{minipage}
\end{table}

\subsection{Additional Results under Distribution Shifts and Temporal Dependence}
\label{app:distribution-shift-results}

\begin{figure}[!htbp]
    \centering
    \includegraphics[width=\textwidth]
        {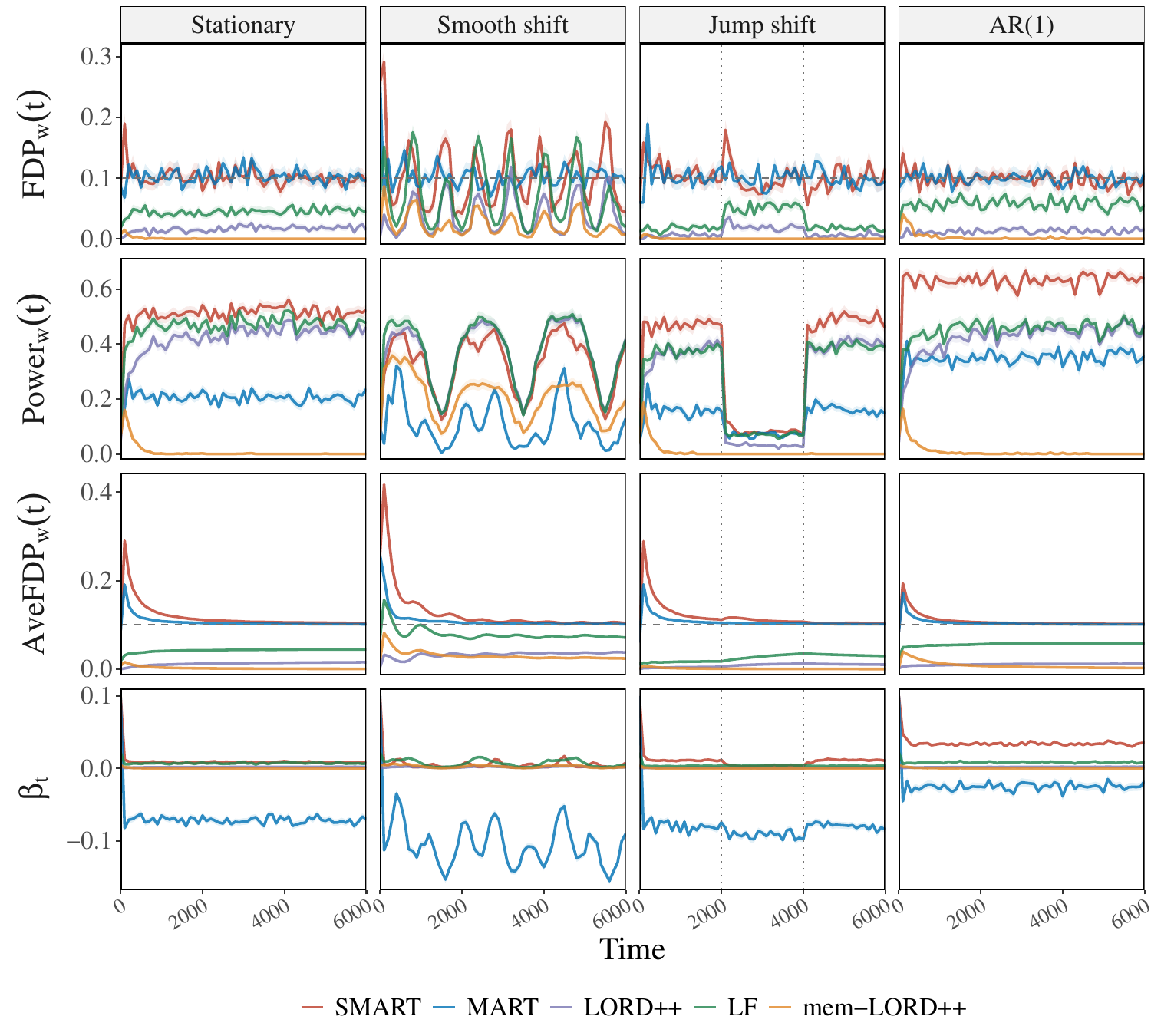}
    \caption{
        Additional comparisons of MART and SMART with
        LORD++, LF, and mem-LORD++ under the Stationary,
        Smooth Shift, Jump Shift, and AR(1) Dependence
        settings (columns).
        Rows show $\FDP_w(t)$, $\mathrm{Power}_w(t)$,
        $\mathrm{AveFDP}_w(t)$, and $\beta_t$, respectively.
        Curves represent means over $500$ independent
        Monte Carlo replications, with shaded bands
        indicating $\pm 1$ Monte Carlo standard error.
        Horizontal dashed lines indicate the target level
        $\alpha=0.1$, and vertical dotted lines mark
        the transitions in the Jump Shift setting.
    }
    \label{fig:aomt_ace}
\end{figure}

Figure~\ref{fig:aomt_ace} complements
Figure~\ref{fig:aomt_setting1-4} by comparing MART and SMART
with three additional baselines: LORD++, LF \citep{lu2026feedback}, and mem-LORD++ \citep{ramdas2017online}.
All experimental settings and evaluation protocols
are identical to those in Section~\ref{sec:sim_nonconformal}.
Across all four settings, MART and SMART maintain
$\mathrm{AveFDP}_w(t)$ close to the target level $\alpha$,
consistent with their distribution-free pathwise guarantees.
In comparison, LORD++, LF, and mem-LORD++ exhibit
conservative error control, with $\mathrm{AveFDP}_w(t)$
substantially below $\alpha$. SMART consistently achieves higher empirical
$\mathrm{Power}_w(t)$ than MART and generally outperforms
the three additional baselines except under the Smooth
Shift setting.
In particular, mem-LORD++ nearly loses its detection power
under the Stationary, Jump Shift, and AR(1) settings.
The threshold trajectories in the last row of
Figure~\ref{fig:aomt_ace} further illustrate the differences
in testing activity among the competing methods and
highlight the benefits of the adaptive restart mechanism
in SMART.

\subsection{Sensitivity Analysis of MART and SMART}
\label{app:window-sensitivity}

We examine the sensitivity of MART and SMART to their tuning
parameters under the Smooth and Jump Shift settings, following
the experimental protocol and default parameter configurations
in Section~\ref{sec:sim_nonconformal}.
Within each Monte Carlo replication, all parameter configurations
are applied to the same data sequence to facilitate paired
comparisons. Unless otherwise specified, all parameters other
than the one under investigation are held at their default values.

For both MART and SMART, we consider window sizes
$w\in\{10,20,50,100\}$.
For MART, we additionally vary the step size
$\gamma\in\{0.001,0.01,0.02,0.05,0.10,0.20\}$,
while for SMART, we vary
$M\in\{0,0.10,0.25,1,2,5\}$ and
$\eta\in\{0.001,0.01,0.025,0.05,0.10,0.20\}$.
We also compare adaptive restart cap selection in SMART with
fixed caps $h\in\{0.05,0.10,0.20,0.40,0.60,0.80\}$. The adaptive cap is retained in all other SMART experiments. We use the same evaluation metrics as in
Section~\ref{sec:sim_nonconformal}.
In the window-size experiment, the evaluation window matches
the window used by the procedure, so the moving-window metrics
for different values of $w$ correspond to different temporal
scales. In all other experiments, the window size is fixed
at its default value of $20$.

\begin{figure}[ht]
    \centering
    \includegraphics[width=\textwidth]
        {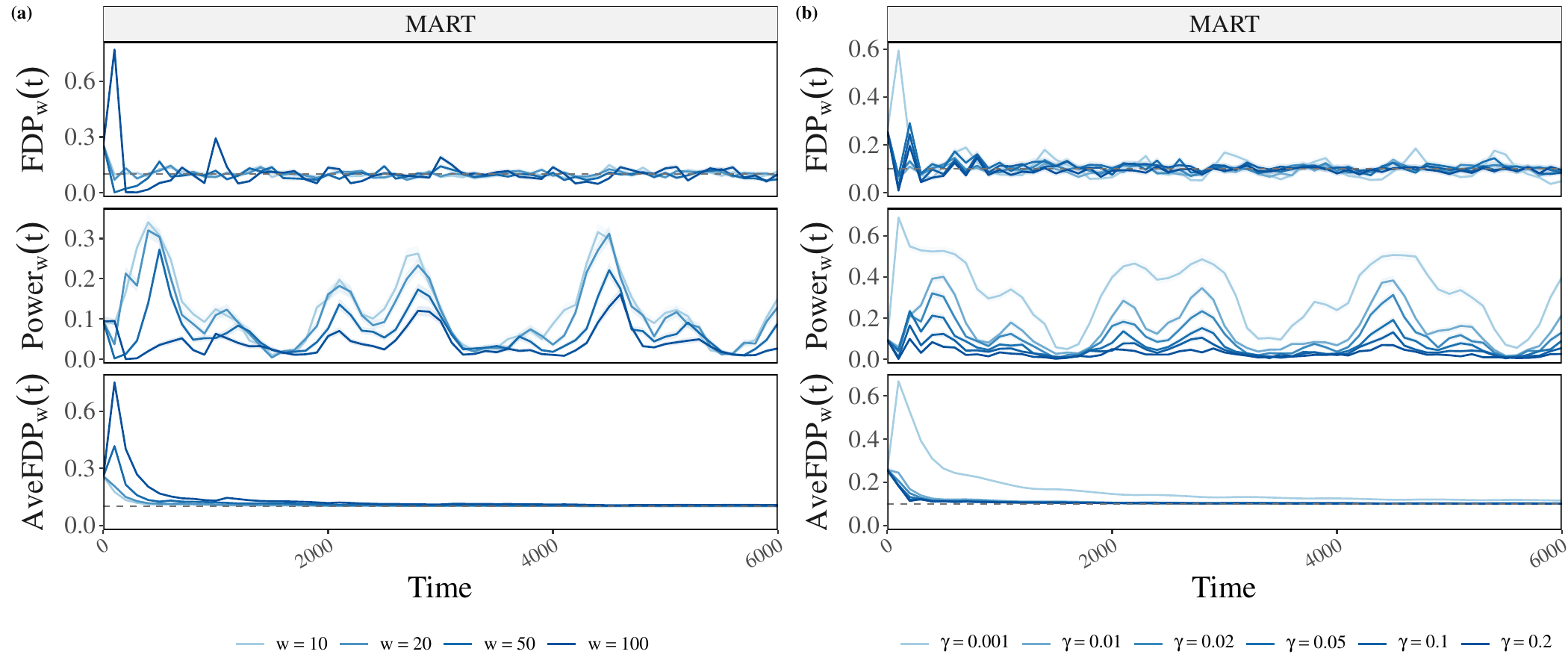}
    \caption{
        Sensitivity of MART under the Smooth Shift setting:
        (a) window size $w$ and (b) step size $\gamma$.
        Rows show $\FDP_w(t)$, $\mathrm{Power}_w(t)$,
        and $\mathrm{AveFDP}_w(t)$, respectively.
        Curves represent Monte Carlo means, with shaded
        bands indicating $\pm 1$ Monte Carlo standard error.
    }
    \label{fig:mart-sensitivity}
\end{figure}

\begin{figure}[ht]
    \centering
    \includegraphics[width=\textwidth]
        {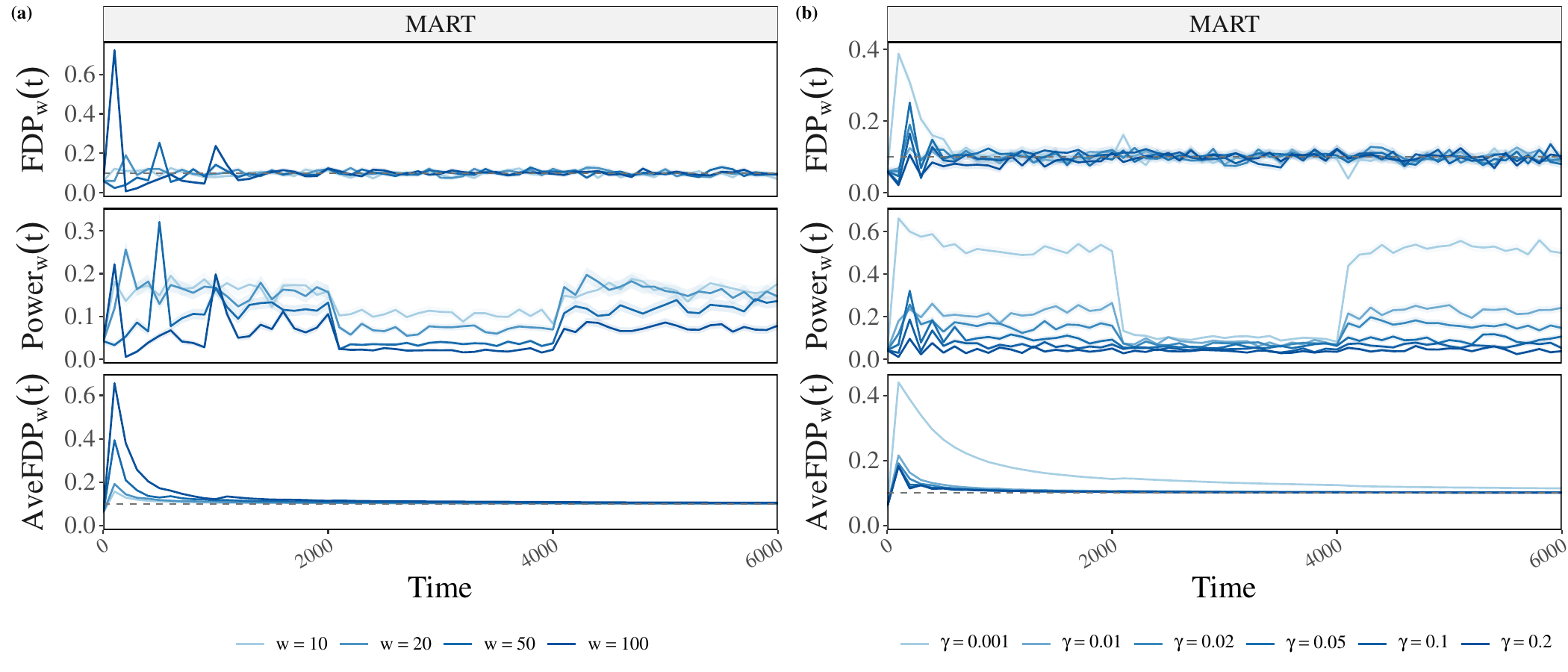}
    \caption{
        Sensitivity of MART under the Jump Shift setting:
        (a) window size $w$ and (b) step size $\gamma$.
        Rows show $\FDP_w(t)$, $\mathrm{Power}_w(t)$,
        and $\mathrm{AveFDP}_w(t)$, respectively.
        Curves represent Monte Carlo means, with shaded
        bands indicating $\pm 1$ Monte Carlo standard error.
    }
    \label{fig:mart-sensitivity-jump}
\end{figure}

\begin{figure}[ht]
    \centering
    \includegraphics[width=\textwidth]
        {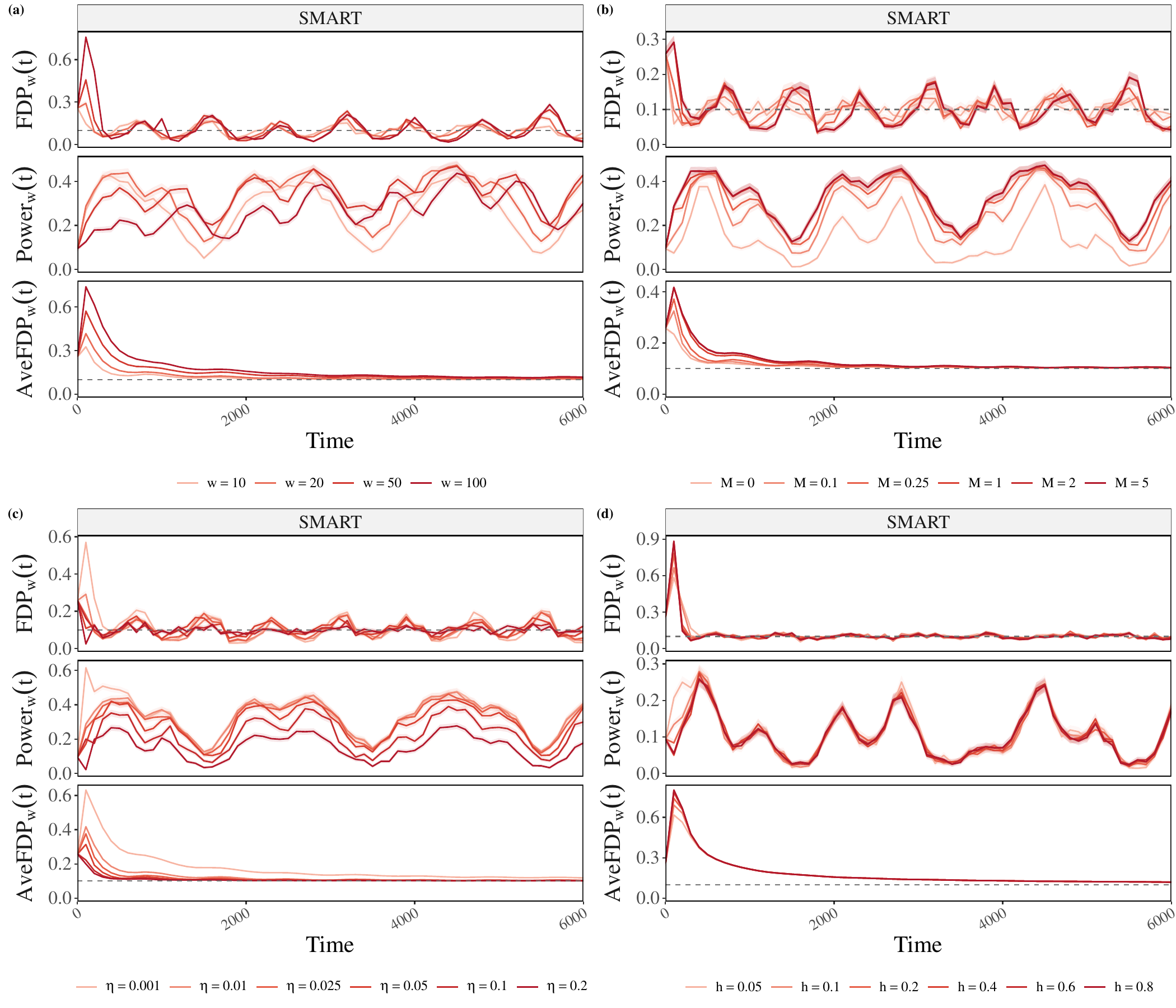}
    \caption{
        Sensitivity of SMART under the Smooth Shift setting:
        (a) window size $w$, (b) restart constant $M$,
        (c) integral step size $\eta$, and
        (d) fixed restart cap $h$.
        Rows show $\FDP_w(t)$, $\mathrm{Power}_w(t)$,
        and $\mathrm{AveFDP}_w(t)$, respectively.
        Curves represent Monte Carlo means, with shaded
        bands indicating $\pm 1$ Monte Carlo standard error.
    }
    \label{fig:smart-sensitivity}
\end{figure}

\begin{figure}[ht]
    \centering
    \includegraphics[width=\textwidth]
        {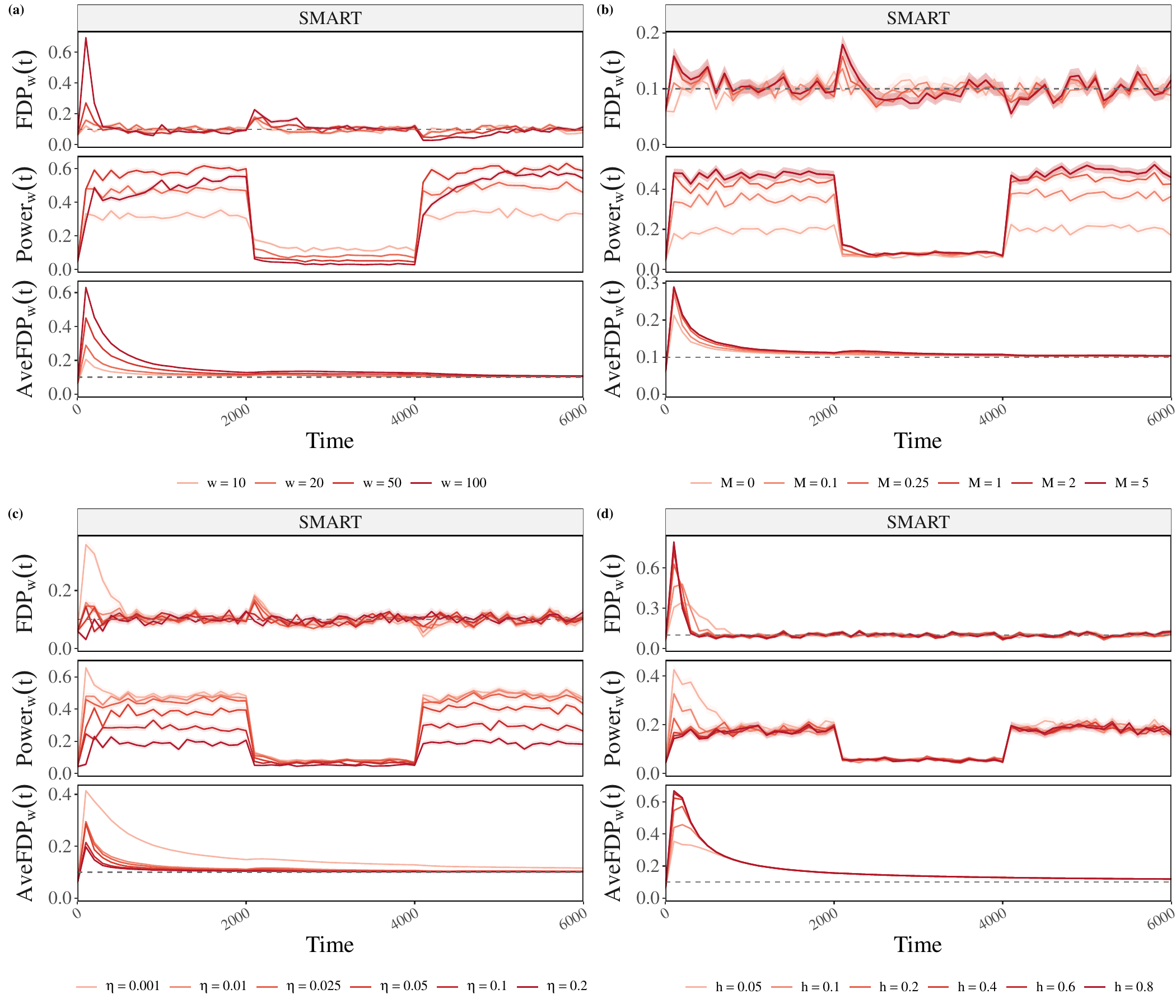}
    \caption{
        Sensitivity of SMART under the Jump Shift setting:
        (a) window size $w$, (b) restart constant $M$,
        (c) integral step size $\eta$, and
        (d) fixed restart cap $h$.
        Rows show $\FDP_w(t)$, $\mathrm{Power}_w(t)$,
        and $\mathrm{AveFDP}_w(t)$, respectively.
        Curves represent Monte Carlo means, with shaded
        bands indicating $\pm 1$ Monte Carlo standard error.
    }
    \label{fig:smart-sensitivity-jump}
\end{figure}

Figures~\ref{fig:mart-sensitivity} and
\ref{fig:smart-sensitivity} show the trajectories under Smooth
shift, while Figures~\ref{fig:mart-sensitivity-jump} and
\ref{fig:smart-sensitivity-jump} show the corresponding results
under Jump Shift. The curves are pointwise Monte Carlo means,
and the shaded bands indicate $\pm1$ Monte Carlo standard error.
Tables~\ref{tab:sensitivity-smooth} and
\ref{tab:sensitivity-jump} report the corresponding numerical
summaries at $T=6{,}000$, including the testing threshold
$\beta_T$. 

\begin{table}[htbp]
\centering
\small
\caption{Sensitivity results under the Smooth Shift setting at $t=6{,}000$. Entries are Monte Carlo means (standard errors). Default denotes the baseline configuration. In the $w$ experiment, the evaluation window equals the tested $w$; otherwise it is 20. The $h$ experiment uses a fixed restart cap, whereas the SMART baseline uses an adaptive cap.}
\label{tab:sensitivity-smooth}
\footnotesize
\setlength{\tabcolsep}{3pt}
\renewcommand{\arraystretch}{0.8}
\begin{tabular}{llrrrrr}
\toprule
Method & Parameter & $w_{\rm eval}$ & $\mathrm{FDP}_w(t)$ & $\mathrm{Power}_w(t)$ & $\mathrm{AveFDP}_w(t)$ & $\beta_t$ \\
\midrule
SMART & Default & 20 & 0.043 (0.008) & 0.405 (0.022) & 0.104 (0.000) & 0.008 (0.001) \\
\midrule
SMART & $w=10$ & 10 & 0.082 (0.012) & 0.270 (0.020) & 0.102 (0.000) & 0.017 (0.001) \\
SMART & $w=20$ & 20 & 0.043 (0.008) & 0.405 (0.022) & 0.104 (0.000) & 0.008 (0.001) \\
SMART & $w=50$ & 50 & 0.024 (0.006) & 0.431 (0.021) & 0.112 (0.000) & 0.002 (0.000) \\
SMART & $w=100$ & 100 & 0.018 (0.005) & 0.302 (0.020) & 0.117 (0.000) & 0.002 (0.000) \\
\midrule
SMART & $M=0$ & 20 & 0.086 (0.012) & 0.202 (0.018) & 0.102 (0.000) & 0.011 (0.001) \\
SMART & $M=0.1$ & 20 & 0.080 (0.011) & 0.346 (0.021) & 0.102 (0.000) & 0.011 (0.001) \\
SMART & $M=0.25$ & 20 & 0.053 (0.009) & 0.387 (0.021) & 0.103 (0.000) & 0.009 (0.001) \\
SMART & $M=1$ & 20 & 0.043 (0.008) & 0.405 (0.022) & 0.104 (0.000) & 0.008 (0.001) \\
SMART & $M=2$ & 20 & 0.042 (0.008) & 0.405 (0.022) & 0.104 (0.000) & 0.008 (0.001) \\
SMART & $M=5$ & 20 & 0.042 (0.008) & 0.405 (0.022) & 0.104 (0.000) & 0.008 (0.001) \\
\midrule
SMART & $\eta=0.001$ & 20 & 0.032 (0.007) & 0.410 (0.022) & 0.118 (0.000) & 0.004 (0.000) \\
SMART & $\eta=0.01$ & 20 & 0.043 (0.008) & 0.405 (0.022) & 0.104 (0.000) & 0.008 (0.001) \\
SMART & $\eta=0.025$ & 20 & 0.056 (0.010) & 0.396 (0.021) & 0.103 (0.000) & 0.007 (0.001) \\
SMART & $\eta=0.05$ & 20 & 0.091 (0.012) & 0.385 (0.021) & 0.101 (0.000) & 0.011 (0.001) \\
SMART & $\eta=0.1$ & 20 & 0.121 (0.014) & 0.300 (0.020) & 0.101 (0.000) & 0.011 (0.002) \\
SMART & $\eta=0.2$ & 20 & 0.094 (0.012) & 0.177 (0.016) & 0.101 (0.000) & 0.010 (0.002) \\
\midrule
SMART & $h=0.05$ & 20 & 0.080 (0.011) & 0.190 (0.017) & 0.119 (0.000) & 0.010 (0.001) \\
SMART & $h=0.1$ & 20 & 0.102 (0.013) & 0.183 (0.017) & 0.119 (0.000) & 0.012 (0.001) \\
SMART & $h=0.2$ & 20 & 0.090 (0.012) & 0.171 (0.016) & 0.119 (0.000) & 0.012 (0.001) \\
SMART & $h=0.4$ & 20 & 0.097 (0.013) & 0.168 (0.016) & 0.119 (0.000) & 0.010 (0.001) \\
SMART & $h=0.6$ & 20 & 0.086 (0.012) & 0.178 (0.017) & 0.119 (0.000) & 0.011 (0.001) \\
SMART & $h=0.8$ & 20 & 0.078 (0.011) & 0.171 (0.016) & 0.119 (0.000) & 0.011 (0.001) \\
\midrule[0.8pt]
MART & Default & 20 & 0.091 (0.012) & 0.130 (0.014) & 0.102 (0.000) & -0.090 (0.005) \\
\midrule
MART & $w=10$ & 10 & 0.114 (0.014) & 0.151 (0.016) & 0.101 (0.000) & -0.010 (0.003) \\
MART & $w=20$ & 20 & 0.091 (0.012) & 0.130 (0.014) & 0.102 (0.000) & -0.090 (0.005) \\
MART & $w=50$ & 50 & 0.072 (0.010) & 0.089 (0.011) & 0.103 (0.000) & -0.271 (0.011) \\
MART & $w=100$ & 100 & 0.101 (0.013) & 0.027 (0.005) & 0.107 (0.000) & -0.708 (0.023) \\
\midrule
MART & $\gamma=0.001$ & 20 & 0.049 (0.008) & 0.398 (0.022) & 0.115 (0.000) & 0.008 (0.000) \\
MART & $\gamma=0.01$ & 20 & 0.097 (0.012) & 0.214 (0.018) & 0.102 (0.000) & -0.024 (0.003) \\
MART & $\gamma=0.02$ & 20 & 0.091 (0.012) & 0.130 (0.014) & 0.102 (0.000) & -0.090 (0.005) \\
MART & $\gamma=0.05$ & 20 & 0.085 (0.012) & 0.090 (0.012) & 0.101 (0.000) & -0.267 (0.012) \\
MART & $\gamma=0.1$ & 20 & 0.084 (0.012) & 0.054 (0.009) & 0.101 (0.000) & -0.611 (0.023) \\
MART & $\gamma=0.2$ & 20 & 0.095 (0.013) & 0.025 (0.006) & 0.101 (0.000) & -1.363 (0.046) \\
\bottomrule
\end{tabular}
\end{table}

\begin{table}[htbp]
\centering
\small
\caption{Sensitivity results under the Jump Shift setting at $t=6{,}000$. Entries are Monte Carlo means (standard errors). Default denotes the baseline configuration. In the $w$ experiment, the evaluation window equals the tested $w$; otherwise it is 20. The $h$ experiment uses a fixed restart cap, whereas the SMART baseline uses an adaptive cap.}
\label{tab:sensitivity-jump}
\footnotesize
\setlength{\tabcolsep}{3pt}
\renewcommand{\arraystretch}{0.8}
\begin{tabular}{llrrrrr}
\toprule
Method & Parameter & $w_{\rm eval}$ & $\mathrm{FDP}_w(t)$ & $\mathrm{Power}_w(t)$ & $\mathrm{AveFDP}_w(t)$ & $\beta_t$ \\
\midrule
SMART & Default & 20 & 0.116 (0.014) & 0.458 (0.021) & 0.104 (0.000) & 0.011 (0.001) \\
\midrule
SMART & $w=10$ & 10 & 0.077 (0.011) & 0.329 (0.021) & 0.102 (0.000) & 0.019 (0.001) \\
SMART & $w=20$ & 20 & 0.116 (0.014) & 0.458 (0.021) & 0.104 (0.000) & 0.011 (0.001) \\
SMART & $w=50$ & 50 & 0.094 (0.011) & 0.588 (0.017) & 0.106 (0.000) & 0.006 (0.001) \\
SMART & $w=100$ & 100 & 0.114 (0.012) & 0.542 (0.016) & 0.108 (0.000) & 0.005 (0.001) \\
\midrule
SMART & $M=0$ & 20 & 0.103 (0.013) & 0.168 (0.016) & 0.102 (0.000) & 0.011 (0.001) \\
SMART & $M=0.1$ & 20 & 0.088 (0.012) & 0.365 (0.021) & 0.103 (0.000) & 0.011 (0.001) \\
SMART & $M=0.25$ & 20 & 0.104 (0.013) & 0.426 (0.021) & 0.103 (0.000) & 0.011 (0.001) \\
SMART & $M=1$ & 20 & 0.116 (0.014) & 0.458 (0.021) & 0.104 (0.000) & 0.011 (0.001) \\
SMART & $M=2$ & 20 & 0.116 (0.014) & 0.458 (0.021) & 0.104 (0.000) & 0.011 (0.001) \\
SMART & $M=5$ & 20 & 0.116 (0.014) & 0.458 (0.021) & 0.104 (0.000) & 0.011 (0.001) \\
\midrule
SMART & $\eta=0.001$ & 20 & 0.104 (0.013) & 0.471 (0.021) & 0.116 (0.000) & 0.011 (0.000) \\
SMART & $\eta=0.01$ & 20 & 0.116 (0.014) & 0.458 (0.021) & 0.104 (0.000) & 0.011 (0.001) \\
SMART & $\eta=0.025$ & 20 & 0.102 (0.013) & 0.435 (0.021) & 0.103 (0.000) & 0.011 (0.001) \\
SMART & $\eta=0.05$ & 20 & 0.107 (0.013) & 0.364 (0.021) & 0.102 (0.000) & 0.009 (0.001) \\
SMART & $\eta=0.1$ & 20 & 0.103 (0.013) & 0.264 (0.019) & 0.102 (0.000) & 0.012 (0.001) \\
SMART & $\eta=0.2$ & 20 & 0.126 (0.014) & 0.182 (0.017) & 0.101 (0.000) & 0.011 (0.002) \\
\midrule
SMART & $h=0.05$ & 20 & 0.102 (0.013) & 0.172 (0.016) & 0.119 (0.000) & 0.010 (0.001) \\
SMART & $h=0.1$ & 20 & 0.106 (0.013) & 0.170 (0.016) & 0.119 (0.000) & 0.009 (0.001) \\
SMART & $h=0.2$ & 20 & 0.106 (0.013) & 0.174 (0.016) & 0.119 (0.000) & 0.009 (0.001) \\
SMART & $h=0.4$ & 20 & 0.119 (0.014) & 0.161 (0.016) & 0.119 (0.000) & 0.009 (0.001) \\
SMART & $h=0.6$ & 20 & 0.126 (0.014) & 0.167 (0.016) & 0.119 (0.000) & 0.009 (0.001) \\
SMART & $h=0.8$ & 20 & 0.128 (0.014) & 0.157 (0.016) & 0.119 (0.000) & 0.009 (0.001) \\
\midrule[0.8pt]
MART & Default & 20 & 0.095 (0.012) & 0.146 (0.016) & 0.102 (0.000) & -0.084 (0.005) \\
\midrule
MART & $w=10$ & 10 & 0.070 (0.011) & 0.177 (0.017) & 0.101 (0.000) & -0.013 (0.003) \\
MART & $w=20$ & 20 & 0.095 (0.012) & 0.146 (0.016) & 0.102 (0.000) & -0.084 (0.005) \\
MART & $w=50$ & 50 & 0.092 (0.011) & 0.136 (0.014) & 0.103 (0.000) & -0.246 (0.011) \\
MART & $w=100$ & 100 & 0.094 (0.011) & 0.078 (0.009) & 0.105 (0.000) & -0.552 (0.022) \\
\midrule
MART & $\gamma=0.001$ & 20 & 0.094 (0.012) & 0.499 (0.022) & 0.114 (0.000) & 0.013 (0.000) \\
MART & $\gamma=0.01$ & 20 & 0.088 (0.011) & 0.241 (0.019) & 0.102 (0.000) & -0.020 (0.003) \\
MART & $\gamma=0.02$ & 20 & 0.095 (0.012) & 0.146 (0.016) & 0.102 (0.000) & -0.084 (0.005) \\
MART & $\gamma=0.05$ & 20 & 0.080 (0.011) & 0.106 (0.013) & 0.101 (0.000) & -0.275 (0.012) \\
MART & $\gamma=0.1$ & 20 & 0.092 (0.012) & 0.052 (0.009) & 0.101 (0.000) & -0.643 (0.022) \\
MART & $\gamma=0.2$ & 20 & 0.102 (0.013) & 0.038 (0.008) & 0.101 (0.000) & -1.396 (0.044) \\
\bottomrule
\end{tabular}
\end{table}

As shown in Figures~\ref{fig:mart-sensitivity}--\ref{fig:smart-sensitivity-jump}
and Tables~\ref{tab:sensitivity-smooth} and~\ref{tab:sensitivity-jump},
both MART and SMART maintain $\mathrm{AveFDP}_w(t)$
close to the target level $\alpha$ across the considered
window sizes.
In particular, $\mathrm{AveFDP}_w(T)$ ranges from $0.101$
to $0.117$ across both methods and settings.
The relatively larger finite-horizon deviations observed
for SMART at larger window sizes under the Smooth Shift
setting are consistent with its theoretical error bound,
as larger window sizes and a small integral step size
$\eta$ require a longer horizon for the finite-time
remainder to diminish.
These results illustrate the applicability of the proposed
methods across different user-specified temporal scales
of error control.

For SMART, increasing the restart constant $M$
substantially improves detection power.
As $M$ increases from $0$ to $1$,
$\mathrm{Power}_w(T)$ increases from $0.202$ to $0.405$
under the Smooth Shift setting and from $0.168$ to $0.458$
under the Jump Shift setting, while $\mathrm{AveFDP}_w(T)$
remains close to $\alpha$.
Further increases in $M$ beyond $1$ yield no appreciable
improvement in power.
These results demonstrate the benefits of restart boosting
and support our default choice of $M=1$.

The integral step size $\eta$ in SMART and the step size
$\gamma$ in MART exhibit a similar trade-off between
finite-horizon error control and detection power.
With $\eta=0.001$ or $\gamma=0.001$,
$\mathrm{AveFDP}_w(T)$ ranges from $0.114$ to $0.118$
across the two settings, reflecting slower error correction
over a finite horizon.
Larger step sizes bring $\mathrm{AveFDP}_w(T)$ closer
to the target level but reduce $\mathrm{Power}_w(T)$.
For MART, increasing $\gamma$ also leads to substantially
more negative testing thresholds on average at time $T$.

Finally, adaptive restart cap selection substantially
improves both error control and detection power in SMART.
Specifically, SMART with adaptive cap selection achieves
$\mathrm{Power}_w(T)$ of $0.405$ and $0.458$ under the
Smooth and Jump Shift settings, respectively, compared
with at most $0.190$ and $0.174$ among the considered
fixed-cap configurations.
These improvements are accompanied by a reduction in
$\mathrm{AveFDP}_w(T)$ from $0.119$ to $0.104$ under
both settings, providing further empirical support
for the oracle-based restart cap selection criterion
examined in Section~\ref{sec:design-validation}.

Overall, these results illustrate the robustness of
MART and SMART to different window sizes, characterize
the trade-off between error correction and detection
power, and support the proposed tuning strategies,
particularly restart boosting and adaptive cap
selection in SMART.

\subsection{Additional Details and Results for the Real-Data Application}
\label{app:real-data-implementation}

We provide additional implementation details and numerical
results for the stock market volatility screening experiment
in Section~\ref{sec:real-app}.
For an observation at chronological position $j$, the
GARCH model is fitted using returns at positions
$\max(1,j-1000),\ldots,j-1$.
Scoring begins at position $501$, with an initial training
size of $500$.
For numerical stability, returns are multiplied by $100$
during model fitting, and the forecast standard deviations
are rescaled before computing the predictive scores.

SMART is implemented according to
Algorithm~\ref{alg:aomt-sa-adapt}.
At each new restart entry, the restart cap is estimated
using up to the most recent $500$ observations, with the
candidate grid
$\mathcal H_{\mathrm{grid}}=\{\alpha\}
\cup\operatorname{linspace}(0.001,0.30,80)
\cup\operatorname{linspace}(0.32,1,30)$.
Ties are broken in favor of the candidate closest to
the previous cap, which is retained if the empirical
feasible set is empty.

\begin{figure}[ht]
    \centering
    \includegraphics[width=\textwidth]
        {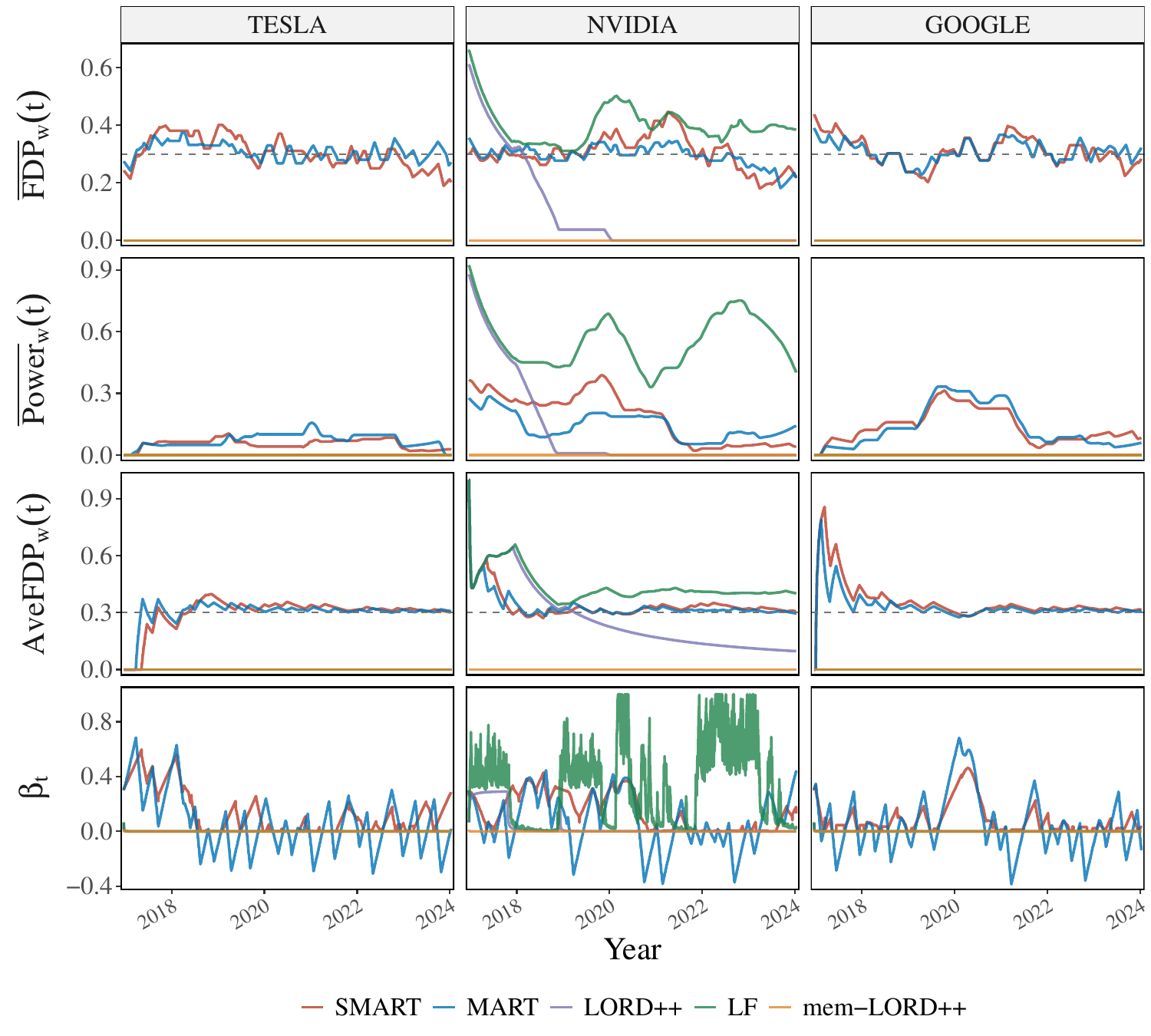}
    \caption{
        Additional comparisons of MART and SMART with
        LORD++, LF, and mem-LORD++ for Tesla, NVIDIA,
        and Google (columns).
        Rows show $\overline{\mathrm{FDP}}_w(t)$,
        $\overline{\mathrm{Power}}_w(t)$,
        $\mathrm{AveFDP}_w(t)$, and $\beta_t$, respectively. Overbars denote centered 500-point moving averages. 
        Horizontal dashed lines indicate the target level
        $\alpha=0.3$.
    }
    \label{fig:realdata_appendix2}
\end{figure}

Figure~\ref{fig:realdata_appendix2} complements
Figure~\ref{fig:realdata_result2} by comparing MART and SMART
with three additional baselines: LORD++, LF, and mem-LORD++.
All methods receive the same conformal $p$-value sequence
for each stock, and the evaluation protocol is identical
to that in Section~\ref{sec:real-app}.

Across all three stocks, MART and SMART maintain
$\mathrm{AveFDP}_w(t)$ close to the target level $\alpha$
while sustaining detection power.
For Tesla and Google, LORD++, LF, and mem-LORD++
exhibit pronounced $\alpha$-death or near-$\alpha$-death
behavior, with negligible detection power throughout
most of the testing period.
For NVIDIA, LORD++ eventually loses its detection power,
while LF achieves higher $\overline{\mathrm{Power}}_w(t)$
at the expense of substantial inflation in
$\overline{\mathrm{FDP}}_w(t)$ and $\mathrm{AveFDP}_w(t)$.
The threshold trajectories in the last row of
Figure~\ref{fig:realdata_appendix2} further illustrate
these differences in testing activity.
These additional results reinforce the empirical findings
in the main text regarding the benefits of recoverable
threshold dynamics and effective error control under
evolving market conditions.

\end{document}